\documentclass[11pt,a4paper]{article}
\usepackage[utf8]{inputenc}
\usepackage[T1]{fontenc}
\usepackage{amsmath,amssymb,amsthm}
\usepackage{mathpazo}
\usepackage[expansion=false]{microtype}
\usepackage{array,tabularx,booktabs,float,longtable}
\usepackage{graphicx}
\usepackage[margin=2.6cm]{geometry}
\usepackage{xcolor}
\usepackage{enumitem}
\setlist[itemize]{itemsep=2pt,topsep=3pt}
\usepackage[font=small,labelfont={bf,sf},labelsep=period,justification=justified,singlelinecheck=false]{caption}
\usepackage{titlesec}
\titleformat{\section}{\Large\sffamily\bfseries}{\thesection}{0.7em}{}
\titleformat{\subsection}{\large\sffamily\bfseries}{\thesubsection}{0.6em}{}
\titlespacing*{\section}{0pt}{2.2ex plus 0.5ex minus 0.2ex}{1.3ex}
\titlespacing*{\subsection}{0pt}{1.8ex plus 0.4ex minus 0.2ex}{1ex}
\usepackage{fancyhdr}
\usepackage[colorlinks=true,linkcolor=blue,citecolor=blue,urlcolor=blue]{hyperref}
\hypersetup{pdftitle={Lie symmetries, exact collapse solutions and shell crossing of polytropic gas spheres in a time-dependent dark-energy background},pdfauthor={Adnan Shamaoon}}
\numberwithin{equation}{section}
\theoremstyle{plain}
\newtheorem{theorem}{Theorem}[section]
\newtheorem{corollary}[theorem]{Corollary}
\newtheorem{proposition}[theorem]{Proposition}
\theoremstyle{definition}

\newtheorem{problem}[theorem]{Open problem}
\newtheorem{lemma}[theorem]{Lemma}
\theoremstyle{remark}
\newtheorem{remark}[theorem]{Remark}

\allowdisplaybreaks\hbadness=10000
\newcommand{\Ent}{\mathcal{S}}
\newcommand{\dd}{\,\mathrm{d}}
\newcommand{\D}{\mathrm{D}}
\title{Lie symmetries, exact collapse solutions and shell crossing of polytropic gas spheres in a time-dependent dark-energy background}
\author{Adnan Shamaoon$^{a,*}$, Clemente Cesarano$^{b}$\\[2pt]
\small $^{a}$ Northumbria University, Newcastle upon Tyne, United Kingdom;\\
\small $^{b}$International Telematic University Uninettuno, Roma, Italy;
\\
\small $^{*}$ Corresponding author: adnanshamaoon1220@gmail.com, clemente.cesarano@uninettuno.it}
\date{}
\begin{document}
\maketitle
\begin{abstract}
Dark energy exerts on a self-gravitating gas a repulsive force that grows with distance and may vary in time. We study its effect on spherical polytropic gas clouds in Lagrangian mass coordinates, where the Euler-Poisson system reduces to one variational equation for the radius of each mass shell. For an arbitrary time-dependent dark-energy term, we classify all point symmetries. They are governed by a single compatibility condition: a generic term keeps only the mass scaling, a constant term keeps time translation, and a term decaying as the inverse square of time keeps a dilation, which is exactly the symmetry of a power-law expanding background. We derive the energy balance, the virial identity and the conservation laws, and we construct exact solutions: uniform collapses in closed form and, at adiabatic index $4/3$, an exact reduction of every homologous motion of an $n=3$ polytropic star to one ordinary differential equation. It gives the collapse time as a quadrature with a logarithmic divergence at the static radius, and shows that the homologous mode of the static star grows at the rate $\sqrt{3\Lambda_0}$ for a repulsive term and oscillates for an attractive one. A ground-state transformation proves that the attractive case is spectrally stable and that, for the stars computed, the homologous mode is the only unstable direction in the repulsive case, in the continuum and for the discrete scheme. For pressureless matter released from rest, the shell-crossing criterion is unchanged by a constant cosmological term. A Lagrangian scheme with exact discrete scale covariance and measured second-order convergence reproduces the homologous, dilation-invariant and dust solutions and the spectrum of the static star.
\end{abstract}
\noindent{\bf Keywords:} Lie point symmetries; Noether conservation laws; Euler-Poisson system; cosmological constant and dark energy; polytropic gas spheres; exact collapse solutions; shell crossing; power-law cosmology; Lagrangian mass coordinates; structure-preserving numerical scheme

\noindent{\bf MSC $2020$:} $\mathrm{35Q31}$; $\mathrm{35Q85}$; $\mathrm{76N10}$; $\mathrm{35B06}$; $\mathrm{22E70}$; $\mathrm{34D20}$; $\mathrm{85A30}$

\section{Introduction}\label{sec:intro}
Observations of distant supernovae indicate that roughly seventy per cent of the energy density of the Universe resides in a dark component that behaves like a cosmological constant \cite{Riess98,Perlmutter99,PeeblesRatra03}; a possible time dependence is usually parametrised by a constant equation of state $w$ \cite{Caldwell98}. In Newtonian cosmology \cite{Milne34,McCreaMilne34,Peebles80} such a component exerts on a fluid element at distance $r$ from the centre of a spherical configuration a repulsive force proportional to $r$, so that the radial equation of motion reads $r_{tt}=-Gm/r^2+\Lambda r-(\text{pressure force})$ \cite{Chandra39,MBT11}. Static polytropic stars in this setting have been studied for some time \cite{BN05,BMN07,MBT11,MBT12}: the Lane-Emden equation acquires a constant source, the single Lane-Emden model is replaced by a one-parameter family of equilibria, equilibria exist only below a critical ratio of the vacuum density to the central density, and an energy method based on homologous perturbations shows that dark energy lowers the dynamic stability of the configurations \cite{MBT12}. To our knowledge, the \emph{dynamics} of such a gas sphere has not been approached as an initial-value problem with the methods of symmetry analysis. This is the purpose of the present paper. We keep the dark-energy term $\Lambda(t)$ arbitrary, to see precisely which part of the isentropic structure survives.

In Lagrangian mass coordinates, the spherically symmetric Euler-Poisson system reduces to a single scalar variational equation \cite{Sh26a}. For $\Lambda=0$, its point symmetries consist of time translation and, for a generic entropy profile, at most one scaling; the algebra is three-dimensional only at the critical index $\gamma=4/3$ with $\Ent\propto m^{2/3}$ \cite{Sh26a}. These scalings are the stabilisers, at fixed entropy, of the two-parameter scaling group of the non-isentropic problem in \cite{AHS25}, which underlies the self-similar collapse solutions of \cite{GHJ21,GHJS22,AHS25}. For the role of scaling invariances and of the Lagrangian formulation, see \cite{Had23,HJ18}, for spherically symmetric compressible Euler flows, see \cite{Schrecker20}, and for the growth of acoustic modes around homologous collapse, see \cite{ChenLin26}. A cosmological term brings its own time scale and should therefore break the scalings; how it does so, and which symmetries survive for a given $\Lambda(t)$, is a classification problem of the kind treated for equations with arbitrary functions in \cite{ZMA23,SAJW25,NN26}, using the classical tools of group analysis \cite{Ovsiannikov82,Olver93,BlumanKumei89}. We solve it completely (Theorem \ref{thm:class}) and then use the result in three ways: to find all conservation laws (Section \ref{sec:cons}), to organise the exact solutions (Section \ref{sec:exact}), and to design numerical tests that probe the symmetry structure (Section \ref{sec:num}).

\paragraph{Main results.}
\begin{enumerate}
\item[$(\mathrm{R}1)$] \emph{Classification.} Every point symmetry has the form $X=(c_0+c_1t)\partial_t+(3c_4-2c_1)m\partial_m+c_4r\partial_r$, where the constants satisfy the classifying equation for $\Ent(m)$ of the isentropic problem and, newly, the compatibility condition $(c_0+c_1t)\Lambda'(t)+2c_1\Lambda(t)=0$. Hence $\Lambda$ is either arbitrary (only the mass scaling can survive), constant (time translation), or $k/(t-t_0)^2$ (a dilation), or zero (Theorem \ref{thm:class}, Figure \ref{fig:class}).
\item[$(\mathrm{R}2)$] \emph{Conservation laws.} The energy obeys $\dot E=-\tfrac12\Lambda'\int r^2\dd m$, so it is conserved iff $\Lambda$ is constant. The Noether line $\Ent=Km^{14-10\gamma}$ and the dilation identity at $\gamma=4/3$ persist exactly when $\Lambda=k/t^2$ (Theorems \ref{thm:noether}-\ref{thm:virial}).
\item[$(\mathrm{R}3)$] \emph{Exact solutions.} A $\Lambda$-Einstein-de Sitter family in closed form, the classical top-hat model with $\Lambda$ \cite{Lahav91,MotaBruck04} (Proposition \ref{prop:uniform}), the dilation-invariant solution with $A^3=9G/(2+9k)$ for $\Lambda=k/t^2$ (Proposition \ref{prop:kt2}), and, at $\gamma=4/3$, an exact reduction of the homologous motions of $n=3$ polytropes to one ordinary differential equation (Theorem \ref{thm:hom}).
\item[$(\mathrm{R}4)$] \emph{Collapse and stability of stars.} The collapse time of a homologous star is the quadrature \eqref{eq:tc}; it diverges logarithmically as the initial radius approaches the static radius, where the homologous mode of the static star has the exact growth rate $\kappa=\sqrt{3\Lambda_0}$ (Proposition \ref{prop:static}). For the continuum static star we prove that $\Lambda_0<0$ is spectrally stable and that for $\Lambda_0>0$ the homologous mode is the only unstable direction for every star of Table \ref{tab:cert} (Theorem \ref{thm:linstab}); the same holds for the discrete star, where the largest eigenvalue is the homologous one for every $N$ (Theorem \ref{thm:spec}). Uniformity in $\lambda$ is open (Open problem \ref{prob:spec}).
\item[$(\mathrm{R}5)$] \emph{Cosmological meaning.} In comoving variables, the dilation symmetry holds iff the background obeys $a\propto t^{p}$ with $k=p(p-1)$, and a uniform scale-free sphere exists in a background of equation of state $w\neq-1$ iff $w\notin[0,1]$ (Corollary \ref{cor:power}).
\item[$(\mathrm{R}6)$] \emph{Shell crossing.} For dust released from rest the crossing-before-collapse criterion $3mr_0'<r_0$ of the isentropic problem is unchanged by a constant $\Lambda_0$ of either sign (Theorem \ref{thm:crossing}).
\item[$(\mathrm{R}7)$] \emph{Numerics.} A Lagrangian scheme with exact discrete scale covariance and second-order consistency (Proposition \ref{prop:consist}), with measured convergence order two, reproduces the homologous, dilation-invariant and dust results (Sections \ref{sec:crossing} and \ref{sec:num}).
\end{enumerate}

\paragraph{Status of the results.} Static polytropes with a cosmological constant, their virial theorem, the critical central density and an energetic analysis of their stability under homologous perturbations are in \cite{BN05,BMN07,MBT12}, and small oscillations about the equilibria are discussed in \cite{BN05}; the homologous reduction at $\gamma=4/3$ goes back to Goldreich and Weber \cite{GW80}. The uniform collapse of $(\mathrm{R}3)$ is the classical top-hat model of spherical collapse with a cosmological constant \cite{Lahav91,MotaBruck04}. The other results $(\mathrm{R}1)$-$(\mathrm{R}7)$ are, to the best of our knowledge, not in the literature surveyed for this work; this is a statement about the sources consulted, not a proof of priority.

\paragraph{Dependence on the preceding paper \cite{Sh26a}.} This paper continues the study of the isentropic equation begun in \cite{Sh26a} and is not self-contained: Table \ref{tab:dep} shows which results are taken from \cite{Sh26a} (case $\Lambda=0$) and which are new. Where a statement reduces to a result of \cite{Sh26a} at $\Lambda=0$ we say so; the determining equations \eqref{eq:det1} are re-derived for arbitrary generators in Appendix \ref{app:der}.
\begin{table}[H]\centering\small
\caption{What this paper takes from the preceding paper \cite{Sh26a} and what is new.}\label{tab:dep}
\begin{tabularx}{\textwidth}{@{}>{\raggedright\arraybackslash}p{3.3cm}>{\raggedright\arraybackslash}X>{\raggedright\arraybackslash}X@{}}\toprule
Topic & Taken from \cite{Sh26a} ($\Lambda=0$) & New here ($\Lambda(t)\neq0$)\\\midrule
Equation and energy & mass-coordinate equation, Lagrangian, energy law (with the sign $+r_t\Delta$) & force term $\Lambda(t)\,r$; energy balance $(\mathrm{R}2)$\\
Symmetries & Step $1$ coefficients, five algebras at $\Lambda=0$, Noether line & $(\mathrm{R}1)$, optimal system, reductions\\
Exact solutions & Einstein-de Sitter, homologous profile equation, star profiles & $(\mathrm{R}3)$, $(\mathrm{R}4)$, $(\mathrm{R}5)$\\
Gradient catastrophe & dust crossing criterion at $\Lambda=0$ & $(\mathrm{R}6)$\\
Numerics & scheme, profile integrator, free-surface test & $\Lambda$-term, discrete covariance, spectrum, dust tests, $(\mathrm{R}7)$\\
\bottomrule\end{tabularx}\end{table}
\paragraph{Earlier work of the author.} Lie-symmetry and conservation-law methods were applied by the author to evolution equations in \cite{SAM23,ASDCJ24} and approximate symmetries of perturbed PDEs in \cite{SACJ23}. Series and special-function techniques for PDEs and polynomials appear in \cite{Sh21,CRDSK23}. Symmetry methods of the kind used here have recently been applied to many other models, for instance \cite{Abbas24,Khan25,Beenish25,Magan26,Badgaish26,SAAJ25,LCJ23,Avramenko26,Hirica22,Gaxela26}.

\section{Model, hypotheses and preliminaries}\label{sec:model}
Let $r(t,m)$ be the radius of the shell enclosing the mass $m$, $\Ent(m)$ the (scaled) entropy, $P=\Ent(m)\,r^{-2\gamma}r_m^{-\gamma}$ the scaled pressure and $\tilde\rho=1/(r^2r_m)$ the scaled density. For $\Lambda=0$ the radial momentum equation is $r_{tt}=-Gm/r^2-r^2P_m$ \cite{Sh26a}. With a dark-energy background, the force on a unit mass at radius $r$ is $-Gm/r^2+\Lambda(t)\,r$. For a homogeneous background fluid of density $\rho_{\rm b}$ and pressure $p_{\rm b}$ one has $\Lambda=-\tfrac{4\pi G}{3}(\rho_{\rm b}+3p_{\rm b})=\ddot a/a$, where $a(t)$ is the scale factor of the background (units with $c=1$). For a cosmological constant $\Lambda_{\rm c}$ alone this gives $\Lambda=\Lambda_{\rm c}/3$ \cite{MBT12}, and for a matter background with a cosmological constant $\Lambda=\Lambda_{\rm c}/3-\tfrac{4\pi G}{3}\rho_{\rm m}$. This is the test-cloud approximation: the cloud does not perturb the background, and $m$ is the mass of the cloud inside the shell, that is, the excess over the background \cite{Peebles80}. The model is
\begin{equation}\label{eq:model}
\boxed{\;\Delta[r]:=r_{tt}+\frac{Gm}{r^2}-\Lambda(t)\,r+r^2\partial_m\!\bigl(\Ent(m)\,r^{-2\gamma}r_m^{-\gamma}\bigr)=0\;}
\end{equation}
or, solved for $r_{tt}$,
\begin{equation}\label{eq:F}
r_{tt}=F:=-\frac{Gm}{r^2}+\Lambda(t)\,r-\Ent'\,r^{2-2\gamma}r_m^{-\gamma}+2\gamma\Ent\,r^{1-2\gamma}r_m^{1-\gamma}+\gamma\Ent\,r^{2-2\gamma}r_m^{-\gamma-1}r_{mm}.
\end{equation}
Throughout, $\gamma>1$, $G>0$ and the following hypotheses hold.
\begin{itemize}
\item[$(\mathrm{H}1)$] $\Lambda\in C^1(J)$ on an open interval $J$; $\Ent\in C^2(I)$, $\Ent>0$ on an open interval $I\subset(0,\infty)$.
\item[$(\mathrm{H}2)$] A classical solution is $r\in C^2(J\times I)$ with $r>0$, $r_m>0$ satisfying \eqref{eq:model} pointwise.
\item[$(\mathrm{H}3)$] (Boundary behaviour, used only for integral identities.) $I=(0,M)$ and for every $t\in J$: $r\to0$ and $r^3P\to0$ as $m\to0$, $P\to0$ as $m\to M$ with $r$ bounded, $r_t/r$ bounded as $m\to0$ and $r_t$ bounded as $m\to M$, and the integrands $r_t^2$, $m/r$, $\Ent e$, $\Lambda r^2$, $rr_t$ are dominated by an $L^1(I)$ function locally uniformly in $t$.
\item[$(\mathrm{H}4)$] A point symmetry is a vector field $X=\tau\partial_t+\xi\partial_m+\eta\partial_r$ with $\tau,\xi,\eta\in C^3$ on an open connected set of $(t,m,r)$-space; symmetries are understood locally. The invariance condition is $X^{(2)}\Delta\,|_{\Delta=0}=0$ with the second prolongation $X^{(2)}$ \cite{Olver93,BlumanKumei89}.
\end{itemize}
Table \ref{tab:notation} lists the symbols by role and gives the place where each is defined. A \emph{scaling} is a one-parameter group $(t,m,r)\mapsto(e^{b_t\varsigma}t,\,e^{b_m\varsigma}m,\,e^{b_r\varsigma}r)$, $\varsigma\in\mathbb R$, with infinitesimal generator $b_tt\partial_t+b_mm\partial_m+b_rr\partial_r$. Subscripts $t,m,s,x$ on a function denote partial derivatives, primes the derivative with respect to the argument, and $i,j,k$ index mesh nodes (Section \ref{sec:num}). Sans-serif letters are local to one subsection ($\mathsf p,\mathsf q,\mathsf Q,\mathsf A,\mathsf B,\mathsf C,\mathsf h,\mathsf W$ in Section \ref{sec:exact}; $\mathsf m$, $\mathsf H,\mathsf M,\mathsf J,\mathsf L,\mathsf N$ in Section \ref{sec:num}).
\begingroup\footnotesize\setlength{\tabcolsep}{3pt}\renewcommand{\arraystretch}{1.05}
\begin{longtable}{@{}>{\raggedright\arraybackslash}p{3.6cm}>{\raggedright\arraybackslash}p{9.5cm}>{\raggedright\arraybackslash}p{2.1cm}@{}}
\caption{Notation by role.}\label{tab:notation}\\
\toprule Symbol & Meaning & Defined in\\\midrule
\endfirsthead
\multicolumn{3}{@{}l}{\emph{Table \thetable\ (continued)}}\\
\toprule Symbol & Meaning & Defined in\\\midrule
\endhead
\bottomrule
\endfoot
\multicolumn{3}{@{}l}{\emph{Variables}}\\
$t$, $m$, $M$ & time; Lagrangian label (mass enclosed by the shell); total mass & \S\ref{sec:model}\\
$s$, $x$, $\upsilon$, $y$ & similarity variable; comoving radius of a profile; rescaled dust time $t/t_{\rm ff}(m)$; Morse variable & Prop. \ref{prop:red}, \eqref{eq:prof}, \eqref{eq:uode}, Prop. \ref{prop:static}\\
$r(t,m)$, $a(t)$, $x(m)$ & shell radius; scale factor of the background or of a homologous star $r=a\,x(m)$; profile with surface value $x_s$ & \eqref{eq:model}, Thm \ref{thm:hom}\\
$R,Y,\varphi$; $u,z,\psi$ & profile functions of invariant solutions and the uniform factor; dust functions & Prop. \ref{prop:red}, Thm \ref{thm:crossing}\\
\multicolumn{3}{@{}l}{\emph{Given functions and constants}}\\
$\Lambda(t)$, $\Lambda_0$, $\Lambda_{\rm c}$; $k,t_0$ & dark-energy term (acceleration $\Lambda r$); constant value; cosmological constant, $\Lambda_0=\Lambda_{\rm c}/3$; $\Lambda=k/(t-t_0)^2$ & \S\ref{sec:model}, Cor. \ref{cor:cases}\\
$\Ent$, $K$, $\sigma$; $G$, $\gamma$ & scaled entropy, $\Ent=Km^{\sigma}$; gravitation constant; adiabatic index $>1$ & \S\ref{sec:model}\\
$\lambda$, $a_s$; $\lambda_c$, $\lambda_d$ & separation constant ($\gamma=4/3$), $a_s=(\lambda/\Lambda_0)^{1/3}$; existence threshold of finite-surface profiles, discrete separation constant & Thm \ref{thm:hom}, Prop. \ref{prop:static}, Prop. \ref{prop:disc}\\
$w,p$; $A,c$ & equation of state and exponent $a\propto t^{p}$ of a background; amplitude of $r=Am^{1/3}t^{2/3}$ and constant of $r=a\,c\,m^{1/3}$ & Cor. \ref{cor:power}, Props \ref{prop:kt2}, \ref{prop:uniform}\\
$r_0,\alpha,t_{\rm ff},\Upsilon$; $\varepsilon$ & dust shell: initial radius, $r_0=m^\alpha$, free-fall time, $\Upsilon=t_{\rm ff}'/t_{\rm ff}$; $\varepsilon=\Lambda_0r_0^3/(2Gm)$ (in Prop. \ref{prop:static}: $a_s-a_0$) & \eqref{eq:dustvars}\\
$M_{\rm Edd}$, $R_{\rm st}$; $\kappa,\omega$; $t_c,c_*$ & Eddington mass of the $n=3$ polytrope; static radius $a_sx_s$; $\sqrt{3\Lambda_0}$ growth rate and $\sqrt{3|\Lambda_0|}$ frequency of the homologous mode; collapse time and its universal constant & \S\ref{sec:exact}, \eqref{eq:tc}, \eqref{eq:tcasym}\\
\multicolumn{3}{@{}l}{\emph{Symmetries and conservation laws}}\\
$X,\tau,\xi,\eta$; $c_0,c_1,c_4$; $f,g$ & generator and its components; its constants; coefficients of $\eta=f(t)r+g(t)$ & Thm \ref{thm:class}, Lemma \ref{lem:det}\\
$\mathcal C[\Ent]$; $X_t,X_m,X_d,X_\sigma,X_N,X_{1,2,3}$ & classifying expression; $\partial_t$, scalings $(b_t,b_m,b_r)=(0,3,1)$ and $(3,0,2)$ of $(t,m,r)\mapsto(e^{b_t\varsigma}t,e^{b_m\varsigma}m,e^{b_r\varsigma}r)$, the scaling \eqref{eq:Xsigma}, the Noether symmetry, generators of Prop. \ref{prop:opt} & \eqref{eq:C}, Cor. \ref{cor:cases}, Thm \ref{thm:noether}\\
$\varsigma,\vartheta$; $Q,T^t,T^m,B^t,B^m,\Omega$ & flow parameter; parameter of the mixed generators; characteristic, conserved current, divergence terms, weight $5c_4-3c_1$ & Prop. \ref{prop:opt}, \S\ref{sec:cons}\\
\multicolumn{3}{@{}l}{\emph{Fields, energies, stability}}\\
$P,\tilde\rho,e,\Pi$; $\Delta[r],F$ & pressure, density, internal energy density, pressure on an invariant form or profile; model operator and right-hand side & \S\ref{sec:model}, \eqref{eq:model}, \eqref{eq:F}\\
$\mathcal L,\mathcal E,E$; $K_{\rm kin},W,U,I,Q_{\rm int}$ & Lagrangian and energy density, total energy; its kinetic, gravitational and internal parts, $I=\int r^2\dd m$, $Q_{\rm int}=\int rr_t\dd m$; $\delta\mathcal L/\delta r$ variational derivative & Prop. \ref{prop:var}, Thm \ref{thm:virial}\\
$\mathcal H,\mathsf Q,\mathsf A,\mathsf B,\mathsf C,n_+,\nu$ & second variation about a static star, its form and coefficients, number of unstable directions; eigenvalue ($\nu>0$ unstable) & \eqref{eq:Qform}\\
$\mathsf p,\mathsf q,\Gamma_2,B_\pm,B,x_*$ & weights $\gamma\Pi x^4$, $\tilde\rho x^4$; second eigenvalue; Hardy functionals; splitting point & Prop. \ref{prop:gst}, Thm \ref{thm:linstab}\\
$V,\mathsf W,\mathsf h,\mathcal I_{\rm out},\mathcal I_{\rm near},\mathfrak R,\varrho,v$ & collapse-time asymptotics: potential, auxiliary quantities, distance $a_s-a$, $v=a/a_s$ & Prop. \ref{prop:static}\\
\multicolumn{3}{@{}l}{\emph{Discrete scheme}}\\
$N,h,\mathsf m,m_i,\Delta m_j,\mu_i,r_i,\bar r_i$ & cells, $h=1/N$, mesh map, nodes, cell masses, node masses, node radii, discrete equilibrium & \eqref{eq:scheme}, Prop. \ref{prop:consist}\\
$V_j,\mathcal J_j,P_j,E_d,\Phi,\mathcal U_j,\mathcal R_i,\lambda_d$ & cell volume, average of $r^2r_m$, cell pressure; discrete energy, potential, cell potential; residual & Props \ref{prop:disc}, \ref{prop:consist}\\
$\mathsf H,\mathsf M,\mathsf J,\theta_j,d_k$; $\mathsf L,\mathsf N,\varpi_k,\Theta$ & Hessian, mass matrix, Jacobian, eigenvalues of $\mathsf Hv=\theta\mathsf Mv$, pivots; path Laplacian, node weights, edge weights, eigenvalue of $\mathsf Lw=\Theta\mathsf Nw$ & Thm \ref{thm:spec}\\
\multicolumn{3}{@{}l}{\emph{Local to the appendices}}\\
$\iota,\mathsf E$; $\beta,\zeta,\mathcal P_{a,b,c},\Omega_{a,b,c}$; $\chi_{1,2},\Xi$ & determining system (A.1); defect formula (A.3); reductions (A.5) & App. \ref{app:der}\\
\end{longtable}
\endgroup

\begin{proposition}[Variational structure and energy balance]\label{prop:var}
Equation \eqref{eq:model} is the Euler-Lagrange equation of
\begin{equation}\label{eq:L}
\mathcal L=\tfrac12r_t^2+\frac{Gm}{r}+\tfrac12\Lambda(t)\,r^2-\frac{\Ent(m)}{\gamma-1}\,r^{2-2\gamma}r_m^{1-\gamma},
\end{equation}
that is $\delta\mathcal L/\delta r:=\partial_r\mathcal L-\D_t\partial_{r_t}\mathcal L-\D_m\partial_{r_m}\mathcal L=-\Delta[r]$. With $\mathcal E=\tfrac12r_t^2-Gm/r-\tfrac12\Lambda r^2+e$, one has for every $r\in C^2$ with $r,r_m>0$
\begin{equation}\label{eq:ebal}
\D_t\mathcal E+\D_m\bigl(r^2P\,r_t\bigr)=r_t\,\Delta[r]-\tfrac12\Lambda'(t)\,r^2 .
\end{equation}
Consequently, under $(\mathrm{H}3)$ on a classical solution the total energy $E=\int_I\mathcal E\dd m$ satisfies $\dot E=-\tfrac12\Lambda'(t)\,I(t)$ with $I=\int_Ir^2\dd m$; $E$ is conserved iff $\Lambda$ is constant (when $r\not\equiv0$).
\end{proposition}
\begin{proof}
\emph{Euler-Lagrange expression.} From \eqref{eq:L},
\begin{align}
\partial_{r_t}\mathcal L&=r_t, &
\partial_{r_m}\mathcal L&=\Ent\,r^{2-2\gamma}r_m^{-\gamma}=r^2P, \label{eq:dL1}\\
\partial_r\mathcal L&=-\frac{Gm}{r^2}+\Lambda r+2\,r\,r_mP, &
\D_m\bigl(r^2P\bigr)&=2\,r\,r_mP+r^2P_m, \label{eq:dL2}
\end{align}
so that
\begin{equation}
\frac{\delta\mathcal L}{\delta r}=\Bigl(-\frac{Gm}{r^2}+\Lambda r+2rr_mP\Bigr)-r_{tt}-\bigl(2rr_mP+r^2P_m\bigr)=-\Bigl(r_{tt}+\frac{Gm}{r^2}-\Lambda r+r^2P_m\Bigr)=-\Delta[r].
\end{equation}
\emph{Energy identity.} For the internal energy $e$ one has $\partial_re=-2\,r\,r_mP$ and $\partial_{r_m}e=-r^2P$. Therefore
\begin{align}
\D_t\mathcal E&=r_tr_{tt}+\frac{Gm\,r_t}{r^2}-\tfrac12\Lambda'r^2-\Lambda\,r\,r_t-2\,r\,r_mP\,r_t-r^2P\,r_{tm},\label{eq:Dt}\\
\D_m\bigl(r^2P\,r_t\bigr)&=r^2P\,r_{tm}+2\,r\,r_mP\,r_t+r^2P_m\,r_t .\label{eq:Dm}
\end{align}
Adding \eqref{eq:Dt} and \eqref{eq:Dm}, the terms in $r_{tm}$ and in $2rr_mPr_t$ cancel, and
\begin{equation}
\D_t\mathcal E+\D_m\bigl(r^2P\,r_t\bigr)=r_t\Bigl(r_{tt}+\frac{Gm}{r^2}-\Lambda r+r^2P_m\Bigr)-\tfrac12\Lambda'r^2=r_t\,\Delta[r]-\tfrac12\Lambda'r^2,
\end{equation}
which is \eqref{eq:ebal}.

\emph{Integral form.} On a classical solution $\Delta=0$, so integrating over $I=(0,M)$ gives
\begin{equation}
\dot E=-\tfrac12\Lambda'(t)\,I(t)-\Bigl[r^2P\,r_t\Bigr]_{m\to0}^{m\to M}.
\end{equation}
By $(\mathrm{H}3)$ the boundary term vanishes: at $m=0$ one has $r^2Pr_t=(r^3P)\,(r_t/r)\to0$, and at $m=M$ one has $P\to0$ with $r_t$ bounded. Hence $\dot E=-\tfrac12\Lambda'I$ (SymPy: $\mathrm{V}2$).
\end{proof}
\begin{remark}
For $\Lambda=0$ the identity \eqref{eq:ebal} reads $\D_t\mathcal E+\D_m(r^2Pr_t)=+r_t\Delta[r]$. The right-hand side has the sign $+$; in the first version of \cite[eq. (2.9)]{Sh26a} it was printed with a minus sign, corrected in the second version. This did not affect any conclusion there, since only $\Delta=0$ is used. The correct sign is the one consistent with the Noether identity \eqref{eq:Nid} below for $X=\partial_t$.
\end{remark}

\section{Lie point symmetries: classification with respect to \texorpdfstring{$\Lambda(t)$}{Lambda(t)}}\label{sec:lie}
We determine \emph{all} point symmetries of \eqref{eq:model} for arbitrary $\Lambda(t)$, $\Ent(m)$ and $\gamma$, in the manner of the classification of equations with arbitrary functions in \cite{ZMA23,SAJW25}. Writing the equation as $r_{tt}=F$ with $F$ from \eqref{eq:F}, the invariance condition is
\begin{equation}\label{eq:inv}
\eta^{tt}-\bigl(F_t\,\tau+F_m\,\xi+F_r\,\eta+F_{r_m}\,\eta^{m}+F_{r_{mm}}\,\eta^{mm}\bigr)\Big|_{r_{tt}=F}=0,
\end{equation}
with the prolongation coefficients $\eta^t=\D_t\eta-r_t\D_t\tau-r_m\D_t\xi$, $\eta^m=\D_m\eta-r_t\D_m\tau-r_m\D_m\xi$, $\eta^{tt}=\D_t\eta^t-r_{tt}\D_t\tau-r_{tm}\D_t\xi$ and $\eta^{mm}=\D_m\eta^m-r_{mm}\D_m\xi-r_{tm}\D_m\tau$. By $(\mathrm{H}4)$, the left side is a function of the free jet variables $(t,m,r,r_t,r_m,r_{tm},r_{mm})$, polynomial in $r_t,r_{tm},r_{mm}$, and the powers of $r_m$ that occur are $r_m^{1}$, $r_m^{0}$ and $r_m^{-\gamma+j}$, $j\in\{-2,\dots,2\}$. Splitting in these independent monomials gives the determining equations. We use the constants
\begin{equation}\label{eq:C}
\mathcal C[\Ent](m):=(2c_1-3c_4)\,m\,\Ent'(m)+2\bigl[c_1(\gamma-2)+c_4\bigr]\Ent(m),
\end{equation}
and call a power law $\Ent=Km^{\sigma}$ \emph{special} if $\sigma=2/3$.

\begin{theorem}[Classification of point symmetries]\label{thm:class}
Assume $(\mathrm{H}1)$, $(\mathrm{H}4)$ with $I$ and $J$ connected. Every point symmetry of \eqref{eq:model} has the form
\begin{equation}\label{eq:X}
X=(c_0+c_1t)\,\partial_t+(3c_4-2c_1)\,m\,\partial_m+c_4\,r\,\partial_r,\qquad c_0,c_1,c_4\in\mathbb R,
\end{equation}
where the constants satisfy
\begin{align}
\mathcal C[\Ent]&\equiv0\quad\text{on }I,\label{eq:classS}\\
(c_0+c_1t)\,\Lambda'(t)+2c_1\Lambda(t)&=0\quad\text{on }J.\label{eq:classL}
\end{align}
Conversely, every $X$ of the form \eqref{eq:X} satisfying \eqref{eq:classS}-\eqref{eq:classL} is a point symmetry. The defect of an arbitrary $X$ of the form \eqref{eq:X} is
\begin{equation}\label{eq:defect}
X^{(2)}\Delta\big|_{\Delta=0}=r^{1-2\gamma}r_m^{-\gamma-1}\Bigl[\gamma\,(r\,r_{mm}+2r_m^2)\,\mathcal C[\Ent]-r\,r_m\,\bigl(\mathcal C[\Ent]\bigr)'\Bigr]-r\,\bigl[(c_0+c_1t)\Lambda'+2c_1\Lambda\bigr].
\end{equation}
\end{theorem}
\begin{proof}
\emph{Step $1$ (structure).} The coefficients of the monomials $r_t^3$, $r_t^2$, $r_t^2r_m$, $r_tr_{tm}$, $r_{tm}$ (all with $r_m^0$ except the third), $r_tr_{mm}r_m^{-\gamma-2}$, $r_tr_{mm}r_m^{-\gamma-1}$, $r_{tm}r_m^{-\gamma}$, $r_{tm}r_m^{-\gamma-1}$, $r_{mm}r_m^{-\gamma}$, $r_{mm}r_m^{-\gamma-2}$ are, respectively,
\begin{equation}\label{eq:det1}
\begin{gathered}
-\tau_{rr},\quad \eta_{rr}-2\tau_{rt},\quad -\xi_{rr},\quad -2\xi_r,\quad -2\xi_t,\\
-\gamma(\gamma+1)r^{2-2\gamma}\Ent\,\tau_m,\quad -\gamma(\gamma+3)r^{2-2\gamma}\Ent\,\tau_r,\quad 2\gamma r^{2-2\gamma}\Ent\,\tau_r,\quad 2\gamma r^{2-2\gamma}\Ent\,\tau_m,\\
\gamma(1-\gamma)r^{2-2\gamma}\Ent\,\xi_r,\quad \gamma(\gamma+1)r^{2-2\gamma}\Ent\,\eta_m .
\end{gathered}
\end{equation}
They are computed for arbitrary $\tau,\xi,\eta$ in Appendix \ref{app:det} (Lemma \ref{lem:det}); they coincide with those of the case $\Lambda=0$ in \cite{Sh26a}, because the term $\Lambda r$ only contributes to the jet-free part. By Lemma \ref{lem:indep} all of them must vanish. Since $\Ent>0$ and $\gamma>1$, every numerical factor is non-zero, hence
\begin{equation}
\tau_r=\tau_m=0,\qquad \xi_r=\xi_t=0,\qquad \eta_m=0,\qquad \eta_{rr}=0,
\end{equation}
that is, $\tau=\tau(t)$, $\xi=\xi(m)$ and $\eta=f(t)\,r+g(t)$.

\emph{Step $2$ (inertia, gravity and $\Lambda$).} With these forms the remaining conditions are the five equations \eqref{eq:R1}-\eqref{eq:R5} of Lemma \ref{lem:det}. The first, \eqref{eq:R1}, is
\begin{equation}\label{eq:step2a}
2f'=\tau''.
\end{equation}
In \eqref{eq:R2} the functions $r^{-3},r^{-2},r,1$ are independent, so (for $m\neq0$, $G>0$)
\begin{equation}\label{eq:step2b}
g=0,\qquad \xi=m\,(3f-2\tau'),\qquad f''=\Lambda'\tau+2\Lambda\tau',
\end{equation}
and the remaining relation $g''-\Lambda g=0$ holds.

\emph{Step $3$ (time dependence).} Since $\xi=\xi(m)$ is independent of $t$, \eqref{eq:step2b} requires $\partial_t\bigl[m(3f-2\tau')\bigr]=0$, i.e.\ $3f'=2\tau''$. Combined with \eqref{eq:step2a},
\begin{equation}
3f'=2\tau''=4f'\quad\Longrightarrow\quad f'=0,\qquad \tau''=0 .
\end{equation}
Hence $f=c_4$, $\tau=c_0+c_1t$ and $\xi=(3c_4-2c_1)m$, which is \eqref{eq:X}. With $f''=0$ and $\tau'=c_1$, the last relation of \eqref{eq:step2b} becomes $0=\Lambda'(c_0+c_1t)+2c_1\Lambda$, which is \eqref{eq:classL}.

\emph{Step $4$ (pressure).} With $g=0$, \eqref{eq:R3} and \eqref{eq:R4} both say $\widetilde{\mathcal C}=0$, and \eqref{eq:R5} then follows. For the generator found,
\begin{align}
\widetilde{\mathcal C}&=\bigl[(3\gamma-1)c_4-(\gamma-1)(3c_4-2c_1)-2c_1\bigr]\Ent-(3c_4-2c_1)\,m\,\Ent'\notag\\
&=2\bigl[c_1(\gamma-2)+c_4\bigr]\Ent-(3c_4-2c_1)\,m\,\Ent'=\mathcal C[\Ent],
\end{align}
which is \eqref{eq:classS}.

\emph{Converse and defect.} If $X$ has the form \eqref{eq:X} and satisfies \eqref{eq:classS}-\eqref{eq:classL}, then $\tau,\xi,\eta$ have the form of Lemma \ref{lem:det}, the eighteen coefficients not among \eqref{eq:R1}-\eqref{eq:R5} vanish identically and \eqref{eq:R1}-\eqref{eq:R5} hold, so $X$ is a symmetry. The defect \eqref{eq:defect} of an arbitrary $X$ of the form \eqref{eq:X} is derived in Appendix \ref{app:defect}; it vanishes identically iff $\mathcal C\equiv0$ (the coefficients of $r\,r_{mm}$ and $r\,r_m$ are $\gamma\,\mathcal C$ and $-\mathcal C'$) and \eqref{eq:classL} holds. The case $\gamma=2$ is covered in Appendix \ref{app:steps}.
\end{proof}

\begin{figure}[H]\centering
\includegraphics[width=0.95\textwidth]{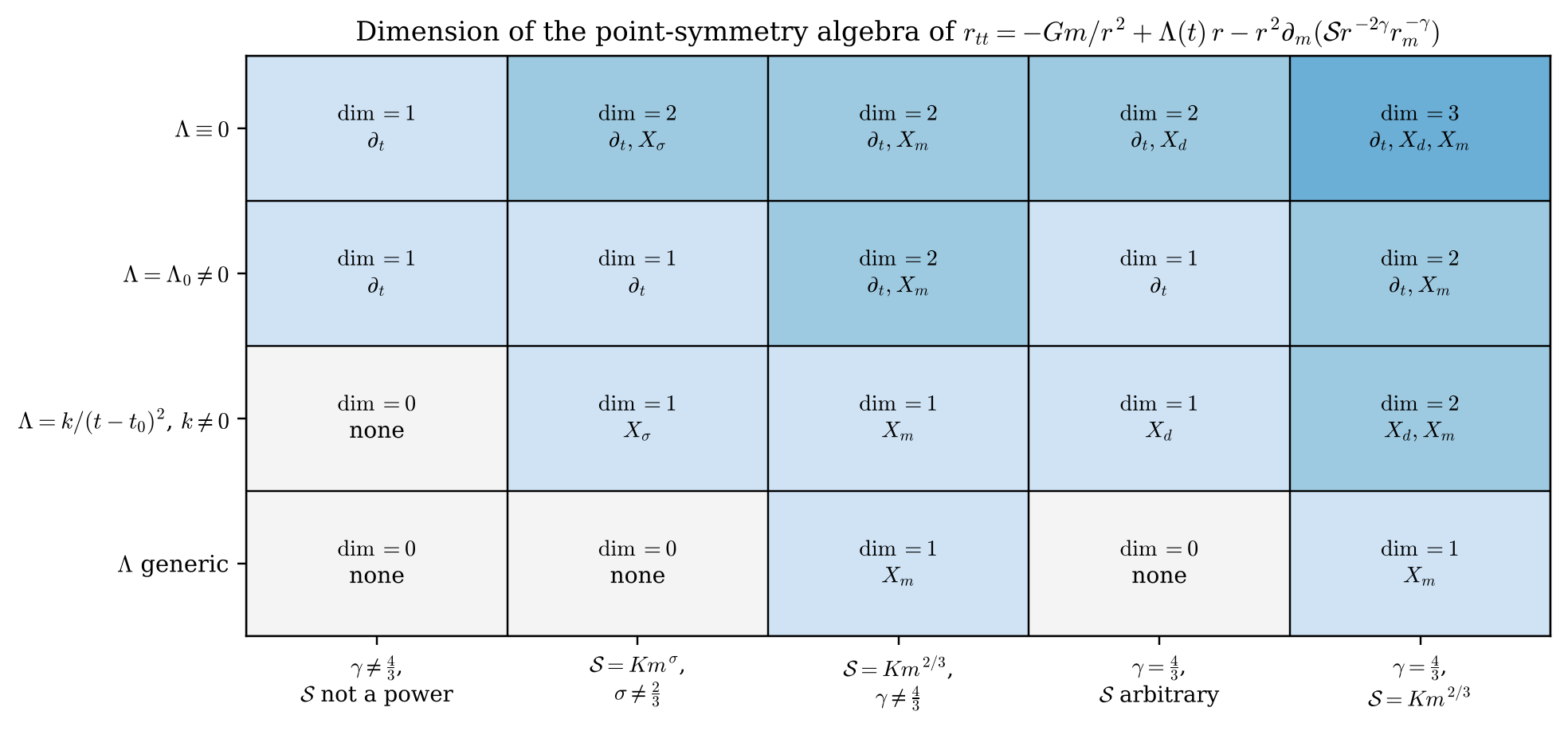}
\caption{Dimension of the point-symmetry algebra of \eqref{eq:model} for the four classes of $\Lambda(t)$ (rows) and five classes of $(\gamma,\Ent)$ (columns), with the generators of Corollary \ref{cor:cases}. The compatibility condition \eqref{eq:classL} removes $X_d$ and $X_\sigma$ for constant $\Lambda$ and everything but $X_m$ for generic $\Lambda$.}\label{fig:class}
\end{figure}

\begin{corollary}[Algebras]\label{cor:cases}
Under the hypotheses of Theorem \ref{thm:class} the following holds; the generators are $X_t=\partial_t$, $X_m=3m\partial_m+r\partial_r$ (mass scaling), $X_d=3(t-t_0)\partial_t+2r\partial_r$ (dilation) and
\begin{equation}\label{eq:Xsigma}
X_\sigma=(t-t_0)\partial_t+c_4r\partial_r+(3c_4-2)m\partial_m,\qquad c_4=\frac{2(\gamma+\sigma-2)}{3\sigma-2}\quad(\Ent=Km^{\sigma},\ \sigma\ne\tfrac23).
\end{equation}
\begin{enumerate}
\item[$(\mathrm a)$] \emph{$\Lambda$ arbitrary} (neither constant nor of the form $k/(t-t_0)^2$): $c_0=c_1=0$; the algebra is $\langle X_m\rangle$ if $\Ent=Km^{2/3}$, for any $\gamma$, and trivial otherwise.
\item[$(\mathrm b)$] \emph{$\Lambda\equiv\Lambda_0\ne0$}: $c_1=0$; the algebra is $\langle X_t\rangle$, extended by $X_m$ iff $\Ent=Km^{2/3}$. In particular, no dilation or scaling in $t$ survives.
\item[$(\mathrm c)$] \emph{$\Lambda=k/(t-t_0)^2$, $k\ne0$}: $c_0=-c_1t_0$. The algebra is $\langle X_\sigma\rangle$ for $\Ent=Km^\sigma$, $\sigma\ne2/3$; $\langle X_m\rangle$ for $\Ent=Km^{2/3}$, $\gamma\ne4/3$; $\langle X_d\rangle$ for $\gamma=4/3$ and $\Ent$ not $Km^{2/3}$; $\langle X_d,X_m\rangle$ (abelian) for $\gamma=4/3$, $\Ent=Km^{2/3}$; and trivial for $\gamma\ne4/3$ with $\Ent$ not a power law.
\item[$(\mathrm d)$] \emph{$\Lambda\equiv0$}: the five cases of \cite{Sh26a}: $\langle X_t\rangle$ for $\gamma\ne4/3$, $\Ent$ not a power law; $\langle X_t,X_\sigma\rangle$ for $\Ent=Km^\sigma$, $\sigma\neq2/3$; $\langle X_t,X_m\rangle$ for $\Ent=Km^{2/3}$, $\gamma\ne4/3$; $\langle X_t,X_d\rangle$ for $\gamma=4/3$; and the three-dimensional algebra $\langle X_t,X_d,X_m\rangle$ for $\gamma=4/3$, $\Ent=Km^{2/3}$ ($t_0=0$).
\end{enumerate}
\end{corollary}
\begin{proof}
\emph{Admissible pairs $(c_0,c_1)$.} Condition \eqref{eq:classL} gives three cases: if $c_1\ne0$, then with $t_0=-c_0/c_1$
\begin{equation}
(t-t_0)\Lambda'+2\Lambda=0\quad\Longleftrightarrow\quad \Lambda=\frac{k}{(t-t_0)^2};
\end{equation}
if $c_1=0$ and $c_0\ne0$, then $\Lambda'=0$; if $c_0=c_1=0$ there is no condition. Hence the admissible pairs are $\{(0,0)\}$ for generic $\Lambda$, $\{(c_0,0)\}$ for $\Lambda\equiv\Lambda_0\neq0$, $\{(-c_1t_0,c_1)\}$ for $\Lambda=k(t-t_0)^{-2}$ with $k\ne0$, and all $(c_0,c_1)$ for $\Lambda\equiv0$.

\emph{Entropy conditions.} For a power law $\Ent=Km^\sigma$ the expression \eqref{eq:C} is
\begin{equation}
\mathcal C[Km^\sigma]=Km^\sigma\Bigl[2c_1(\sigma+\gamma-2)-c_4(3\sigma-2)\Bigr].
\end{equation}
For $\sigma\ne2/3$ it vanishes iff $c_4=2c_1(\sigma+\gamma-2)/(3\sigma-2)$, which gives \eqref{eq:Xsigma}. For $\sigma=2/3$ it reduces to $2c_1(\gamma-\tfrac43)\,Km^{2/3}$, so $c_1=0$ unless $\gamma=4/3$, and $c_4$ is free. If $\Ent$ is not a power law, then $m\Ent'$ and $\Ent$ are linearly independent, and \eqref{eq:classS} forces both coefficients to vanish:
\begin{equation}
2c_1-3c_4=0,\qquad c_1(\gamma-2)+c_4=0\quad\Longrightarrow\quad c_1\bigl(\gamma-\tfrac43\bigr)=0 .
\end{equation}
Combining these with the admissible pairs gives (a)-(d). Each cell of Figure \ref{fig:class} was confirmed by a numerical nullspace computation of polynomial symmetries (check $\mathrm{V}7$).
\end{proof}

\begin{remark}[Why $X_m$ is robust]
The mass scaling $(m,r)\mapsto(e^{3\varsigma}m,\,e^{\varsigma}r)$, $\varsigma\in\mathbb R$, leaves $t$ fixed, so it does not see the time dependence of $\Lambda$; it is a symmetry iff $\Ent\propto m^{2/3}$, that is, iff the entropy scales like the pressure of a uniform sphere. All its invariant solutions are uniform, $r=m^{1/3}\varphi(t)$ (Proposition \ref{prop:red}(b)). Uniform solutions with constant entropy exist for every $\Lambda(t)$ for a different reason, namely that the pressure force vanishes (Proposition \ref{prop:uniform}).
\end{remark}

\begin{proposition}[Optimal system for the three-dimensional algebra]\label{prop:opt}
Let $\Lambda\equiv0$, $\gamma=4/3$, $\Ent=Km^{2/3}$ and $X_1=\partial_t$, $X_2=3t\partial_t+2r\partial_r$, $X_3=3m\partial_m+r\partial_r$. Then $[X_1,X_2]=3X_1$, $[X_1,X_3]=[X_2,X_3]=0$, and an optimal system of one-dimensional subalgebras is
\[
\langle X_3\rangle,\qquad \langle X_1+\vartheta X_3\rangle,\qquad \langle X_2+\vartheta X_3\rangle\qquad(\vartheta\in\mathbb R).
\]
\end{proposition}
\begin{proof}
The adjoint action is $\mathrm{Ad}(\exp\varsigma X_1)X_2=X_2-3\varsigma X_1$ and $\mathrm{Ad}(\exp\varsigma X_2)X_1=e^{3\varsigma}X_1$, and $X_3$ is central. Let $V=v_1X_1+v_2X_2+v_3X_3$. If $v_2\ne0$, the choice $\varsigma=v_1/(3v_2)$ removes $X_1$ and gives $v_2\,(X_2+(v_3/v_2)X_3)$. If $v_2=0$ and $v_1\ne0$, $\mathrm{Ad}(\exp\varsigma X_2)$ rescales $v_1$ by a positive factor, so $V\sim X_1+\vartheta X_3$ after multiplication by a constant. If $v_1=v_2=0$ one has $X_3$.
\end{proof}

\begin{proposition}[Invariant solutions]\label{prop:red}
Let $\Pi$ denote the pressure $\Ent r^{-2\gamma}r_m^{-\gamma}$ evaluated on the invariant form.
\begin{enumerate}
\item[$(\mathrm a)$] $X_t$ ($\Lambda\equiv\Lambda_0$): $r=R(m)$ solves $R^2\Pi_m=\Lambda_0R-Gm/R^2$ (hydrostatic equilibrium with a cosmological term).
\item[$(\mathrm b)$] $X_m$ ($\Ent=Km^{2/3}$): $r=m^{1/3}\varphi(t)$ solves $\varphi''=\Lambda(t)\varphi-G/\varphi^2-\tfrac23\,3^{\gamma}K\varphi^{2-3\gamma}$.
\item[$(\mathrm c)$] $X_d$ ($\gamma=4/3$, $\Lambda=k/t^2$, $t_0=0$): $r=t^{2/3}R(m)$ solves $R^2\Pi_m=(\tfrac29+k)R-Gm/R^2$.
\item[$(\mathrm d)$] $X_\sigma$ with $\Ent\equiv K$ ($\sigma=0$), $\Lambda=k/t^2$: $r=t^{2-\gamma}R(s)$, $s=mt^{3\gamma-4}$, where
\begin{equation}\label{eq:ss}
(3\gamma-4)^2s^2R_{ss}+(3\gamma-4)(\gamma-1)\,sR_s+\bigl[(\gamma-1)(\gamma-2)-k\bigr]R+\frac{Gs}{R^2}+R^2\Pi_s=0 .
\end{equation}
\item[$(\mathrm e)$] The mixed generators of Proposition \ref{prop:opt}: $r=e^{\vartheta t}Y(s)$, $s=me^{-3\vartheta t}$ for $X_1+\vartheta X_3$, and $r=t^{(2+\vartheta)/3}Y(s)$, $s=mt^{-\vartheta}$ for $X_2+\vartheta X_3$, reduce the PDE to
\begin{align*}
\vartheta^2\bigl(9s^2Y''+3sY'+Y\bigr)+\frac{Gs}{Y^2}+Y^2\Pi_s&=0,\\
\vartheta^2s^2Y''+\tfrac{\vartheta^2-\vartheta}{3}\,sY'+\tfrac{\vartheta^2+\vartheta-2}{9}\,Y+\frac{Gs}{Y^2}+Y^2\Pi_s&=0,
\end{align*}
with $\Pi=Ks^{2/3}Y^{-8/3}Y'^{-4/3}$.
\end{enumerate}
\end{proposition}
\begin{proof}
Substitute the invariant forms into $\Delta[r]=0$ and divide by the common power of $t$; the chain-rule computations for (a)-(e) are written out in Appendix \ref{app:red}, and were also verified symbolically for arbitrary profile functions (checks $\mathrm{S}5$, $\mathrm{V}8$, $\mathrm{V}13$, $\mathrm{V}14$ and the script \texttt{reductions.py}).
\end{proof}

\section{Conservation laws, balance laws and virial identities}\label{sec:cons}
A point symmetry $X$ is a \emph{Noether (divergence) symmetry} of \eqref{eq:L} if $X^{(1)}\mathcal L+\mathcal L\,(\D_t\tau+\D_m\xi)=\D_tB^t+\D_mB^m$ for some functions $B^t,B^m$. Then, with $Q=\eta-\tau r_t-\xi r_m$,
\begin{equation}\label{eq:Tcur}
T^t=\tau\mathcal L+\partial_{r_t}\mathcal L\,Q-B^t,\qquad T^m=\xi\mathcal L+\partial_{r_m}\mathcal L\,Q-B^m,\qquad \D_tT^t+\D_mT^m=Q\,\Delta[r],
\end{equation}
so $(T^t,T^m)$ is conserved on solutions (the identity is proved in Lemma \ref{lem:noether}; see also \cite{Noether18,Olver93,AncoBluman02}). Noether classifications of this kind are standard for variational equations with power-law nonlinearity \cite{Mothibi25,SAAJ25}, and conservation laws of Lie-symmetric models were derived by the same route in \cite{SAM23,ASDCJ24}; alternative constructions use partial Lagrangians \cite{KaraMahomed06} and nonlinear self-adjointness \cite{Ibragimov07,FPM26}, which for a variational equation such as \eqref{eq:model} reduces to Noether's theorem. For $X=\partial_t$ one has $Q=-r_t$ and $T^t=-\mathcal E$, which reproduces \eqref{eq:ebal} for constant $\Lambda$.
\begin{theorem}[Noether symmetries and a conservation law]\label{thm:noether}
Assume the hypotheses of Theorem \ref{thm:class} and let $X$ be as in \eqref{eq:X} satisfying \eqref{eq:classS}-\eqref{eq:classL}. Then
\begin{equation}\label{eq:weight}
X^{(1)}\mathcal L+\mathcal L\,(\D_t\tau+\D_m\xi)=\Omega\,\mathcal L,\qquad \Omega=5c_4-3c_1 ,
\end{equation}
and $X$ is a Noether symmetry iff $\Omega=0$. The Noether symmetries are therefore
\begin{enumerate}
\item[$(\mathrm i)$] $X=c_0\partial_t$ with $c_0\Lambda'=0$ (that is $\Lambda$ constant), giving conservation of the energy $E$;
\item[$(\mathrm{ii})$] $X_N=5(t-t_0)\partial_t-m\partial_m+3r\partial_r$ ($c_1=5$, $c_4=3$), which requires $\Ent=Km^{14-10\gamma}$ and $\Lambda=k(t-t_0)^{-2}$ with $k\in\mathbb R$ ($k=0$ allowed), for which
\begin{align}
T^t&=5(t-t_0)\mathcal L+r_t\,Q,\qquad T^m=-m\mathcal L+\Ent r^{2-2\gamma}r_m^{-\gamma}\,Q,\label{eq:TtTm}\\
Q&=3r-5(t-t_0)r_t+m\,r_m,\qquad \D_tT^t+\D_mT^m=Q\,\Delta[r]\label{eq:Nid}
\end{align}
holds identically, so $\D_tT^t+\D_mT^m=0$ on classical solutions.
\end{enumerate}
No other point symmetry is variational.
\end{theorem}
\begin{proof}
\emph{Weights of the three parts of $\mathcal L$.} With $\eta^t=(c_4-c_1)r_t$ and $\D_t\tau+\D_m\xi=3c_4-c_1$, the kinetic and gravitational parts give
\begin{align}
X^{(1)}\bigl(\tfrac12r_t^2\bigr)+\tfrac12r_t^2(3c_4-c_1)&=(c_4-c_1)r_t^2+\tfrac12(3c_4-c_1)r_t^2=\tfrac12\,(5c_4-3c_1)\,r_t^2,\\
X^{(1)}\Bigl(\frac{Gm}{r}\Bigr)+\frac{Gm}{r}(3c_4-c_1)&=\frac{G(3c_4-2c_1)m}{r}-\frac{c_4Gm}{r}+\frac{(3c_4-c_1)Gm}{r}=(5c_4-3c_1)\frac{Gm}{r}.
\end{align}
For the new term, $X^{(1)}\bigl(\tfrac12\Lambda r^2\bigr)=\tfrac12\tau\Lambda'r^2+\Lambda r\,\eta=\tfrac12r^2(\tau\Lambda'+2c_4\Lambda)$, so
\begin{equation}
X^{(1)}\bigl(\tfrac12\Lambda r^2\bigr)+\tfrac12\Lambda r^2(3c_4-c_1)=\tfrac12r^2\bigl[\tau\Lambda'+(5c_4-c_1)\Lambda\bigr]=\tfrac12\,(5c_4-3c_1)\,\Lambda r^2,
\end{equation}
where \eqref{eq:classL}, $\tau\Lambda'=-2c_1\Lambda$, was used. The pressure part has weight $5c_4-3c_1$ iff $\mathcal C[\Ent]=0$ \cite{Sh26a}. Adding the four parts gives \eqref{eq:weight} with $\Omega=5c_4-3c_1$.

\emph{Noether symmetries.} If $\Omega\ne0$ and the Noether condition held, applying the Euler operator to \eqref{eq:weight} would give $\Omega\,\delta\mathcal L/\delta r=0$, contradicting $\delta\mathcal L/\delta r=-\Delta\not\equiv0$. For $\Omega=0$ we have $c_4=\tfrac35c_1$. If $c_1=0$, then $c_4=0$ and $X=c_0\partial_t$ with $c_0\Lambda'=0$, which is (i). If $c_1\neq0$, normalising $c_1=5$ gives $X_N$; then $\mathcal C[\Ent]=0$ forces $\Ent=Km^{14-10\gamma}$ (insert $c_4/c_1=3/5$ in \eqref{eq:Xsigma}: $\sigma=14-10\gamma$), and \eqref{eq:classL} forces $\Lambda=k(t-t_0)^{-2}$. The identity \eqref{eq:Nid} was verified symbolically for $\gamma=7/5,\,6/5,\,3/2$ with symbolic $k$ and $K$ (check $\mathrm{V}3$); it fails off the line ($\Ent=Km$) and for an incompatible $\Lambda=1/t$ (controls).
\end{proof}
For $k=0$ this is the conservation law of \cite{Sh26a}; the new content is that it survives exactly for the scale-invariant dark-energy term $\Lambda=k/(t-t_0)^2$. No integral conservation law follows from $X_N$ because its flux does not vanish at $m=M$ (the mass label moves).

\begin{theorem}[Virial and dilation identities]\label{thm:virial}
Let $r$ be a classical solution satisfying $(\mathrm{H}3)$ and define $K_{\rm kin}=\tfrac12\int r_t^2\dd m$, $W=-G\int(m/r)\dd m$, $U=\int e\dd m$, $I=\int r^2\dd m$, $Q_{\rm int}=\int rr_t\dd m$. Then
\begin{equation}\label{eq:virial}
\tfrac12\ddot I=2K_{\rm kin}+W+3(\gamma-1)U+\Lambda I=3(\gamma-1)E+(5-3\gamma)K_{\rm kin}+(4-3\gamma)W+\tfrac{3\gamma-1}{2}\Lambda I .
\end{equation}
If moreover $\gamma=4/3$ and $\Lambda=k/(t-t_0)^2$ ($k\in\mathbb R$), then
\begin{equation}\label{eq:dil}
\frac{\mathrm d}{\mathrm dt}\Bigl(2Q_{\rm int}-3(t-t_0)E\Bigr)=\int_I\mathcal L\dd m=K_{\rm kin}-W-U+\tfrac12\Lambda I .
\end{equation}
\end{theorem}
\begin{proof}
\emph{Pointwise virial identity.} On a solution, $r_{tt}=-Gm/r^2+\Lambda r-r^2P_m$, and
\begin{equation}
r\cdot r^2P_m=(r^3P)_m-3r^2r_mP,\qquad r^2r_mP=(\gamma-1)\,e .
\end{equation}
Hence $r\,r_{tt}=-Gm/r+\Lambda r^2-(r^3P)_m+3(\gamma-1)e$ and
\begin{equation}
\D_t(rr_t)=r_t^2-\frac{Gm}{r}+\Lambda r^2-(r^3P)_m+3(\gamma-1)e
\end{equation}
(check $\mathrm{V}5$). Integrating over $I$ and using $(\mathrm{H}3)$ gives the first form of \eqref{eq:virial}. Substituting $U=E-K_{\rm kin}-W+\tfrac12\Lambda I$ gives the second:
\begin{align}
\tfrac12\ddot I&=2K_{\rm kin}+W+3(\gamma-1)\bigl(E-K_{\rm kin}-W+\tfrac12\Lambda I\bigr)+\Lambda I\notag\\
&=3(\gamma-1)E+(5-3\gamma)K_{\rm kin}+(4-3\gamma)W+\tfrac{3\gamma-1}{2}\Lambda I .
\end{align}

\emph{Dilation identity.} Put $t_0=0$ and $\gamma=4/3$. The identity \eqref{eq:dilid} of Appendix \ref{app:noether} holds for every $\Lambda(t)$ and every $r\in C^2$ with $r,r_m>0$; its right-hand side is $(2r-3tr_t)\Delta[r]+\tfrac32(t\Lambda'+2\Lambda)r^2$. For $\Lambda=k/t^2$ one has $t\Lambda'+2\Lambda=0$, and on a solution $\Delta[r]=0$, so the right-hand side vanishes. Integrating over $I$ and using $(\mathrm{H}3)$ (the flux $2r^3P-3tr^2Pr_t$ tends to $0$ at both ends, because $r^3P\to0$ and $r_t/r$ is bounded at $m=0$, and $P\to0$ with $r_t$ bounded at $m=M$) gives \eqref{eq:dil}; its right-hand side is the integrated Lagrangian, $\Omega=1$ times $\int\mathcal L\dd m$. For a general $\Lambda(t)$ the same computation gives the additional term $\tfrac32\int(t\Lambda'+2\Lambda)r^2\dd m=\tfrac32(t\Lambda'+2\Lambda)I$ on the right-hand side of \eqref{eq:dil}.
\end{proof}

\section{Exact solutions}\label{sec:exact}
The symmetries of Section \ref{sec:lie} select the solutions below.

\subsection{Uniform solutions: the \texorpdfstring{$\Lambda$}{Lambda}-Einstein-de Sitter family}
\begin{figure}[H]\centering
\includegraphics[width=0.98\textwidth]{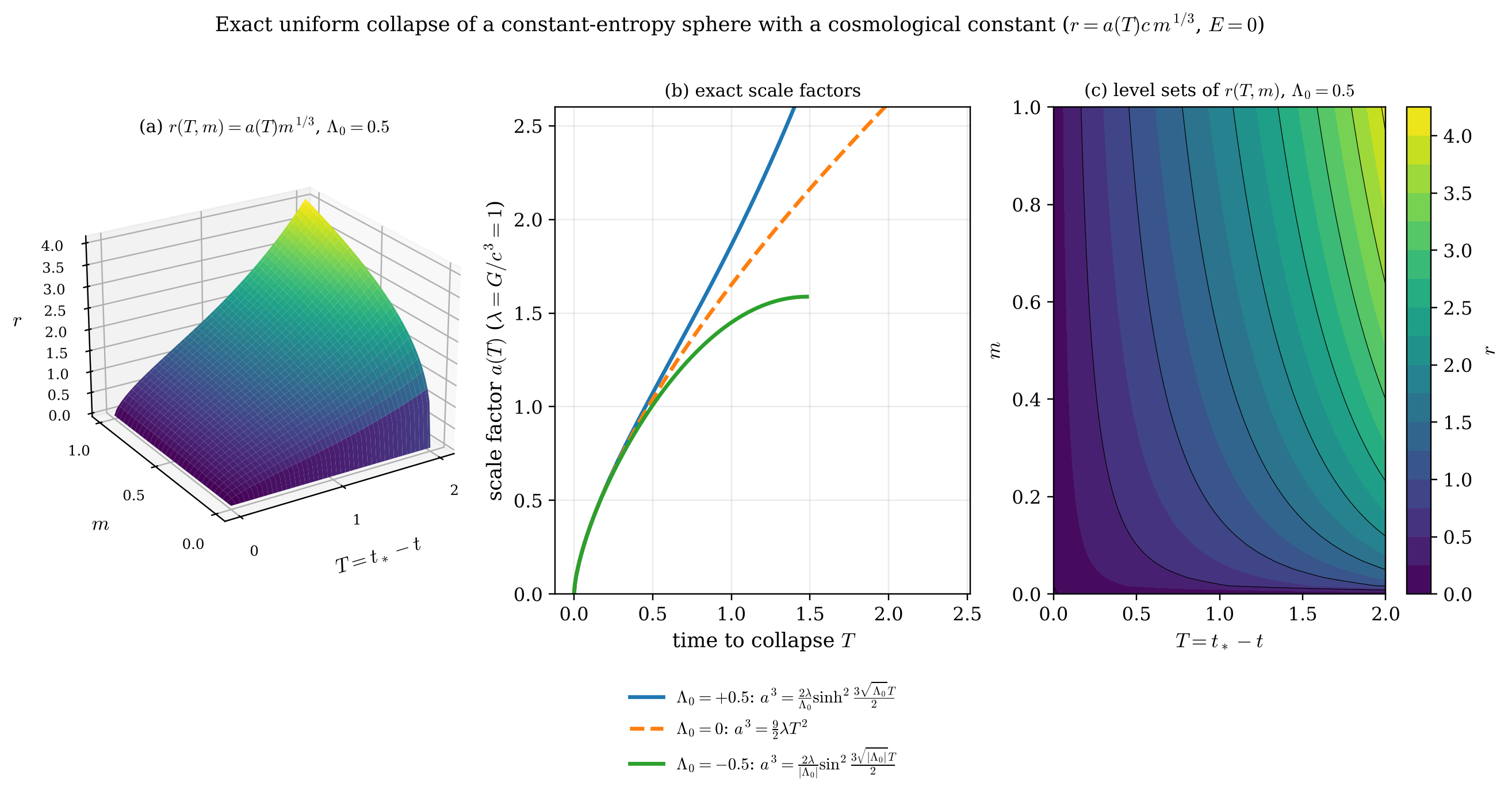}
\caption{Exact uniform collapse of Proposition \ref{prop:uniform} ($\lambda=G/c^3=1$, zero energy). (a) Surface $r(T,m)=a(T)m^{1/3}$ for $\Lambda_0=0.5$ (here $c=1$). (b) The three scale factors \eqref{eq:LEdS}; the curve for $\Lambda_0=-0.5$ ends at $T=\pi/(3\sqrt{|\Lambda_0|})=1.48$. (c) Level sets of $r(T,m)$ for $\Lambda_0=0.5$.}\label{fig:ledS}
\end{figure}

For constant $\Lambda$ the equation \eqref{eq:aode} below is the top-hat (uniform-density) model of spherical collapse in a background with a cosmological constant \cite{Lahav91,MotaBruck04}; we record it because the same ordinary differential equation governs every homologous motion (Theorem \ref{thm:hom}).
\begin{proposition}[Uniform collapse]\label{prop:uniform}
Let $\Ent\equiv K>0$ (any $\gamma>1$) and $c>0$. Then $r=a(t)\,c\,m^{1/3}$, $a>0$, is a classical solution of \eqref{eq:model} on $m>0$ iff
\begin{equation}\label{eq:aode}
a''=\Lambda(t)\,a-\frac{\lambda}{a^2},\qquad \lambda=\frac{G}{c^3}.
\end{equation}
The density $\tilde\rho=3/(c^3a^3)$ is uniform, and the pressure force vanishes. For $\Lambda\equiv\Lambda_0$ and the first integral $a'^2=2\lambda/a+\Lambda_0a^2$ (zero energy), the solutions that reach $a=0$ at the time $t_*$ are, with $T=t_*-t$,
\begin{equation}\label{eq:LEdS}
a(T)^3=\begin{cases}\dfrac{2\lambda}{\Lambda_0}\,\sinh^2\!\Bigl(\dfrac{3\sqrt{\Lambda_0}}2\,T\Bigr),&\Lambda_0>0,\\[2mm] \dfrac92\,\lambda\,T^2,&\Lambda_0=0,\\[2mm] \dfrac{2\lambda}{|\Lambda_0|}\,\sin^2\!\Bigl(\dfrac{3\sqrt{|\Lambda_0|}}2\,T\Bigr),&\Lambda_0<0,\ 0<T<\dfrac{\pi}{3\sqrt{|\Lambda_0|}}.\end{cases}
\end{equation}
Near $T=0$ all three behave like the Einstein-de Sitter law, $\tilde\rho\simeq2/(3GT^2)$.
\end{proposition}
\begin{proof}
For $r=a\,c\,m^{1/3}$ one has
\begin{equation}
r_m=\tfrac13\,a\,c\,m^{-2/3},\qquad J=r^2r_m=\tfrac13a^3c^3\ \text{(uniform)},
\end{equation}
so $P=\Ent J^{-\gamma}$ is uniform and $P_m=0$. Then \eqref{eq:model} reduces to
\begin{equation}
c\,m^{1/3}a''=-\frac{Gm}{a^2c^2m^{2/3}}+\Lambda\,a\,c\,m^{1/3},
\end{equation}
and dividing by $c\,m^{1/3}$ gives \eqref{eq:aode}. For the zero-energy integral put $u=a^{3/2}$:
\begin{equation}
a'^2=\frac{2\lambda}{a}+\Lambda_0a^2\quad\Longrightarrow\quad u'^2=\tfrac94\,a\,a'^2=\tfrac94\bigl(2\lambda+\Lambda_0u^2\bigr).
\end{equation}
The solution vanishing at $T=0$ is
\begin{equation}
u=\sqrt{\frac{2\lambda}{\Lambda_0}}\,\sinh\!\Bigl(\tfrac32\sqrt{\Lambda_0}\,T\Bigr),
\end{equation}
and similarly for $\Lambda_0\le0$; the equation is invariant under $t\mapsto-t$. All three expressions in \eqref{eq:LEdS} were checked symbolically (checks $\mathrm{S}1$, $\mathrm{S}2$) and with Maxima (check $\mathrm{M}1$).
\end{proof}
Figure \ref{fig:ledS} shows the three solutions: for $\Lambda_0>0$ the repulsion delays the collapse (a larger $a$ at fixed $T$), for $\Lambda_0<0$ the solution reaches a maximum radius and turns around.

\subsection{The scale-invariant dark-energy term \texorpdfstring{$\Lambda=k/t^2$}{Lambda=k/t squared}}
\begin{figure}[H]\centering
\includegraphics[width=0.98\textwidth]{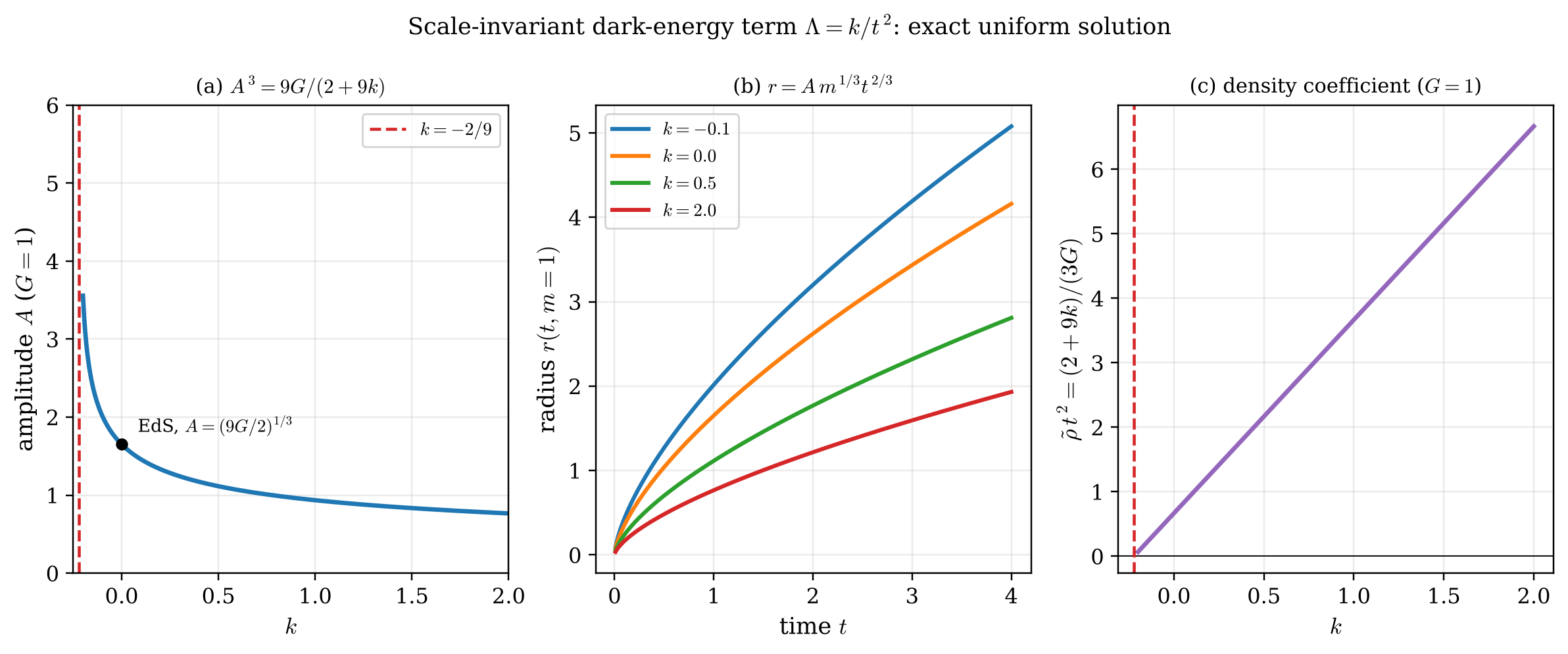}
\caption{Exact uniform solution $r=Am^{1/3}t^{2/3}$ for $\Lambda=k/t^2$ ($G=1$). (a) Amplitude $A=(9/(2+9k))^{1/3}$ versus $k$, with the asymptote $k=-2/9$ and the Einstein-de Sitter point. (b) Radius of the shell $m=1$ for $k=-0.1,0,0.5,2$. (c) Density coefficient $\tilde\rho\,t^2=(2+9k)/3$.}\label{fig:kt2}
\end{figure}

\begin{proposition}[Dilation-invariant uniform solution]\label{prop:kt2}
Let $\Ent\equiv K>0$ and $\Lambda=k/t^2$. Then $r=A\,m^{1/3}t^{2/3}$ is a classical solution iff $2+9k>0$ and
\begin{equation}\label{eq:A3}
A^3=\frac{9G}{2+9k},\qquad \tilde\rho=\frac{2+9k}{3G\,t^2}.
\end{equation}
\end{proposition}
\begin{proof}
For $r=Am^{1/3}t^{2/3}$ the terms of \eqref{eq:model} are
\begin{equation}
r_{tt}=-\tfrac29\,A\,m^{1/3}t^{-4/3},\qquad \frac{Gm}{r^2}=\frac{G}{A^2}\,m^{1/3}t^{-4/3},\qquad \Lambda r=k\,A\,m^{1/3}t^{-4/3},
\end{equation}
and the pressure force vanishes. Hence
\begin{equation}
-\tfrac29A=-\frac{G}{A^2}+kA\quad\Longleftrightarrow\quad A^3=\frac{G}{k+\tfrac29}=\frac{9G}{2+9k},
\end{equation}
which has a positive solution iff $2+9k>0$ (checks $\mathrm{S}3$, $\mathrm{M}2$).
\end{proof}
For $k=0$ this is the Einstein-de Sitter solution $A^3=9G/2$; a repulsive $k>0$ lowers the amplitude $A$ and raises the density coefficient $\tilde\rho\,t^2$ by the factor $(2+9k)/2$ (since $\tilde\rho=3/(A^3t^2)$), and for $k\le-2/9$ no solution of this form exists (Figure \ref{fig:kt2}). For $\gamma=4/3$ this uniform solution is, by Proposition \ref{prop:red}(c), a special case of a family of dilation-invariant solutions $r=t^{2/3}R(m)$ whose profile equation is that of a polytrope with the eigenvalue $\tfrac29+k$.

\subsection{Expanding backgrounds and power-law cosmologies}\label{sec:cosmo}
\begin{figure}[H]\centering
\includegraphics[width=0.98\textwidth]{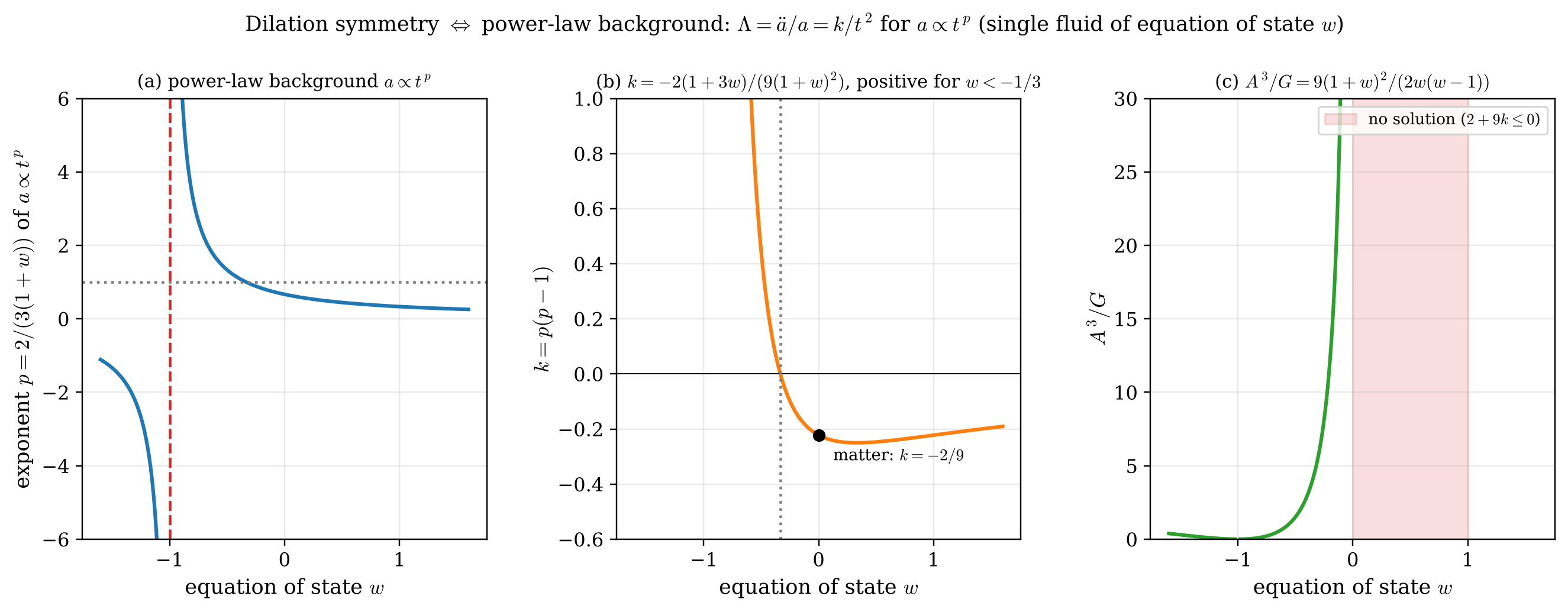}
\caption{Power-law backgrounds. (a) Exponent $p=2/(3(1+w))$ of $a\propto t^{p}$ (dashed: $w=-1$). (b) Coefficient $k=p(p-1)=-2(1+3w)/(9(1+w)^2)$ of $\Lambda=k/t^2$; it vanishes at $w=-1/3$ and equals $-2/9$ for matter. (c) Amplitude $A^3/G=9(1+w)^2/(2w(w-1))$ of the uniform solution; the shaded band $0\le w\le1$ has no solution.}\label{fig:cosmo}
\end{figure}

The time dependence of $\Lambda$ can be traded for an expanding frame. Let $a(t)>0$ solve $a''=\Lambda(t)\,a$ and put $r=a(t)\,x(t,m)$.
\begin{proposition}[Comoving form]\label{prop:comoving}
If $a''=\Lambda a$ and $H=a'/a$, then
\begin{equation}\label{eq:comov}
\frac{\Delta[a\,x]}{a}=x_{tt}+2H\,x_t+\frac{Gm}{a^3x^2}+a^{1-3\gamma}x^2\,\partial_m\!\bigl(\Ent\,x^{-2\gamma}x_m^{-\gamma}\bigr).
\end{equation}
Hence \eqref{eq:model} is point-equivalent to an equation with Hubble friction, whose coefficients depend on $t$ through $a(t)$.
\end{proposition}
\begin{proof}
With $r=a\,x$ and $a''=\Lambda a$,
\begin{equation}
r_{tt}=a''x+2a'x_t+a\,x_{tt},\qquad \Lambda r=a''x ,
\end{equation}
so $r_{tt}-\Lambda r=a\,(x_{tt}+2Hx_t)$. The pressure term follows from $r^{-2\gamma}r_m^{-\gamma}=a^{-3\gamma}x^{-2\gamma}x_m^{-\gamma}$:
\begin{equation}
r^2\partial_m\!\bigl(\Ent\,r^{-2\gamma}r_m^{-\gamma}\bigr)=a^{2-3\gamma}x^2\partial_m\!\bigl(\Ent\,x^{-2\gamma}x_m^{-\gamma}\bigr),
\end{equation}
and the gravity term is $Gm/r^2=Gm/(a^2x^2)$. Dividing $\Delta[ax]$ by $a$ gives the stated form (check $\mathrm{V}9$, with explicit test functions: $4\times10^{-16}$).
\end{proof}
The equation $a''=\Lambda a$ is the Newtonian form of the acceleration equation of the background \cite{McCreaMilne34,Peebles80}. For $\Lambda=k/t^2$ the equation $a''=k\,a/t^2$ has the solutions $a=t^{p}$ with $p(p-1)=k$ (and $t^{1-p}$), so by Corollary \ref{cor:cases}(c) the dilation symmetry of \eqref{eq:model} corresponds exactly to a \emph{power-law} background. For a single background fluid of constant equation of state $p_{\rm b}=w\rho_{\rm b}$ one has $a\propto t^{p}$ with $p=2/(3(1+w))$, and the acceleration of a test element is $-\tfrac{4\pi G}{3}(1+3w)\rho_{\rm b}\,r=(\ddot a/a)\,r$ (check $\mathrm{V}12$), so that $\Lambda=k/t^2$ with $k=p(p-1)$.
\begin{corollary}[Uniform scale-free sphere in a power-law background]\label{cor:power}
In a background of equation of state $w\ne-1$, $\Lambda=k/t^2$ with $k=-\dfrac{2(1+3w)}{9(1+w)^2}$, and
\begin{equation}\label{eq:Aw}
A^3=\frac{9G}{2+9k}=\frac{G}{(p-\tfrac13)(p-\tfrac23)}=\frac{9G(1+w)^2}{2w(w-1)} .
\end{equation}
The uniform solution $r=Am^{1/3}t^{2/3}$ of Proposition \ref{prop:kt2} therefore exists iff $w<0$ or $w>1$ ($w\neq-1$; for $w=-1$ the background is de Sitter, $\Lambda$ is constant and Proposition \ref{prop:uniform} applies). For $w<-1$ the exponent $p$ is negative and the expanding background is $a\propto(t_*-t)^p$; since $\Lambda=k/(t-t_*)^2$ is invariant under $t\mapsto2t_*-t$, all statements hold with $t$ replaced by $t_*-t$. Accelerating backgrounds ($w<-1/3$, $k>0$) lower $A$ compared with Einstein-de Sitter; for the matter background $w=0$ ($p=2/3$, $k=-2/9$) the amplitude is infinite, and the excess density vanishes: the uniform flow is the unperturbed background flow.
\end{corollary}
\begin{proof}
$A^3=G/(k+\tfrac29)$ by Proposition \ref{prop:kt2}, and $k+\tfrac29=p^2-p+\tfrac29=(p-\tfrac13)(p-\tfrac23)$; the $w$-form follows by substituting $p=2/(3(1+w))$ (checks $\mathrm{V}10$, $\mathrm{V}11$).
\end{proof}
Table \ref{tab:cosmo} and Figure \ref{fig:cosmo} summarise the correspondence. 
\begin{table}[H]\centering\small
\caption{Power-law backgrounds $a\propto t^{p}$ of a fluid with $p_{\rm b}=w\rho_{\rm b}$: exponent $p=2/(3(1+w))$, coefficient $k=p(p-1)$ of $\Lambda=k/t^2$ and amplitude $A^3/G$ of \eqref{eq:Aw}.}\label{tab:cosmo}
\begin{tabular}{@{}lcccc@{}}\toprule
background & $w$ & $p$ & $k$ & $A^3/G$\\\midrule
phantom-like & $-2$ & $-2/3$ & $10/9$ & $3/4$\\
phantom-like & $-3/2$ & $-4/3$ & $28/9$ & $3/10$\\
accelerating & $-2/3$ & $2$ & $2$ & $9/20$\\
coasting ($a\propto t$) & $-1/3$ & $1$ & $0$ & $9/2$\\
matter & $0$ & $2/3$ & $-2/9$ & $\infty$\\
radiation & $1/3$ & $1/2$ & $-1/4$ & none ($2+9k<0$)\\
stiff matter & $1$ & $1/3$ & $-2/9$ & $\infty$\\
stiff, $w=2$ & $2$ & $2/9$ & $-14/81$ & $81/4$\\
\bottomrule\end{tabular}\end{table}

\subsection{Homologous reduction at \texorpdfstring{$\gamma=4/3$}{gamma=4/3}}
\begin{theorem}[Exact homologous reduction]\label{thm:hom}
Let $\gamma=4/3$ and $\Ent\equiv K>0$. A function $r=a(t)x(m)$ with $a>0$, $x,x_m>0$ is a classical solution of \eqref{eq:model} iff there is a constant $\lambda\in\mathbb R$ such that
\begin{align}
a^2a''&=-\lambda+\Lambda(t)\,a^3,\label{eq:aeq}\\
K\,x^2\,\frac{\mathrm d}{\mathrm dm}\!\bigl(x^{-8/3}x_m^{-4/3}\bigr)+\frac{Gm}{x^2}&=\lambda\,x .\label{eq:prof}
\end{align}
\end{theorem}
\begin{proof}
For $r=a\,x$ one has $r_m=a\,x_m$ and
\begin{equation}
P=K\,a^{-4}\,x^{-8/3}x_m^{-4/3},\qquad r^2P_m=a^{-2}\,K\,x^2\,\bigl(x^{-8/3}x_m^{-4/3}\bigr)_m ,
\end{equation}
so \eqref{eq:model} becomes
\begin{equation}
x\,(a''-\Lambda a)+\frac1{a^{2}}\Bigl[\frac{Gm}{x^2}+K\,x^2\bigl(x^{-8/3}x_m^{-4/3}\bigr)_m\Bigr]=0 .
\end{equation}
Multiplying by $a^2/x$ separates $t$ from $m$:
\begin{equation}
a^2\,(a''-\Lambda a)=-\frac1x\Bigl[\frac{Gm}{x^2}+K\,x^2\bigl(x^{-8/3}x_m^{-4/3}\bigr)_m\Bigr]=-\lambda
\end{equation}
for a constant $\lambda$. The left equation is \eqref{eq:aeq}, the right one is \eqref{eq:prof} (check $\mathrm{S}4$, numerically with arbitrary $x$, $a$, $\Lambda$ to $10^{-16}$).
\end{proof}
The homologous reduction goes back to Goldreich and Weber \cite{GW80}, and the profile equation \eqref{eq:prof} is the same as for $\Lambda=0$ \cite{Sh26a}: for $\lambda=0$ it is the hydrostatic $n=3$ polytrope of mass $M_{\rm Edd}=16.1459$ ($G=K=1$), and for $\lambda\neq0$ it has, for the values of $\lambda$ used in Section \ref{sec:num} and in Table \ref{tab:MR}, a profile with a free surface (the full range of $\lambda$ for which the surface is finite is a numerical observation of \cite{Sh26a}). All the effect of $\Lambda(t)$ is in the scale factor. Two cases are explicit.
\begin{itemize}
\item $\Lambda\equiv\Lambda_0$: $\tfrac12a'^2+V(a)=\mathcal E_0$ with the potential $V(a)=-\lambda/a-\tfrac12\Lambda_0a^2$.
\item $\Lambda=k/t^2$: $a=\bar a\,t^{2/3}$ with $\bar a^3=\lambda/(k+\tfrac29)>0$; the solution exists for $\lambda>0$, $k>-2/9$ and for $\lambda<0$, $k<-2/9$ (the star at $t_0=10$, $k=0.5$ of Figure \ref{fig:dil} is an example).
\end{itemize}

\begin{figure}[H]\centering
\includegraphics[width=0.98\textwidth]{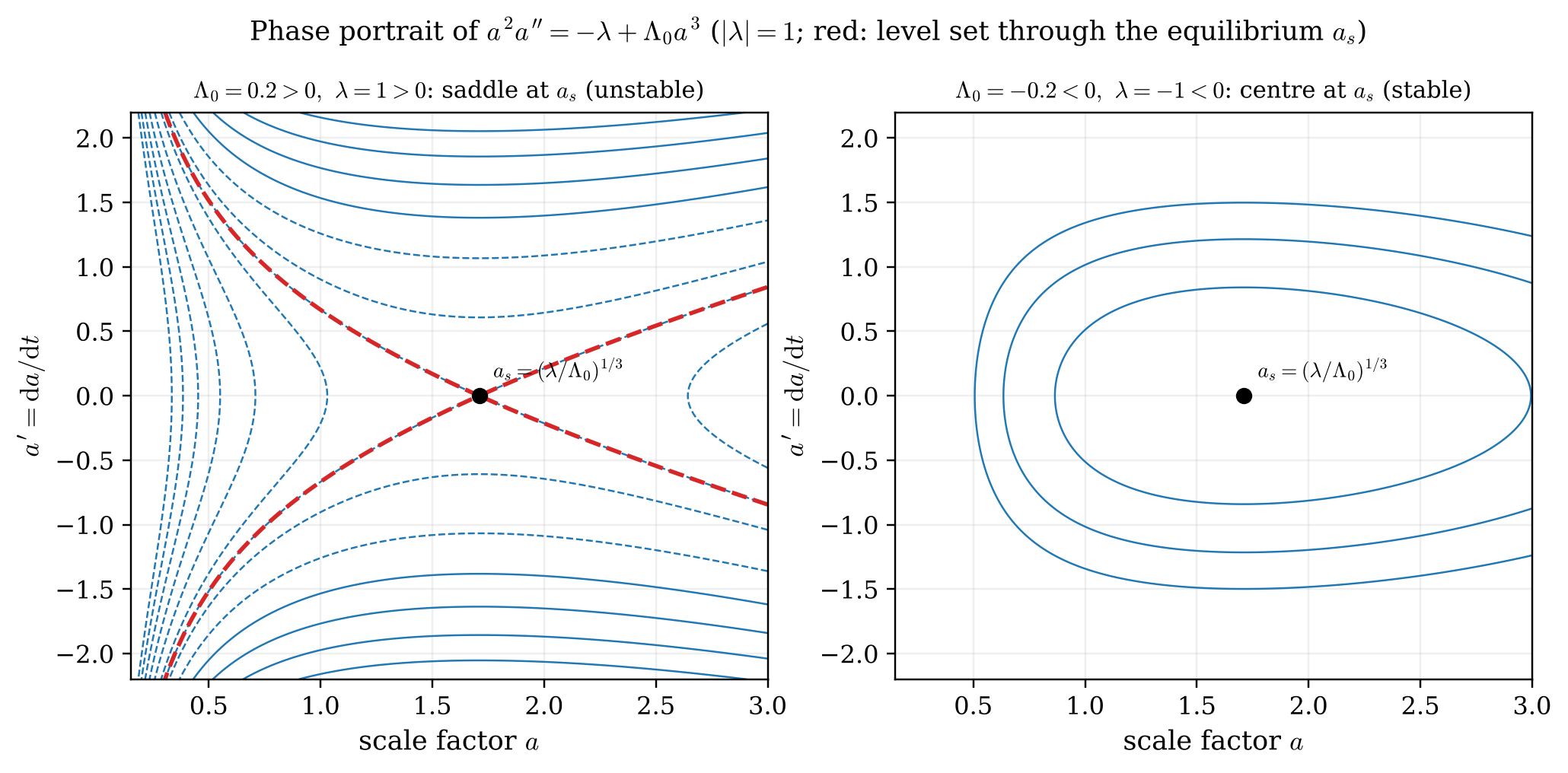}
\caption{Phase portraits $(a,a')$ of $a^2a''=-\lambda+\Lambda_0a^3$. Left: $\Lambda_0=0.2$, $\lambda=1$: the level set through the equilibrium (red) separates collapsing from expanding orbits (saddle). Right: $\Lambda_0=-0.2$, $\lambda=-1$: closed orbits around the centre $a_s$.}\label{fig:phase}
\end{figure}

\begin{figure}[H]\centering
\includegraphics[width=0.98\textwidth]{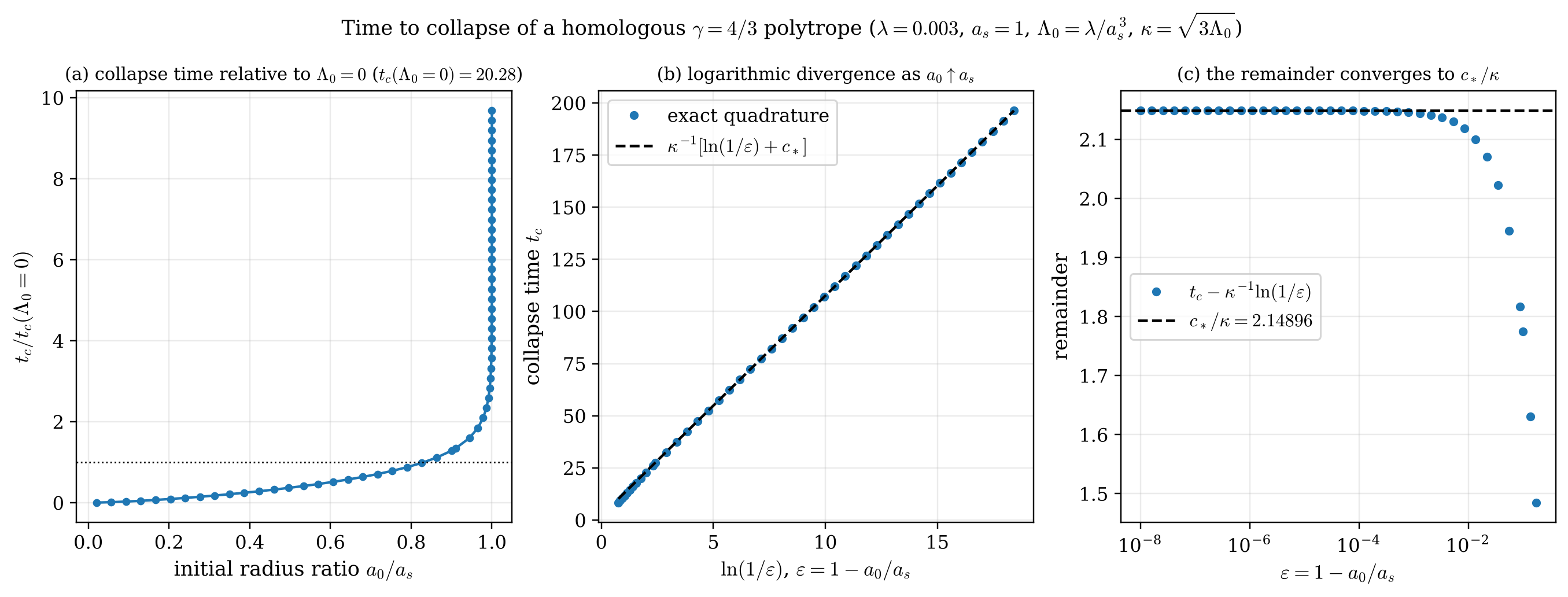}
\caption{Collapse time \eqref{eq:tc} of a homologous $\gamma=4/3$ polytrope with $\lambda=\Lambda_0=0.003$ ($a_s=1$). (a) $t_c$ relative to the value $t_c=\pi\sqrt{a_0^3/(8\lambda)}=20.28$ at $\Lambda_0=0$. (b) $t_c$ against $\ln(1/\varepsilon)$, $\varepsilon=1-a_0/a_s$; the dashed line is the asymptotic law \eqref{eq:tcasym}. (c) The remainder $t_c-\kappa^{-1}\ln(1/\varepsilon)$ converges to $c_*/\kappa=2.14896$ (dashed).}\label{fig:tc}
\end{figure}

\begin{proposition}[Collapse, static stars and stability of the homologous dynamics]\label{prop:static}
Let $\Lambda\equiv\Lambda_0\ne0$ in \eqref{eq:aeq}, with the potential $V$ defined above.
\begin{enumerate}
\item[$(\mathrm a)$] A static solution $a\equiv a_s$ exists iff $\lambda\Lambda_0>0$, with $a_s=(\lambda/\Lambda_0)^{1/3}$; linearising, $\delta a''=3\Lambda_0\,\delta a$. It is a saddle with exponents $\pm\kappa$, $\kappa=\sqrt{3\Lambda_0}$, if $\Lambda_0>0$ (unstable), and a centre with frequency $\omega=\sqrt{3|\Lambda_0|}$ if $\Lambda_0<0$ (stable).
\item[$(\mathrm b)$] ($\lambda>0$, $\Lambda_0>0$.) A solution started from rest at $a_0$ collapses in finite time iff $a_0<a_s$, with
\begin{equation}\label{eq:tc}
t_c(a_0)=\int_0^{a_0}\frac{\mathrm da}{\sqrt{2\lambda\bigl(\tfrac1a-\tfrac1{a_0}\bigr)+\Lambda_0\bigl(a^2-a_0^2\bigr)}},
\end{equation}
and expands for all $t>0$ if $a_0>a_s$. As $a_0\uparrow a_s$,
\begin{equation}\label{eq:tcasym}
t_c(a_0)=\frac1\kappa\Bigl[\ln\frac{a_s}{a_s-a_0}+c_*\Bigr]+O(a_s-a_0),
\end{equation}
where $c_*=\ln2+\sqrt3\int_0^1\frac{\sqrt{v/(2+v)}-1/\sqrt3}{1-v}\,\mathrm dv=0.203869\ldots$ is a universal constant.
\item[$(\mathrm c)$] If $\lambda>0\ge\Lambda_0$ every solution started from rest collapses ($a''<0$); if $\lambda<0\le\Lambda_0$ no solution started from rest collapses ($a''>0$); if $\lambda<0$ and $\Lambda_0<0$ all solutions are periodic, with period tending to $2\pi/\sqrt{3|\Lambda_0|}$ as $a_0\to a_s$.
\end{enumerate}
\end{proposition}
\begin{proof}
\emph{(a) Equilibria.} The force is $-V'(a)=\Lambda_0a-\lambda/a^2$, so
\begin{equation}
V'(a)=\frac{\lambda}{a^2}-\Lambda_0a=0\iff a^3=\frac{\lambda}{\Lambda_0}\quad(\text{needs }\lambda\Lambda_0>0),\qquad -V''(a_s)=\frac{2\lambda}{a_s^3}+\Lambda_0=3\Lambda_0
\end{equation}
(Maxima, check $\mathrm{M}4$).

\emph{(b) Collapse time.} Energy conservation from rest at $a_0$ gives
\begin{equation}
\label{eq:vel}
a'^2=2\bigl[V(a_0)-V(a)\bigr]=2\lambda\Bigl(\frac1a-\frac1{a_0}\Bigr)+\Lambda_0\bigl(a^2-a_0^2\bigr)=(a_0-a)\Bigl[\frac{2\lambda}{a\,a_0}-\Lambda_0(a+a_0)\Bigr].
\end{equation}
The bracket is decreasing in $a$, so it is positive on $0<a<a_0$ iff it is positive at $a=a_0$, that is iff $2\lambda/a_0^2-2\Lambda_0a_0>0$, i.e.\ $a_0<a_s$; integrating $\mathrm dt=-\mathrm da/|a'|$ gives \eqref{eq:tc}. For $a_0>a_s$ the force $\Lambda_0a-\lambda/a^2$ is positive for all $a\ge a_0$, so the shell expands.

\emph{Asymptotics.} Put $\varepsilon=a_s-a_0$ and $\mathsf W(a):=V(a_s)-V(a)$. Since $V'(a)=\lambda/a^2-\Lambda_0a>0$ for $0<a<a_s$, $\mathsf W$ is positive and strictly decreasing on $(0,a_s)$, with $\mathsf W(a_s)=\mathsf W'(a_s)=0$, $\mathsf W''(a_s)=-V''(a_s)=3\Lambda_0=\kappa^2>0$, and $\mathsf W(a)\simeq\lambda/a\to\infty$ as $a\to0$. By \eqref{eq:tc}, $t_c=\int_0^{a_0}\mathrm da/\sqrt{2(\mathsf W(a)-\mathsf W(a_0))}$.

\emph{Step 1 (Morse variable).} Write $\varrho=a_s-a$. Then $\mathsf W=\varrho^2\,\mathsf h(\varrho)$ with $\mathsf h$ analytic and $\mathsf h(0)=\kappa^2/2$, so $y:=\varrho\sqrt{2\mathsf h(\varrho)}/\kappa$ is an analytic change of variable on $0\le\varrho\le\delta_0$, with $\mathsf W=\tfrac12\kappa^2y^2$ and $\varrho=y+O(y^2)$. Write $\varrho=\varrho(y)$; then $\varrho'(0)=1$ and $|\varrho'(y)-1|\le Cy$. Put $y_0=y(\varepsilon)=\varepsilon+O(\varepsilon^2)$ and $y_1=y(\delta_0)$.

\emph{Step 2 (splitting).} Split $t_c=\mathcal I_{\rm out}(\varepsilon)+\mathcal I_{\rm near}(\varepsilon)$ at $a=a_s-\delta_0$.
\begin{itemize}
\item \emph{Outer part.} For $a<a_s-\delta_0$ and $a_0\ge a_s-\delta_0$ one has $\mathsf W(a)-\mathsf W(a_0)\ge\mathsf W(a)-\mathsf W(a_s-\delta_0)>0$, whose reciprocal square root is bounded on $[a_s-\delta_0,\,a_s]$ and integrable at $0$ (it behaves like $a^{1/2}$ there). The integrand increases monotonically to $1/\sqrt{2\mathsf W(a)}$ as $\varepsilon\downarrow0$, so $\mathcal I_{\rm out}(\varepsilon)\to\mathcal I_{\rm out}^{0}:=\int_0^{a_s-\delta_0}\mathrm da/\sqrt{2\mathsf W}<\infty$; since the difference of the integrands is bounded by a constant times $\mathsf W(a_0)=O(\varepsilon^2)$, $\mathcal I_{\rm out}(\varepsilon)=\mathcal I_{\rm out}^{0}+O(\varepsilon^2)$.
\item \emph{Near part.} In the Morse variable
\[
\mathcal I_{\rm near}(\varepsilon)=\frac1\kappa\int_{y_0}^{y_1}\frac{\varrho'(y)\,\mathrm dy}{\sqrt{y^2-y_0^2}}
=\frac1\kappa\Bigl[\operatorname{arccosh}\frac{y_1}{y_0}+\int_{y_0}^{y_1}\frac{\varrho'(y)-1}{\sqrt{y^2-y_0^2}}\,\mathrm dy\Bigr].
\]
Here $\operatorname{arccosh}(y_1/y_0)=\ln(2y_1/y_0)+O(y_0^2)$, and the last integral equals $\int_0^{y_1}(\varrho'-1)/y\,\mathrm dy+O(y_0)$, because $0\le 1/\sqrt{y^2-y_0^2}-1/y$ and $\int_{y_0}^{y_1}Cy\,[\,(y^2-y_0^2)^{-1/2}-y^{-1}]\,\mathrm dy=C[\sqrt{y_1^2-y_0^2}-y_1+y_0]\to0$.
\end{itemize}
Adding the two parts,
\[
\kappa t_c=\ln\frac1\varepsilon+\ln2+\kappa\,\mathcal I_{\rm out}^{0}+\ln y_1+\int_0^{y_1}\frac{\varrho'(y)-1}{y}\,\mathrm dy+O(\varepsilon).
\]

\emph{Step 3 (identification of the constant).} The same decomposition applied to the separatrix $\varepsilon=0$ gives $\kappa\int_0^{a_s-\eta}\mathrm da/\sqrt{2\mathsf W}=\kappa\,\mathcal I_{\rm out}^{0}+\ln y_1-\ln y(\eta)+\int_{y(\eta)}^{y_1}(\varrho'-1)/y\,\mathrm dy$, hence
\[
\mathfrak R:=\lim_{\eta\downarrow0}\Bigl[\kappa\int_0^{a_s-\eta}\frac{\mathrm da}{\sqrt{2\mathsf W}}-\ln\frac1\eta\Bigr]=\kappa\,\mathcal I_{\rm out}^{0}+\ln y_1+\int_0^{y_1}\frac{\varrho'(y)-1}{y}\,\mathrm dy ,
\]
and therefore $\kappa t_c=\ln(1/\varepsilon)+\ln2+\mathfrak R+O(\varepsilon)$. On the separatrix, \eqref{eq:vel} with $a_0=a_s$ and $\lambda=\Lambda_0a_s^3$ gives $2\mathsf W=a'^2=\Lambda_0(a_s-a)^2(2a_s+a)/a$, so with $a=a_sv$
\[
\kappa\int_0^{a_s-\eta}\frac{\mathrm da}{\sqrt{2\mathsf W}}=\sqrt3\int_0^{1-\eta/a_s}\frac{\sqrt{v/(2+v)}}{1-v}\,\mathrm dv ,\qquad
\mathfrak R=\ln a_s+\sqrt3\int_0^1\frac{\sqrt{v/(2+v)}-1/\sqrt3}{1-v}\,\mathrm dv,
\]
because $\sqrt3\int_0^{1-\eta/a_s}\frac{1/\sqrt3}{1-v}\,\mathrm dv=\ln(a_s/\eta)=\ln\frac1\eta+\ln a_s$. Hence $\kappa t_c=\ln\frac1\varepsilon+\ln2+\mathfrak R+O(\varepsilon)=\ln\frac{a_s}{\varepsilon}+c_*+O(\varepsilon)$, which is \eqref{eq:tcasym}. The $O(\varepsilon)$ collects $O(y_0^2)$ from the arccosh, $O(y_0)$ from the last integral, $\ln y_0-\ln\varepsilon=O(\varepsilon)$ and $\mathcal I_{\rm out}(\varepsilon)-\mathcal I_{\rm out}^0=O(\varepsilon^2)$. \qed

\emph{(c) Remaining cases.} Three cases follow from the sign of $a''=\Lambda_0a-\lambda/a^2$.
\begin{itemize}
\item $\lambda>0\ge\Lambda_0$. Then $a''<0$, so a solution starting from rest decreases. Its collapse time is given by \eqref{eq:tc}. The extra term under the root is
\[
\Lambda_0\bigl(a^2-a_0^2\bigr)=|\Lambda_0|\bigl(a_0^2-a^2\bigr)\ge0,
\]
which only decreases the integrand relative to the case $\Lambda_0=0$; that integral is finite, hence $a$ reaches $0$ in finite time.
\item $\lambda<0\le\Lambda_0$. Then $a''=\Lambda_0a+|\lambda|/a^2>0$ for $t>0$, so $a'>0$ after release and $a$ never decreases: there is no collapse.
\item $\lambda<0$ and $\Lambda_0<0$. Here
\[
V(a)=\frac{|\lambda|}{a}+\tfrac12|\Lambda_0|\,a^2\longrightarrow+\infty\quad(a\to0\ \text{and}\ a\to\infty),
\]
with a single minimum at $a_s$, so every level set is a closed curve, and every solution is periodic. Write $V-V(a_s)=\tfrac12\omega^2y^2$ with $\omega^2=V''(a_s)=3|\Lambda_0|$ and $a-a_s=y+O(y^2)$ (Morse variable). The period of the orbit of amplitude $y_0$ is
\[
T(y_0)=\frac4\omega\int_0^{y_0}\frac{(\mathrm da/\mathrm dy)\,\mathrm dy}{\sqrt{y_0^2-y^2}}\ \longrightarrow\ \frac{2\pi}{\omega}\qquad(y_0\to0),
\]
because $\mathrm da/\mathrm dy\to1$.
\end{itemize}
\end{proof}
Figure \ref{fig:phase} shows the phase portraits and Figure \ref{fig:tc} the collapse time; the remainder $t_c-\kappa^{-1}\ln(1/\varepsilon)$ of \eqref{eq:tcasym} (with $a_s=1$, $\varepsilon=1-a_0$) equals $2.11341$, $2.14544$, $2.14861$, $2.14893$, $2.148961$, $2.148964$ and $2.1489643$ for $\varepsilon=10^{-2},10^{-3},\dots,10^{-8}$, against the predicted limit $c_*/\kappa=2.14896437$ for $\Lambda_0=\lambda=0.003$, and it approaches the limit linearly in $\varepsilon$, as the $O(\varepsilon)$ term of \eqref{eq:tcasym} says (check $\mathrm{N}6$).

\subsection{Static \texorpdfstring{$\Lambda$}{Lambda}-supported polytropes}
\begin{figure}[H]\centering
\includegraphics[width=0.8\textwidth]{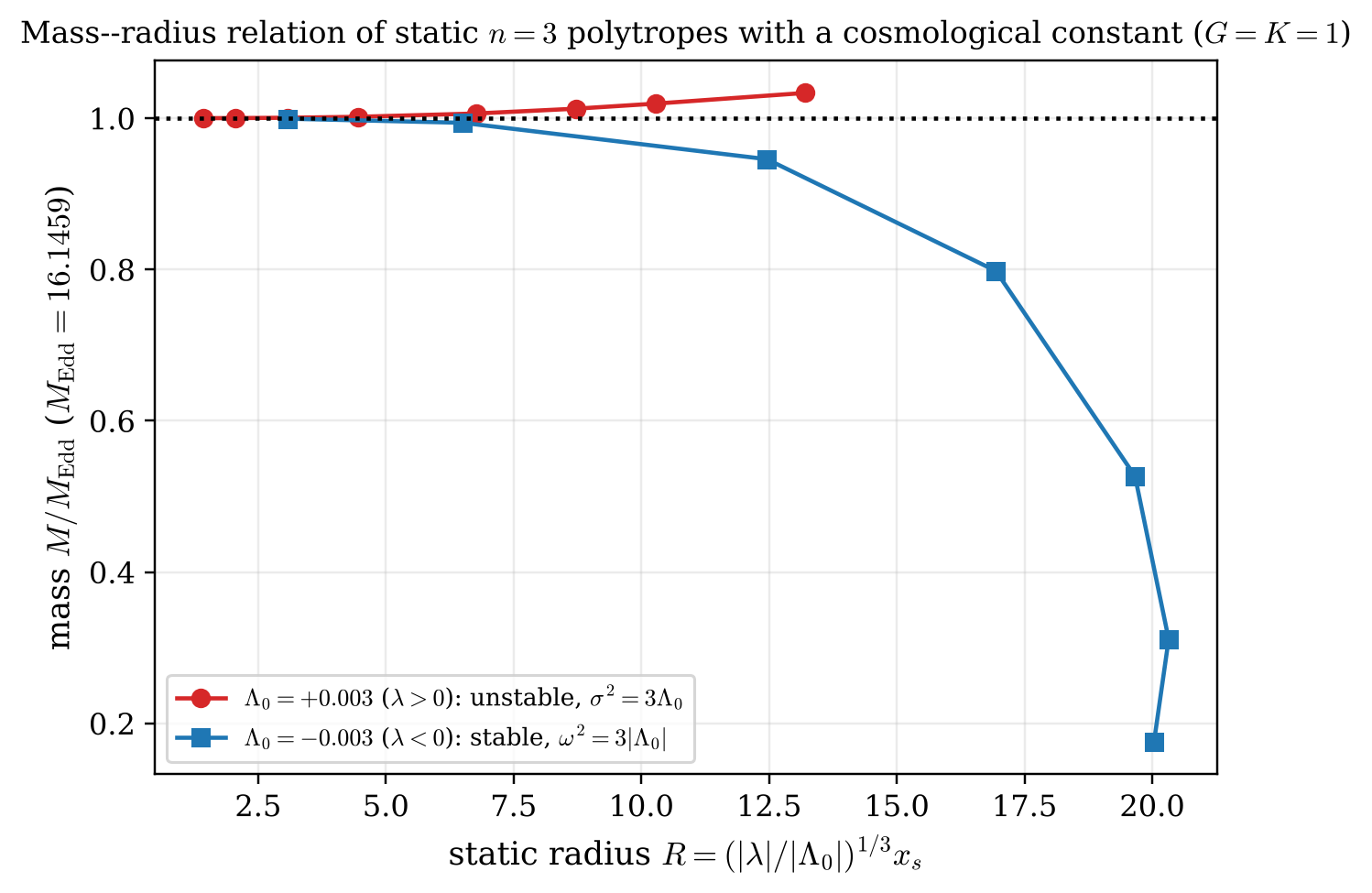}
\caption{Mass-radius relation of static homologous $n=3$ polytropes with $\Lambda_0=+0.003$ (red, $\lambda>0$, unstable) and $\Lambda_0=-0.003$ (blue, $\lambda<0$, stable), from Table \ref{tab:MR}; the dotted line is the Eddington mass. The radius is $R_{\rm st}=(|\lambda|/|\Lambda_0|)^{1/3}x_s(\lambda)$.}\label{fig:MR}
\end{figure}

\begin{figure}[H]\centering
\includegraphics[width=0.98\textwidth]{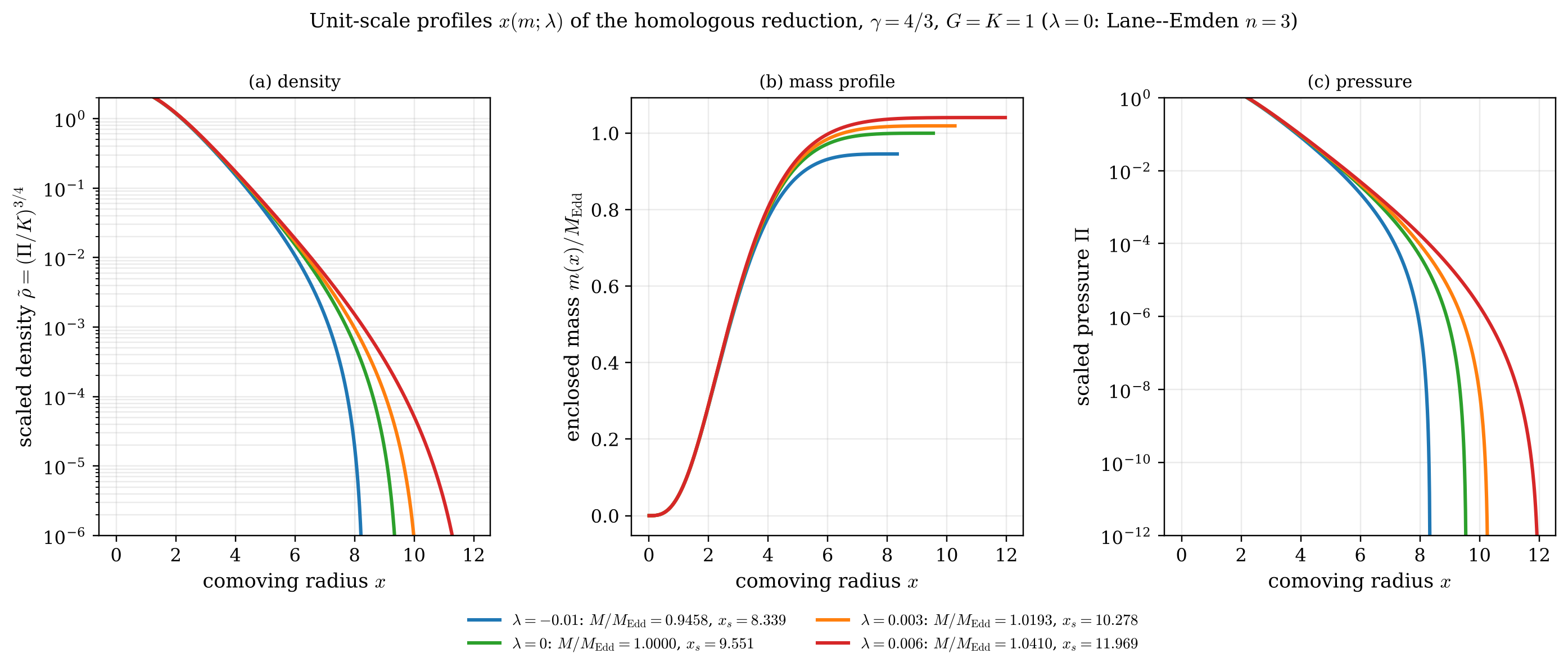}
\caption{Unit-scale profiles $x(m;\lambda)$ of the homologous reduction ($\gamma=4/3$, $G=K=1$) for $\lambda=-0.01,\,0,\,0.003,\,0.006$; $\lambda=0$ is the Lane-Emden $n=3$ polytrope of mass $M_{\rm Edd}$. (a) Scaled density $\tilde\rho=(\Pi/K)^{3/4}$. (b) Enclosed mass in units of $M_{\rm Edd}$. (c) Scaled pressure $\Pi$. The surface radius $x_s$ is where $\Pi<10^{-13}$; the legend gives $M/M_{\rm Edd}$ and $x_s$.}\label{fig:profiles}
\end{figure}

By Theorem \ref{thm:hom} and Proposition \ref{prop:static}(a), every unit-scale profile $x(m;\lambda)$ gives a static star of radius $R_{\rm st}=a_sx_s(\lambda)$ in a background with $\Lambda_0=\lambda/a_s^3$. Table \ref{tab:MR} and Figure \ref{fig:MR} give the resulting mass-radius relation for $|\Lambda_0|=0.003$. Table \ref{tab:MR} lists the computed stars. In all rows with $\Lambda_0>0$ the mass lies above the Eddington mass of the $n=3$ polytrope, and in all rows with $\Lambda_0<0$ below it; in the tabulated range $M/M_{\rm Edd}$ increases with $\lambda$. These are tabulated values, not a proved trend. This is the family of static $\Lambda$-polytropes of \cite{BN05,BMN07,MBT12} in the Lagrangian parametrisation. Figure \ref{fig:profiles} shows the unit-scale profiles for four values of $\lambda$.
\begin{table}[H]\centering\small
\caption{Static homologous $\gamma=4/3$ polytropes with $|\Lambda_0|=0.003$ ($G=K=1$, $M_{\rm Edd}=16.1459$): eigenvalue $\lambda$, mass $M$, radius $x_s$ of the unit-scale profile (the value at which $\Pi<10^{-13}$), static radius $R_{\rm st}=a_sx_s$ with $a_s=(|\lambda|/|\Lambda_0|)^{1/3}$, and the sign of the homologous growth rate squared $3\Lambda_0$.}\label{tab:MR}
\begin{tabular}{@{}rcccccc@{}}\toprule
$\lambda$ & $\Lambda_0$ & $M/M_{\rm Edd}$ & $x_s$ & $a_s$ & $R_{\rm st}$ & stability\\\midrule
$5\times10^{-3}$ & $+0.003$ & $1.03341$ & $11.1334$ & $1.1856$ & $13.2001$ & unstable\\
$3\times10^{-3}$ & $+0.003$ & $1.01929$ & $10.2779$ & $1.0000$ & $10.2779$ & unstable\\
$2\times10^{-3}$ & $+0.003$ & $1.01264$ & $9.9922$ & $0.8736$ & $8.7290$ & unstable\\
$1\times10^{-3}$ & $+0.003$ & $1.00622$ & $9.7548$ & $0.6934$ & $6.7636$ & unstable\\
$3\times10^{-4}$ & $+0.003$ & $1.00185$ & $9.6093$ & $0.4642$ & $4.4603$ & unstable\\
$1\times10^{-4}$ & $+0.003$ & $1.00061$ & $9.5704$ & $0.3218$ & $3.0800$ & unstable\\
$3\times10^{-5}$ & $+0.003$ & $1.00018$ & $9.5570$ & $0.2154$ & $2.0590$ & unstable\\
$1\times10^{-5}$ & $+0.003$ & $1.00006$ & $9.5532$ & $0.1494$ & $1.4271$ & unstable\\
$-1\times10^{-4}$ & $-0.003$ & $0.99939$ & $9.5324$ & $0.3218$ & $3.0678$ & stable\\
$-1\times10^{-3}$ & $-0.003$ & $0.99396$ & $9.3731$ & $0.6934$ & $6.4990$ & stable\\
$-1\times10^{-2}$ & $-0.003$ & $0.94582$ & $8.3395$ & $1.4938$ & $12.4575$ & stable\\
$-5\times10^{-2}$ & $-0.003$ & $0.79800$ & $6.6321$ & $2.5544$ & $16.9407$ & stable\\
$-2\times10^{-1}$ & $-0.003$ & $0.52667$ & $4.8494$ & $4.0548$ & $19.6634$ & stable\\
$-5\times10^{-1}$ & $-0.003$ & $0.31110$ & $3.6927$ & $5.5032$ & $20.3218$ & stable\\
$-1\times10^{0}$ & $-0.003$ & $0.17551$ & $2.8896$ & $6.9336$ & $20.0354$ & stable\\
\bottomrule\end{tabular}\end{table}

\subsection{Linear stability of the static star}\label{sec:linstab}
Let $r_*=a_sx(m;\lambda)$ be a static star of Proposition \ref{prop:static}(a) ($\lambda\Lambda_0>0$, $\Lambda_0=\lambda/a_s^3$, $\gamma=4/3$, $\Ent\equiv K$). The equation is variational, $r_{tt}=-\delta\mathcal E/\delta r$ with $\mathcal E=\int(-Gm/r+e-\tfrac12\Lambda_0r^2)\dd m$, so the linearisation about $r_*$ is $\rho_{tt}=-\mathcal H\rho$, where $\mathcal H$ is the second variation. Its quadratic form, for $\rho\in C_c^\infty(0,M)$, is
\begin{equation}\label{eq:Qform}
\mathsf Q(\rho)=\int_0^M\bigl[\mathsf A\rho^2+2\mathsf B\rho\rho_m+\mathsf C\rho_m^2\bigr]\dd m,
\end{equation}
where $\mathsf A=-2Gm/r_*^3+e_{rr}-\Lambda_0$, $\mathsf B=e_{rr_m}$ and $\mathsf C=e_{r_mr_m}=\gamma K r_*^{2-2\gamma}r_{*m}^{-\gamma-1}>0$ are evaluated on $r_*$.
Unstable directions are negative directions of $\mathsf Q$. We count them through the form: $n_+$ denotes the largest dimension of a subspace of $C_c^\infty(0,M)$ on which $\mathsf Q<0$.

\begin{proposition}[Ground-state transformation]\label{prop:gst}
For $\rho=r_*w$ with $w\in C_c^\infty(0,M)$,
\begin{equation}\label{eq:gst}
\mathsf Q(r_*w)=\int_0^M \mathsf C\,r_*^2\,w_m^2\dd m-3\Lambda_0\int_0^M r_*^2\,w^2\dd m=a_s^{-1}\Bigl[\int_0^{x_s}\mathsf p\,w_x^2\dd x-3\lambda\int_0^{x_s}\mathsf q\,w^2\dd x\Bigr],
\end{equation}
where $\mathsf p=\gamma\,\Pi\,x^4$ and $\mathsf q=\tilde\rho\,x^4$ are evaluated on the unit-scale profile ($\Pi=Kx^{-8/3}x_m^{-4/3}$, $\tilde\rho=(\Pi/K)^{3/4}=1/(x^2x_m)$), and $w$ is regarded as a function of $x$.
\end{proposition}
\begin{proof}
\emph{Step 1: algebra.} Put $\rho=r_*w$ in \eqref{eq:Qform} and write $r=r_*$. Then
\[
\mathsf Q=\int\Bigl[\bigl(\mathsf A\,r^2+2\mathsf B\,rr_m+\mathsf C\,r_m^2\bigr)w^2+2\bigl(\mathsf B\,r^2+\mathsf C\,rr_m\bigr)ww_m+\mathsf C\,r^2w_m^2\Bigr]\dd m .
\]
The cross term is $\bigl(\mathsf B\,r^2+\mathsf C\,rr_m\bigr)(w^2)_m$; since $w$ has compact support, integration by parts replaces it by $-\bigl(\mathsf B\,r^2+\mathsf C\,rr_m\bigr)_mw^2$. Using $(\mathsf B\,r^2+\mathsf C\,rr_m)_m=r_m(\mathsf B\,r+\mathsf C\,r_m)+r\,(\mathsf B\,r+\mathsf C\,r_m)_m$, the coefficient of $w^2$ becomes
\begin{align*}
\mathsf A\,r^2+2\mathsf B\,rr_m+\mathsf C\,r_m^2-(\mathsf B\,r^2+\mathsf C\,rr_m)_m&=\mathsf A\,r^2+\mathsf B\,rr_m-r\,(\mathsf B\,r+\mathsf C\,r_m)_m\\
&=r\Bigl[\mathsf A\,r+\mathsf B\,r_m-(\mathsf B\,r+\mathsf C\,r_m)_m\Bigr]=r\,\mathcal Hr,
\end{align*}
with $\mathcal H\rho=\mathsf A\rho+\mathsf B\rho_m-(\mathsf B\rho+\mathsf C\rho_m)_m$.

\emph{Step 2: $\mathcal Hr_*=-3\Lambda_0r_*$.} By Theorem \ref{thm:hom}, $r=a(t)x(m)$ solves the equation for every solution of $a''=\Lambda_0a-\lambda/a^2$. Linearising at the static solution $a\equiv a_s$ gives $\delta a''=3\Lambda_0\,\delta a$ and $\delta r=x\,\delta a=(\delta a/a_s)\,r_*$. Since $\delta r_{tt}=-\mathcal H\delta r$, this means $-\mathcal Hr_*=3\Lambda_0r_*$. Inserting this in Step 1 gives the first equality in \eqref{eq:gst}.

\emph{Step 3: radial variable.} Put $r_*=a_sx$, so that $\mathsf C\,r_*^2=\gamma Ka_s^{-1}x^{4/3}x_m^{-7/3}$ and $r_*^2=a_s^2x^2$. Change variable from $m$ to $x$ ($\dd m=m_x\dd x$, $w_m=w_x/m_x$, $m_x=x^2\tilde\rho$) and use $m_x^{4/3}=x^{8/3}\Pi/K$:
\begin{align*}
\int \mathsf C\,r_*^2w_m^2\dd m&=a_s^{-1}\int\gamma Kx^{4/3}x_m^{-7/3}\,m_x^{-1}\,w_x^2\dd x=a_s^{-1}\int\gamma Kx^{4/3}m_x^{4/3}\,w_x^2\dd x=a_s^{-1}\int \mathsf p\,w_x^2\dd x,\\
\int r_*^2w^2\dd m&=a_s^2\int x^2m_x\,w^2\dd x=a_s^2\int \mathsf q\,w^2\dd x,
\end{align*}
with $\mathsf p=\gamma\Pi x^4$ and $\mathsf q=x^2m_x=\tilde\rho\,x^4$. Finally $3\Lambda_0a_s^2=3\lambda a_s^{-1}$ because $\Lambda_0a_s^3=\lambda$, which gives the second equality in \eqref{eq:gst}.
\end{proof}
The identity \eqref{eq:gst} is the continuum counterpart of the identity in the proof of Theorem \ref{thm:spec}. It reduces the stability question to a weighted Neumann problem $-(\mathsf pw_x)_x=\Gamma\,\mathsf q\,w$ on $(0,x_s)$; we write $\Gamma_2$ for the infimum of $\int \mathsf pw_x^2/\int \mathsf qw^2$ over $w\in C_c^\infty(0,x_s)$ with $\int \mathsf qw=0$.

\begin{theorem}[Linear stability of the static star]\label{thm:linstab}
\begin{enumerate}
\item[$(\mathrm a)$] If $\Lambda_0<0$, then $\mathsf Q(\rho)\ge3|\Lambda_0|\int_0^M\rho^2\dd m$ for all $\rho\in C_c^\infty(0,M)$: hence $n_+=0$.
\item[$(\mathrm b)$] If $\Lambda_0>0$, then $n_+\ge1$, and $n_+=1$ whenever $\Gamma_2>3\lambda$.
\item[$(\mathrm c)$] (Hardy-Muckenhoupt bound.) For every $x_*\in(0,x_s)$, $\Gamma_2\ge1/(4B)$ with $B=\max(B_+,B_-)$,
\[
B_+=\sup_{x>x_*}\Bigl(\int_{x_*}^{x}\frac{\mathrm d\bar x}{\mathsf p(\bar x)}\Bigr)\Bigl(\int_x^{x_s}\mathsf q(\bar x)\,\mathrm d\bar x\Bigr),\qquad
B_-=\sup_{x<x_*}\Bigl(\int_x^{x_*}\frac{\mathrm d\bar x}{\mathsf p(\bar x)}\Bigr)\Bigl(\int_0^{x}\mathsf q(\bar x)\,\mathrm d\bar x\Bigr).
\]
\item[$(\mathrm d)$] (Certificate.) For the stars of Table \ref{tab:cert}, $\lambda=10^{-5},\dots,6\times10^{-3}$, one has $1/(4B)>3\lambda$ with $1/(4B)/(3\lambda)\ge2.9$. Hence $n_+=1$ for these stars: the homologous mode is the only unstable direction.
\end{enumerate}
\end{theorem}
\begin{proof}
(a) By \eqref{eq:gst}, $\mathsf Q\ge-3\Lambda_0\int r_*^2w^2\dd m=3|\Lambda_0|\int\rho^2\dd m$ because $\mathsf p\ge0$.

(b) \emph{Lower bound.} The weight $\mathsf p$ vanishes at both ends, like $x^4$ at $x=0$ and like $(x_s-x)^4$ at the surface (there $\Pi\simeq c_{\rm s}\varepsilon$ and $x_s-x\simeq b_1\varepsilon^{1/4}$ by \cite[Prop. 6.6]{Sh26a}). Hence
\[
\int_0\frac{\mathrm dx}{\mathsf p}=\int^{x_s}\frac{\mathrm dx}{\mathsf p}=\infty .
\]
For $\delta>0$ define $w_\delta=0$ on $(0,\delta)$, $w_\delta=1$ on $[2\delta,x_s-2\delta]$, the mirror image near $x_s$, and on $[\delta,2\delta]$
\[
w_\delta(x)=\frac{\int_\delta^x \mathsf p^{-1}}{\int_\delta^{2\delta}\mathsf p^{-1}},\qquad\text{so that}\qquad \int \mathsf p\,w_\delta'^2\,\mathrm dx=\Bigl(\int_\delta^{2\delta}\mathsf p^{-1}\Bigr)^{-1}=O(\delta^3)\to0 .
\]
Meanwhile $\int \mathsf q\,w_\delta^2\to\int\mathsf q>0$ (after a mollification, which changes the quantities by an arbitrarily small amount). By \eqref{eq:gst}, $\mathsf Q(r_*w_\delta)\to-3\lambda a_s^{-1}\int\mathsf q<0$, so $n_+\ge1$.

\emph{Upper bound.} Suppose $\Gamma_2>3\lambda$ and that $V\subset C_c^\infty$ were a two-dimensional subspace on which $\mathsf Q<0$. It would contain a non-zero $\rho=r_*w$ with $\int \mathsf qw=0$, and \eqref{eq:gst} would give
\[
0>\int \mathsf pw_x^2-3\lambda\int \mathsf qw^2\ \ge\ (\Gamma_2-3\lambda)\int \mathsf qw^2>0,
\]
a contradiction. Hence $n_+=1$.

(c) Put $g=w-w(x_*)$ for $w\in C_c^\infty(0,x_s)$. Muckenhoupt's weighted Hardy inequality \cite{Muckenhoupt72} gives, on the two sides of $x_*$ (where $g(x_*)=0$),
\[
\int_{x_*}^{x_s}\mathsf q\,g^2\le4B_+\int_{x_*}^{x_s}\mathsf p\,g_x^2,\qquad \int_0^{x_*}\mathsf q\,g^2\le4B_-\int_0^{x_*}\mathsf p\,g_x^2 .
\]
Adding, $\int \mathsf q\,(w-w(x_*))^2\le4B\int \mathsf p\,w_x^2$. If $\int \mathsf qw=0$, the left side is at least $\int \mathsf qw^2$, because the weighted mean minimises $c\mapsto\int\mathsf q(w-c)^2$. Therefore $\int \mathsf p\,w_x^2\ge(4B)^{-1}\int \mathsf qw^2$.

(d) $B_\pm$ were evaluated for each $\lambda$ from the profile of Theorem \ref{thm:hom}, with the profile ODE integrated to relative tolerance $10^{-13}$ and the integrals by the trapezoidal rule on $4\times10^5$ points (script \texttt{cont\_spectrum\_cert.py}); the splitting point $x_*$ was optimised on a grid. The values in Table \ref{tab:cert} leave a margin of at least a factor $2.9$ over $3\lambda$, so quadrature errors cannot affect the conclusion. By (b), $n_+=1$.
\end{proof}
\begin{table}[H]\centering\small
\caption{Hardy-Muckenhoupt certificate for the continuum static star (unit scale, $G=K=1$): Poincar\'e constant bound $\Gamma_2\ge1/(4B)$ of Theorem \ref{thm:linstab}, to be compared with $3\lambda$. $x_*$ is the splitting point that minimises $B=\max(B_+,B_-)$.}\label{tab:cert}
\begin{tabular}{@{}rcccccc@{}}\toprule
$\lambda$ & $x_{\rm s}$ & $x_*$ & $B$ & $1/(4B)$ & $3\lambda$ & ratio\\\midrule
$1.0\times10^{-5}$ & $9.553$ & $4.693$ & $2.5354$ & $0.0986$ & $0.00003$ & $3286.8$\\
$3.0\times10^{-5}$ & $9.557$ & $4.695$ & $2.5382$ & $0.0985$ & $0.00009$ & $1094.4$\\
$1.0\times10^{-4}$ & $9.570$ & $4.701$ & $2.5478$ & $0.0981$ & $0.00030$ & $327.1$\\
$3.0\times10^{-4}$ & $9.609$ & $4.720$ & $2.5797$ & $0.0969$ & $0.00090$ & $107.7$\\
$1.0\times10^{-3}$ & $9.755$ & $4.747$ & $2.7021$ & $0.0925$ & $0.00300$ & $30.8$\\
$2.0\times10^{-3}$ & $9.992$ & $4.817$ & $2.9016$ & $0.0862$ & $0.00600$ & $14.4$\\
$3.0\times10^{-3}$ & $10.278$ & $4.908$ & $3.1466$ & $0.0794$ & $0.00900$ & $8.8$\\
$5.0\times10^{-3}$ & $11.133$ & $5.114$ & $3.9398$ & $0.0635$ & $0.01500$ & $4.2$\\
$6.0\times10^{-3}$ & $11.969$ & $5.280$ & $4.7352$ & $0.0528$ & $0.01800$ & $2.9$\\
\bottomrule\end{tabular}\end{table}

\section{Shell crossing of dust with a cosmological constant}\label{sec:crossing}
A density singularity in mass coordinates is either $r\to0$ or $r_m\to0$; the second is the shell crossing of the gradient catastrophe of compressible fluids \cite{Sh26a,Sideris85}. For free-falling dust ($\Ent\equiv0$) and $\Lambda=0$ the exact criterion is that the mean density does not increase outward \cite[Prop. 7.2]{Sh26a}, the Newtonian counterpart of the no-shell-crossing conditions of the Lema\^{\i}tre-Tolman-Bondi model \cite{Lemaitre33,Tolman34,Bondi47,Hellaby85}. We show that a constant cosmological term does not change this criterion, although the shell trajectories no longer have a closed form.

Let shells be released from rest at $t=0$ with initial radius $r_0(m)>0$, $r_0'>0$, and let $\Lambda\equiv\Lambda_0$ (either sign). Each shell obeys $r_{tt}=-Gm/r^2+\Lambda_0r$ with $r_t^2=2Gm(1/r-1/r_0)+\Lambda_0(r^2-r_0^2)$. Put
\begin{equation}\label{eq:dustvars}
t_{\rm ff}(m)=\sqrt{\frac{r_0^3}{2Gm}},\qquad \varepsilon(m)=\frac{\Lambda_0r_0^3}{2Gm},\qquad \Upsilon(m)=\frac{t_{\rm ff}'}{t_{\rm ff}}=\frac12\Bigl(\frac{3r_0'}{r_0}-\frac1m\Bigr),
\end{equation}
and let $u(\upsilon;\varepsilon)$ solve
\begin{equation}\label{eq:uode}
u_{\upsilon\upsilon}=-\frac1{2u^2}+\varepsilon u,\qquad u(0)=1,\ u_\upsilon(0)=0
\end{equation}
so that $r(t,m)=r_0(m)\,u\bigl(t/t_{\rm ff}(m);\varepsilon(m)\bigr)$. At $u=1$ one has $u_{\upsilon\upsilon}=\varepsilon-\tfrac12$, so the shell collapses iff $\varepsilon<\tfrac12$, at the time $t_c=t_{\rm ff}\upsilon_c(\varepsilon)$, and it expands otherwise (this is the static radius $a_s$ of Proposition \ref{prop:static}).

\begin{figure}[H]\centering
\includegraphics[width=0.98\textwidth]{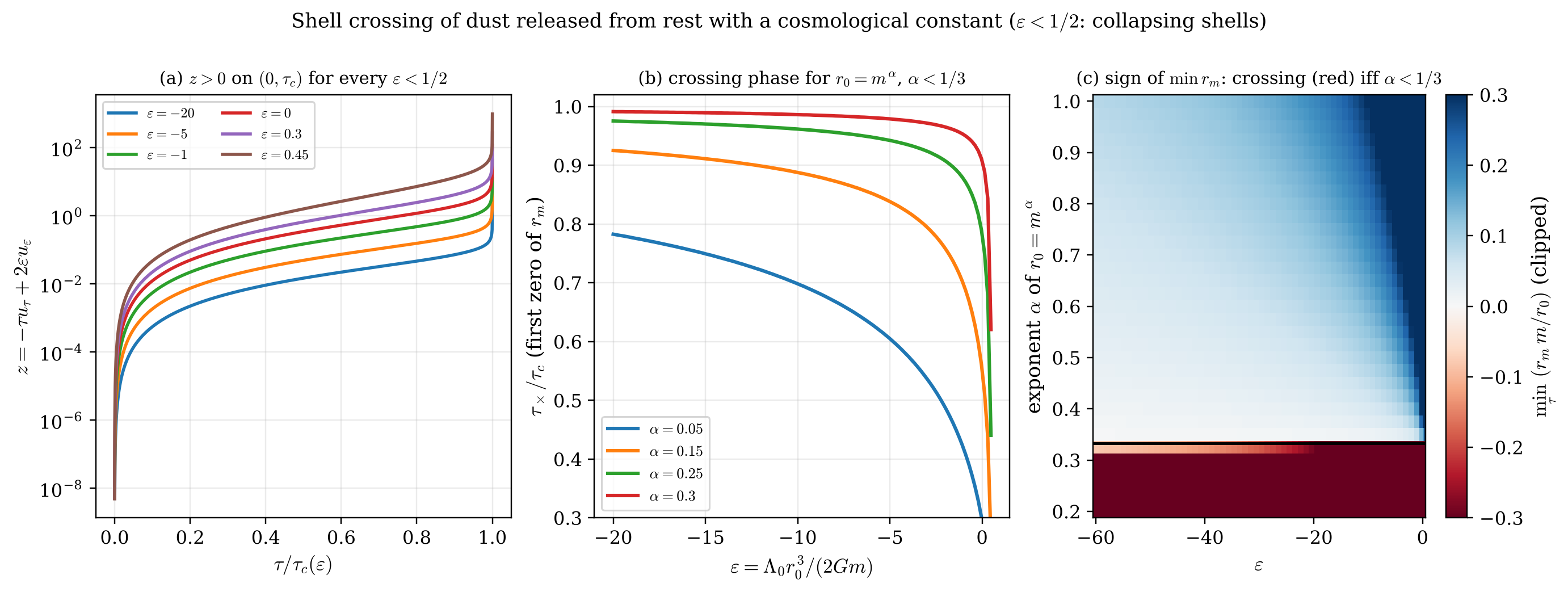}
\caption{Shell crossing of dust released from rest with a cosmological constant, for shells with $\varepsilon<1/2$. (a) The function $z(\upsilon;\varepsilon)$ of \eqref{eq:rmdust} for six values of $\varepsilon$; it is positive and diverges at the collapse phase $\upsilon_c(\varepsilon)$. (b) Phase $\upsilon_\times/\upsilon_c$ of the first zero of $r_m$ for $r_0=m^\alpha$, $\alpha=0.05,\,0.15,\,0.25,\,0.30$. (c) $\min_\upsilon(m\,r_m/r_0)$ over $(\alpha,\varepsilon)$ (colour clipped to $\pm0.3$); the black line is $\alpha=1/3$.}\label{fig:dust}
\end{figure}

\begin{theorem}[Exact shell-crossing criterion]\label{thm:crossing}
Let $\varepsilon(m)<\tfrac12$ and $0<t<t_c(m)$. Then
\begin{equation}\label{eq:rmdust}
r_m=r_0'\,u+\Upsilon\,r_0\,z,\qquad z:=-\upsilon u_\upsilon+2\varepsilon\,u_\varepsilon ,
\end{equation}
where $z(\upsilon;\varepsilon)$ solves $z_{\upsilon\upsilon}=(u^{-3}+\varepsilon)z+u^{-2}$, $z(0)=z_\upsilon(0)=0$, and satisfies $z>0$ on $(0,\upsilon_c)$ and $z\to\infty$ as $\upsilon\uparrow\upsilon_c$. Consequently:
\begin{enumerate}
\item[$(\mathrm i)$] if $\Upsilon(m)\ge0$, that is $3mr_0'\ge r_0$ (the mean enclosed density $m/r_0^3$ is non-increasing at $m$), then $r_m>0$ for all $0<t<t_c(m)$: the shell does not cross a neighbour before collapse;
\item[$(\mathrm{ii})$] if $\Upsilon(m)<0$, then $r_m$ has a zero in $(0,t_c(m))$: shell crossing precedes collapse.
\end{enumerate}
The criterion is independent of $\Lambda_0$. For $r_0=m^\alpha$ it reads: crossing before collapse iff $\alpha<1/3$ (for $\alpha=1/3$ all shells collapse simultaneously).
\end{theorem}
\begin{proof}
\emph{Formula for $r_m$.} Differentiating $r=r_0\,u(t/t_{\rm ff};\varepsilon)$ with respect to $m$,
\begin{equation}
r_m=r_0'u+r_0\bigl(u_\upsilon\,\upsilon_m+u_\varepsilon\,\varepsilon_m\bigr),\qquad \upsilon_m=-\upsilon\,\frac{t_{\rm ff}'}{t_{\rm ff}}=-\upsilon\Upsilon,\qquad \varepsilon_m=\varepsilon\Bigl(\frac{3r_0'}{r_0}-\frac1m\Bigr)=2\Upsilon\,\varepsilon ,
\end{equation}
which is \eqref{eq:rmdust}.

\emph{Equation for $z$.} Differentiating \eqref{eq:uode} with respect to $\varepsilon$, $v=u_\varepsilon$ solves
\begin{equation}
v_{\upsilon\upsilon}=\bigl(u^{-3}+\varepsilon\bigr)v+u,\qquad v(0)=v_\upsilon(0)=0 .
\end{equation}
Since $u_{\upsilon\upsilon\upsilon}=(u^{-3}+\varepsilon)u_\upsilon$, the function $y=\upsilon u_\upsilon$ satisfies $y_{\upsilon\upsilon}=(u^{-3}+\varepsilon)y+2u_{\upsilon\upsilon}$. Hence $z=-y+2\varepsilon v$ solves
\begin{equation}
z_{\upsilon\upsilon}=(u^{-3}+\varepsilon)z-2u_{\upsilon\upsilon}+2\varepsilon u=(u^{-3}+\varepsilon)z+u^{-2},\qquad z(0)=z_\upsilon(0)=0 .
\end{equation}

\emph{Monotonicity of $u$.} The first integral of \eqref{eq:uode} is $u_\upsilon^2=\frac1u-1+\varepsilon(u^2-1)=(1-u)\bigl[\frac1u-\varepsilon(1+u)\bigr]$. The bracket is decreasing in $u$ and equals $1-2\varepsilon>0$ at $u=1$, so $u_\upsilon^2>0$ on $0<u<1$. Since $u_{\upsilon\upsilon}(0)=\varepsilon-\frac12<0$, $u$ decreases strictly from $1$ to $0$, and $\upsilon_c=\int_0^1\mathrm du/|u_\upsilon|<\infty$ because $|u_\upsilon|\simeq u^{-1/2}$ as $u\to0$.

\emph{Positivity of $z$.} The function $\psi:=-u_\upsilon$ is therefore positive on $(0,\upsilon_c)$, and it solves the homogeneous equation
\begin{equation}
\psi_{\upsilon\upsilon}=(u^{-3}+\varepsilon)\psi,\qquad \psi(0)=0,\quad \psi_\upsilon(0)=\tfrac12-\varepsilon>0 .
\end{equation}
For $q=z/\psi$,
\begin{equation}
\bigl(\psi^2q_\upsilon\bigr)_\upsilon=\bigl(\psi z_\upsilon-\psi_\upsilon z\bigr)_\upsilon=\psi z_{\upsilon\upsilon}-\psi_{\upsilon\upsilon}z=\psi\,u^{-2}>0 ,
\end{equation}
and $\psi^2q_\upsilon=\psi z_\upsilon-\psi_\upsilon z\to0$ as $\upsilon\to0$ because $\psi$, $z$ and $z_\upsilon$ vanish at $0$ while $\psi_\upsilon$ is bounded. Hence $\psi^2q_\upsilon>0$ on $(0,\upsilon_c)$, so $q$ is increasing, and $q(0^+)=\lim z/\psi=\lim z_\upsilon/\psi_\upsilon=0$ by l'H\^opital's rule. Therefore $q>0$ and $z>0$ on $(0,\upsilon_c)$.

\emph{Blow-up of $z$.} For $\upsilon>\upsilon_0$ one has $z\ge q(\upsilon_0)\,\psi$, and the first integral
\begin{equation}
\psi^2=u_\upsilon^2=\frac1u-1+\varepsilon\,(u^2-1)
\end{equation}
tends to $+\infty$ as $u\to0$; hence $z\to\infty$ as $\upsilon\uparrow\upsilon_c$.

\emph{Conclusions.} (i) If $\Upsilon\ge0$, then $r_0'u>0$ and $\Upsilon r_0z\ge0$, so $r_m>0$. (ii) If $\Upsilon<0$, then $r_0'u$ stays bounded while $\Upsilon r_0z\to-\infty$, so $r_m$ changes sign. For $r_0=m^\alpha$, $\Upsilon=(3\alpha-1)/(2m)$.
\end{proof}
For $\Lambda_0=0$ this is \cite[Prop. 7.2]{Sh26a}; for $\Lambda_0\neq0$ the new statement is that the cosmological term, although it changes every collapse time, leaves the crossing criterion untouched. The mechanism is the sign structure of \eqref{eq:rmdust}: $z$ is positive for every $\varepsilon<\tfrac12$ (Figure \ref{fig:dust}(a)), so only the sign of $\Upsilon$ matters. Figure \ref{fig:dust}(b) shows the phase $\upsilon_\times/\upsilon_c$ of the first zero of $r_m$ for $\alpha<1/3$: it depends on $\varepsilon$, hence on the shell and on $\Lambda_0$, and is always smaller than $1$, which is the statement that crossing precedes collapse; panel (c) maps $\min_\upsilon(m\,r_m/r_0)$ over $(\alpha,\varepsilon)$ and shows the sign change exactly at $\alpha=1/3$.

\begin{figure}[H]\centering
\includegraphics[width=0.98\textwidth]{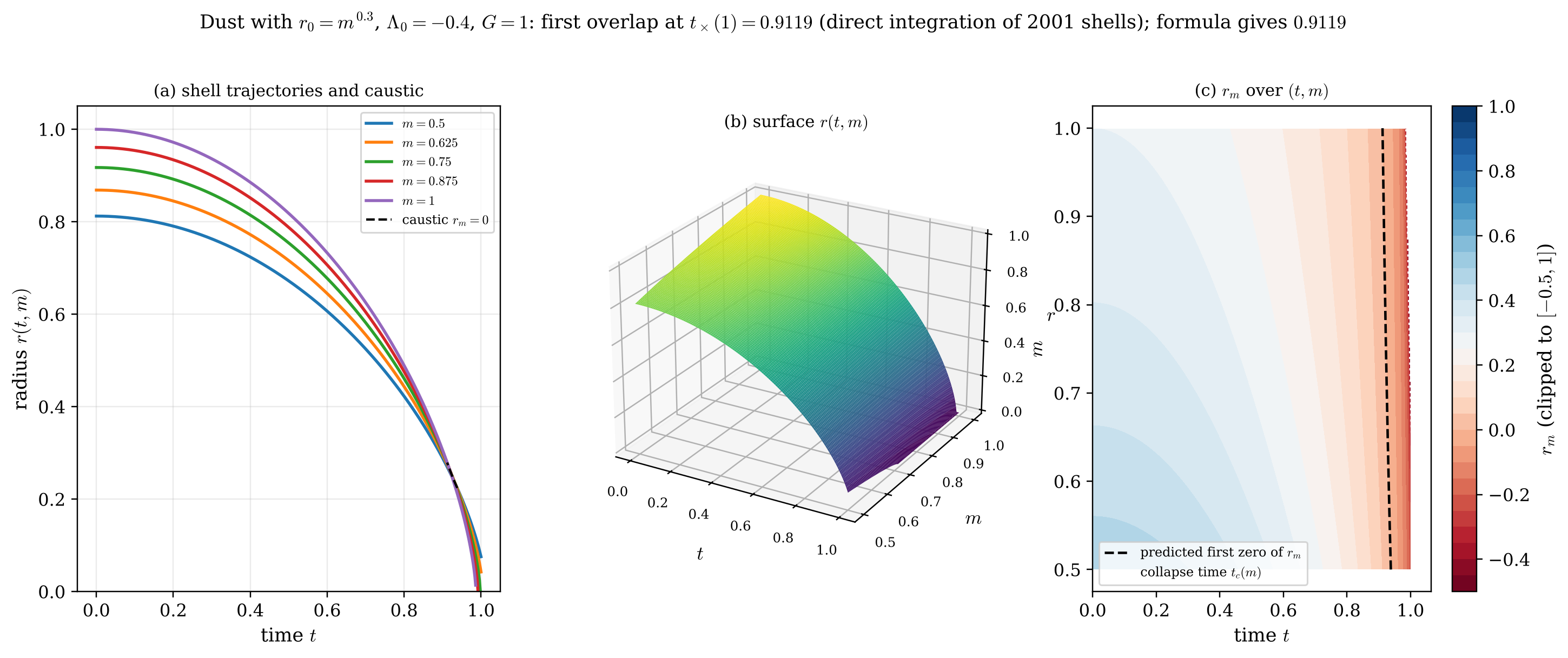}
\caption{Dust with $r_0=m^{0.3}$, $\Lambda_0=-0.4$, $G=1$. (a) Shell trajectories $r(t,m)$ for $m=0.5,\,0.625,\,0.75,\,0.875,\,1$ and the caustic $r_m=0$ (dashed). (b) The surface $r(t,m)$. (c) The sign of $r_m$ over $(t,m)$ with the predicted caustic $t_\times(m)$ (dashed) and the collapse time $t_c(m)$ (dotted).}\label{fig:caustic}
\end{figure}

\paragraph{Numerical validation.} We tested \eqref{eq:rmdust} against central differences of the directly integrated shell trajectories ($r_0=m^{0.4}$, $\Lambda_0=-3$, $m=1$, $t=0.1,\,0.25,\,0.4,\,0.55$): the relative difference is $1.6\times10^{-9}$. For $r_0=m^{0.3}$, $G=1$, shells $m\in[0.5,1]$ ($2001$ shells integrated with \texttt{DOP853}, tolerance $10^{-12}$), the first overlap occurs at the outer edge $m=1$; Table \ref{tab:dust} compares it with the first zero of \eqref{eq:rmdust}, and Figure \ref{fig:caustic} shows the case $\Lambda_0=-0.4$.
\begin{table}[H]\centering\small
\caption{First shell crossing for dust with $r_0=m^{0.3}$, $m\in[0.5,1]$, $G=1$: first zero of $r_m$ from \eqref{eq:rmdust} at $m=1$ and first overlap in the direct integration of $2001$ shells (output spacing $\Delta t$).}\label{tab:dust}
\begin{tabular}{@{}rccc@{}}\toprule
$\Lambda_0$ & formula \eqref{eq:rmdust} & direct integration & $\Delta t$\\\midrule
$0$ & $1.008075$ & $1.008105$ & $2.7\times10^{-4}$\\
$-0.4$ & $0.911861$ & $0.911922$ & $2.3\times10^{-4}$\\
$+0.3$ & $1.110105$ & $1.110147$ & $3.2\times10^{-4}$\\
\bottomrule\end{tabular}\end{table}
\begin{figure}[H]\centering
\includegraphics[width=0.98\textwidth]{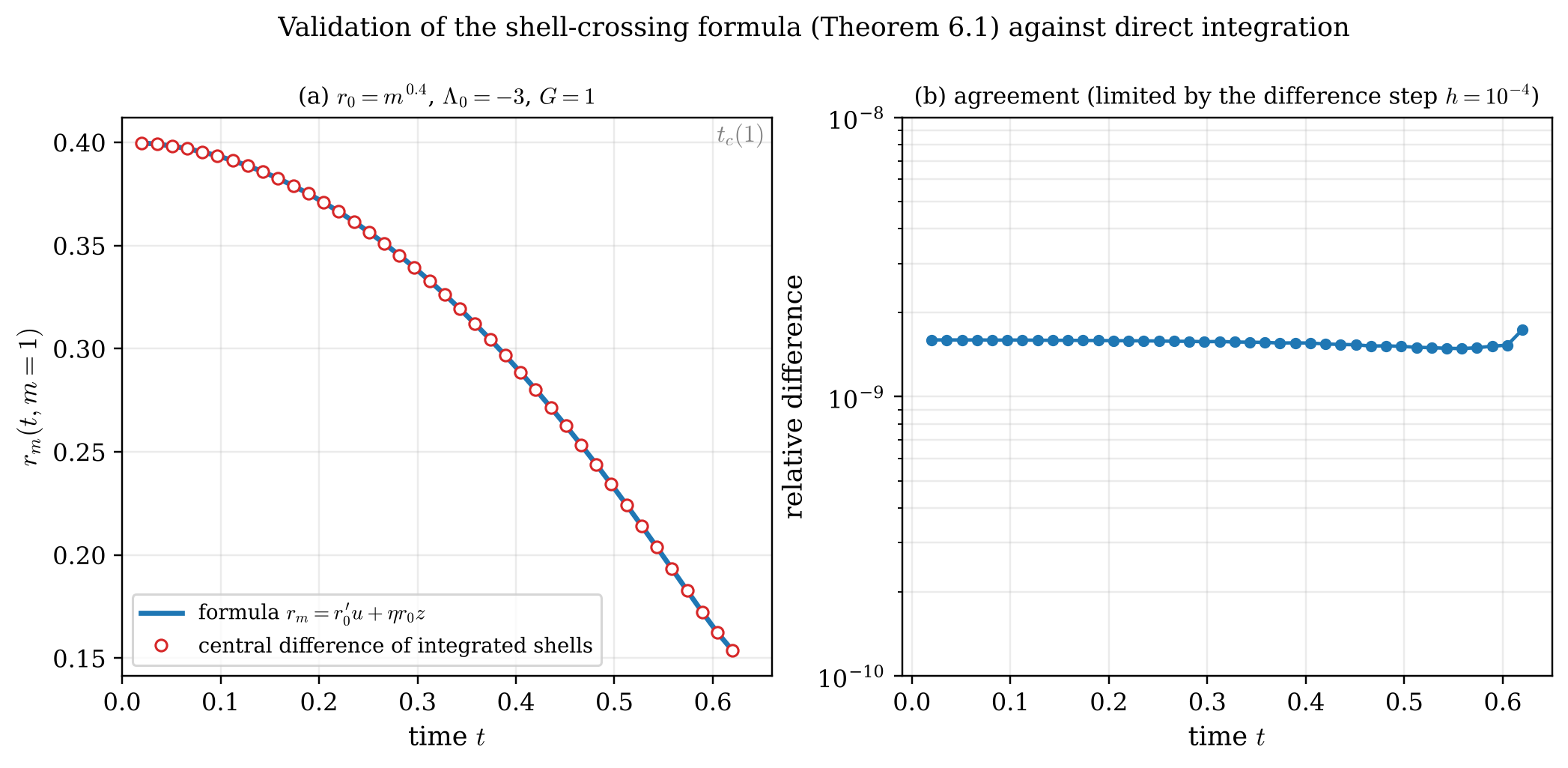}
\caption{Validation of \eqref{eq:rmdust} for $r_0=m^{0.4}$, $\Lambda_0=-3$, $G=1$, shell $m=1$ ($t_c(1)=0.66$). (a) $r_m(t,1)$ from the formula and from central differences of directly integrated neighbouring shells (step $h=10^{-4}$). (b) Relative difference, of order $10^{-9}$ and limited by the difference step.}\label{fig:dustval}
\end{figure}
In all three cases, the difference is below the output spacing. For $\Lambda_0=0$, the value $1.008075$ is the one given in \cite{Sh26a}.

\section{Numerical method and validation}\label{sec:num}
\subsection{The scheme and its discrete symmetry}
We use the Lagrangian scheme of \cite{Sh26a} with the extra term $\Lambda(t)\,r$. It is a staggered Lagrangian scheme of the classical type of \cite{vNR50} (without artificial viscosity, which is not needed for the smooth flows considered), and is close in spirit to particle (follow-the-leader) discretisations of conservation laws \cite{DFFIR27}. On nodes $0=m_0<\dots<m_N=M$ define
\[
V_j=\frac{r_{j+1}^3-r_j^3}{3},\qquad \mathcal J_j=\frac{V_j}{\Delta m_j},\qquad P_j=KJ_j^{-\gamma},\qquad \mu_i=\tfrac12\bigl(\Delta m_{i-1}+\Delta m_i\bigr)\quad(\mu_N=\tfrac12\Delta m_{N-1}),
\]
where the $\mu_i$ are the node masses. The scheme is
\begin{equation}\label{eq:scheme}
\mu_i\ddot r_i=-\frac{Gm_i\mu_i}{r_i^2}+\Lambda(t)\,\mu_ir_i+r_i^2\,(P_{i-1}-P_i),\qquad i=1,\dots,N,\quad r_0=0,\ P_N=0 .
\end{equation}
The time integrator is \texttt{DOP853} (SciPy) with relative tolerance $10^{-12}$ and absolute tolerance $10^{-14}$. For the star tests ($\gamma=4/3$, $K=G=1$, $\lambda=0.003$) the nodes are uniform in the comoving radius $x$, the masses $m_i$ are those of the profile \eqref{eq:prof}, and the surface radius is where $\Pi<10^{-13}$ ($x_s=10.2779$, $M=16.4573$; $M/M_{\rm Edd}=1.0193$).
\begin{proposition}[Discrete properties]\label{prop:disc}
\begin{enumerate}
\item[$(\mathrm a)$] The discrete energy $E_d=\tfrac12\sum\mu_i\dot r_i^2-G\sum m_i\mu_i/r_i+\sum_j\frac{K}{\gamma-1}\Delta m_jJ_j^{1-\gamma}-\tfrac12\Lambda\sum\mu_ir_i^2$ satisfies $\dot E_d=-\tfrac12\Lambda'(t)\sum\mu_ir_i^2$; it is conserved for constant $\Lambda$.
\item[$(\mathrm b)$] (Discrete homologous covariance.) For $\gamma=4/3$ and $\Ent\equiv K$, let $\bar r_i>0$ satisfy the discrete profile equation $-Gm_i\mu_i/\bar r_i^2+\bar r_i^2(P^{\bar r}_{i-1}-P^{\bar r}_i)=-\lambda_d\mu_i\bar r_i$, $i=1,\dots,N$. Then $r_i(t)=a(t)\bar r_i$ is an exact solution of \eqref{eq:scheme} iff $a^2a''=-\lambda_d+\Lambda(t)a^3$.
\item[$(\mathrm c)$] For a static discrete star with $\Lambda\equiv\Lambda_0$ one has $\lambda_d=\Lambda_0$ and the homologous direction $\delta r_i=\bar r_i$ is an eigenvector of the linearisation with eigenvalue $\nu=3\Lambda_0$ exactly, for every $N$.
\end{enumerate}
\end{proposition}
\begin{proof}
(a) Put $V_j=(r_{j+1}^3-r_j^3)/3$ ($r_0=0$) and $\mathcal U_j(V)=\frac{K}{\gamma-1}\Delta m_j^{\gamma}V^{1-\gamma}$, so that $\frac{K}{\gamma-1}\Delta m_jJ_j^{1-\gamma}=\mathcal U_j(V_j)$, and
\[
\Phi(r,t)=-G\sum_im_i\mu_i/r_i+\sum_jU_j(V_j)-\tfrac12\Lambda(t)\sum_i\mu_ir_i^2 .
\]
Since $\partial V_{i-1}/\partial r_i=r_i^2$, $\partial V_i/\partial r_i=-r_i^2$ and $\mathcal U_j'(V_j)=-K\Delta m_j^{\gamma}V_j^{-\gamma}=-P_j$,
\[
\frac{\partial\Phi}{\partial r_i}=\frac{Gm_i\mu_i}{r_i^2}-\Lambda\mu_ir_i-r_i^2\bigl(P_{i-1}-P_i\bigr),\qquad i=1,\dots,N\quad(P_N=0),
\]
so \eqref{eq:scheme} reads $\mu_i\ddot r_i=-\partial\Phi/\partial r_i$ and $E_d=\tfrac12\sum\mu_i\dot r_i^2+\Phi$. Therefore
\[
\dot E_d=\sum_i\dot r_i\Bigl(\mu_i\ddot r_i+\frac{\partial\Phi}{\partial r_i}\Bigr)+\partial_t\Phi=\partial_t\Phi=-\tfrac12\Lambda'(t)\sum_i\mu_ir_i^2 .
\]

(b) For $\gamma=4/3$ and $r_i=a\bar r_i$ one has $V_j=a^3V_j^{\bar r}$ and
\begin{equation}
\begin{gathered}
P_j=K\bigl(V_j/\Delta m_j\bigr)^{-4/3}=a^{-4}P_j^{\bar r},\qquad r_i^2\bigl(P_{i-1}-P_i\bigr)=a^{-2}\bar r_i^2\bigl(P^{\bar r}_{i-1}-P^{\bar r}_i\bigr),\\
\frac{Gm_i\mu_i}{r_i^2}=a^{-2}\,\frac{Gm_i\mu_i}{\bar r_i^2},
\end{gathered}
\end{equation}
while the $\Lambda$-term equals $\Lambda\,a\,\mu_i\bar r_i$. Using the discrete profile equation, \eqref{eq:scheme} becomes
\begin{equation}
\mu_i\bar r_i\,a''=-\lambda_d\,\mu_i\bar r_i\,a^{-2}+\Lambda\,a\,\mu_i\bar r_i ,
\end{equation}
and dividing by $\mu_i\bar r_i$ gives $a^2a''=-\lambda_d+\Lambda a^3$, independent of $i$, exactly as in Theorem \ref{thm:hom}.

(c) At $a=1$ the static condition is $\lambda_d=\Lambda_0$. Linearising $a''=\Lambda_0a-\lambda_d/a^2$ about $a=1$ gives $\delta a''=(\Lambda_0+2\lambda_d)\,\delta a=3\Lambda_0\,\delta a$, and since $r_i=a\bar r_i$ is an exact solution for every $a$, the direction $\delta r_i=\bar r_i$ is an eigenvector of the Jacobian with eigenvalue $3\Lambda_0$.
\end{proof}
The scheme therefore preserves the one structural fact on which the exact reduction rests. We confirmed (b) numerically: started from its discrete equilibrium with $a_0=1.01$, the mass mean $\langle r_i/\bar r_i\rangle$ agrees with the exact solution of $a''=\Lambda_0a-\Lambda_0/a^2$ to $2.1\times10^{-13}$ on $0\le t\le45$, and the spread of $r_i/\bar r_i$ over the nodes stays below $7\times10^{-12}$ ($N=80$, check $\mathrm{N}3$).

\begin{proposition}[Second-order consistency]\label{prop:consist}
Let $m_i=\mathsf m(i/N)$ with $\mathsf m\in C^3([0,1])$ increasing, $\mathsf m'>0$, $h=1/N$, and let $r\in C^2$ in $t$ and $C^4$ in $m$ be a solution of \eqref{eq:model} with $r,r_m>0$ on $[m_a,m_b]\subset(0,M)$. Then the residual of \eqref{eq:scheme} for $r_i(t)=r(t,m_i)$,
\[
\mathcal R_i:=r_{tt}(t,m_i)+\frac{Gm_i}{r_i^2}-\Lambda r_i-\frac{r_i^2}{\mu_i}\bigl(P_{i-1}-P_i\bigr),
\]
satisfies $\mathcal R_i=O(h^2)$ uniformly for the nodes with $m_i$ in a compact subinterval of $(m_a,m_b)$.
\end{proposition}
\begin{proof}
\emph{Step 1: cell averages.} Since $V_j=\int_{m_j}^{m_{j+1}}r^2r_m\dd m$ (because $\partial_m(r^3/3)=r^2r_m$), $\mathcal J_j=V_j/\Delta m_j$ is the cell average of $\mathcal J=r^2r_m$. With $c_j=\tfrac12(m_j+m_{j+1})$,
\[
\mathcal J_j=\mathcal J(c_j)+\tfrac1{24}\Delta m_j^2\mathcal J''(c_j)+O(h^3),\qquad P_j=KJ_j^{-\gamma}=P(c_j)+\Delta m_j^2\,g(c_j)+O(h^3),
\]
where $P=Kr^{-2\gamma}r_m^{-\gamma}=KJ^{-\gamma}$ and $g=-\gamma KJ^{-\gamma-1}\mathcal J''/24$ is continuously differentiable ($\mathcal J''\in C^1$ because $r\in C^4$).

\emph{Step 2: the correction terms differ by $O(h^3)$.} Because $\Delta m_j=h\mathsf m'((j+\tfrac12)h)+O(h^3)$ and $\mathsf m\in C^3$,
\[
\Delta m_i^2\,g(c_i)-\Delta m_{i-1}^2\,g(c_{i-1})=O(h^3).
\]

\emph{Step 3: central difference.} The node masses satisfy $\mu_i=\tfrac12(\Delta m_{i-1}+\Delta m_i)=c_i-c_{i-1}$, so $(P(c_i)-P(c_{i-1}))/\mu_i$ is a central difference of $P\in C^3$ about
\[
\bar m_i=\tfrac12(c_i+c_{i-1})=m_i+\tfrac14(\Delta m_i-\Delta m_{i-1})=m_i+O(h^2),
\]
hence $=P_m(\bar m_i)+O(h^2)=P_m(m_i)+O(h^2)$.

\emph{Step 4: conclusion.} Steps 1-3 give
\[
\frac{P_i-P_{i-1}}{\mu_i}=P_m(m_i)+O(h^2),
\]
since the $O(h^3)$ terms are divided by $\mu_i\sim h$. At $m=m_i$ equation \eqref{eq:model} gives $r_{tt}+Gm/r^2-\Lambda r=-r^2P_m$, so
\[
\mathcal R_i=r_i^2\Bigl[\frac{P_i-P_{i-1}}{\mu_i}-P_m(m_i)\Bigr]=O(h^2).
\]
\end{proof}
Proposition \ref{prop:consist} does not apply at the centre, where $r\sim m^{1/3}$, nor at the free surface, where $r_m\to\infty$; there the solution is not smooth in $m$. On the exact static star $r_i=x(m_i)$ the residual, evaluated for $0.1\le m/M\le0.9$ on meshes uniform in $x$, decreases with order $2.00$ for $N=40,\dots,1280$ (script \texttt{consistency\_check.py}, from $7.0\times10^{-3}$ at $N=40$ to $6.8\times10^{-6}$ at $N=1280$). Consistency is not convergence: a stability estimate for the nonlinear scheme is not proved here (Open problem \ref{prob:conv}), and the convergence orders reported below are measured.

\subsection{Accuracy against the exact homologous solutions}
\begin{figure}[H]\centering
\includegraphics[width=0.8\textwidth]{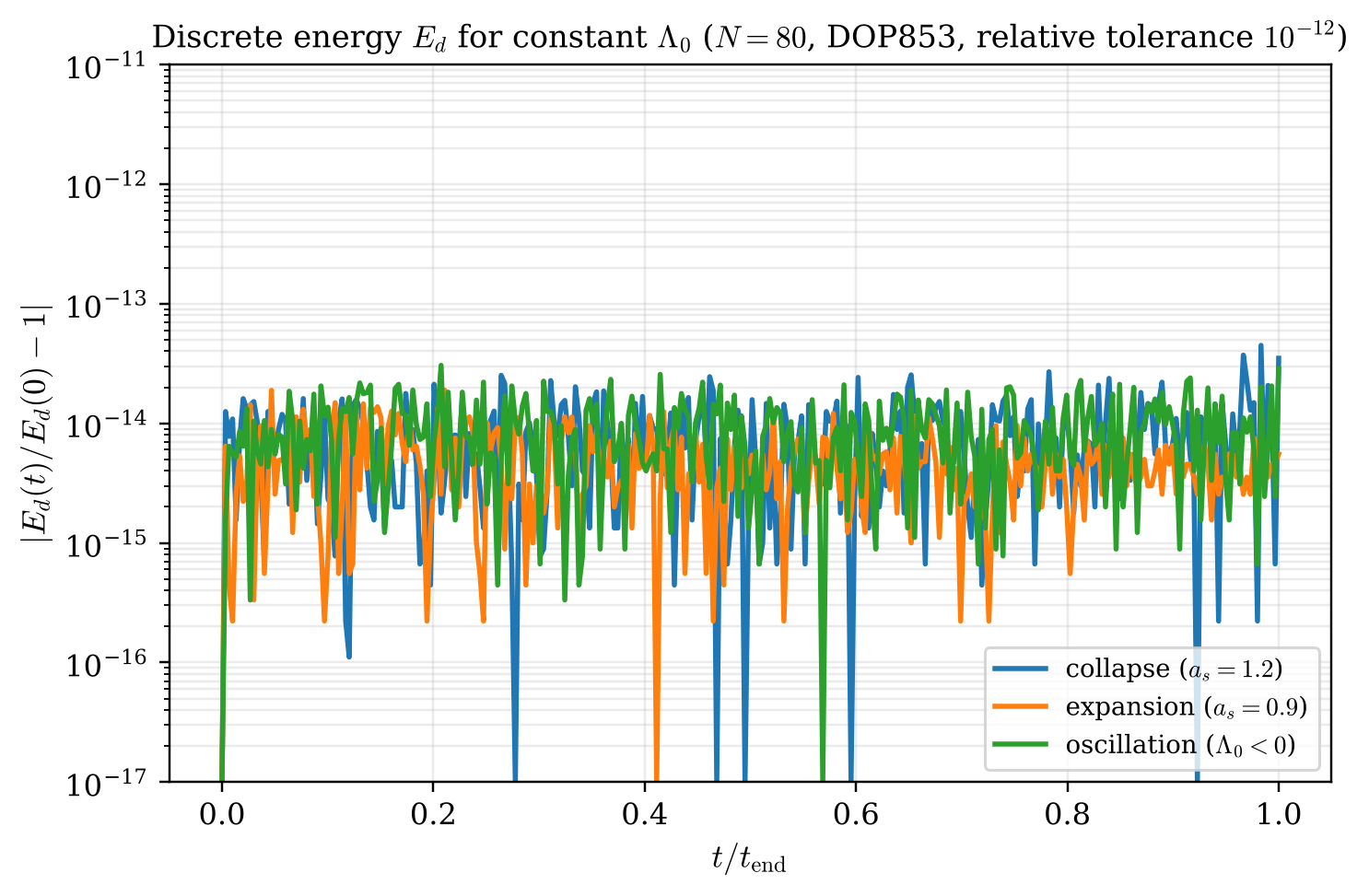}
\caption{Relative drift $|E_d(t)/E_d(0)-1|$ of the discrete energy for the collapse, expansion and oscillation cases of Table \ref{tab:conv} ($N=80$); the drift stays at the level $10^{-14}$ of the time integration.}\label{fig:edrift}
\end{figure}

\begin{figure}[H]\centering
\includegraphics[width=0.98\textwidth]{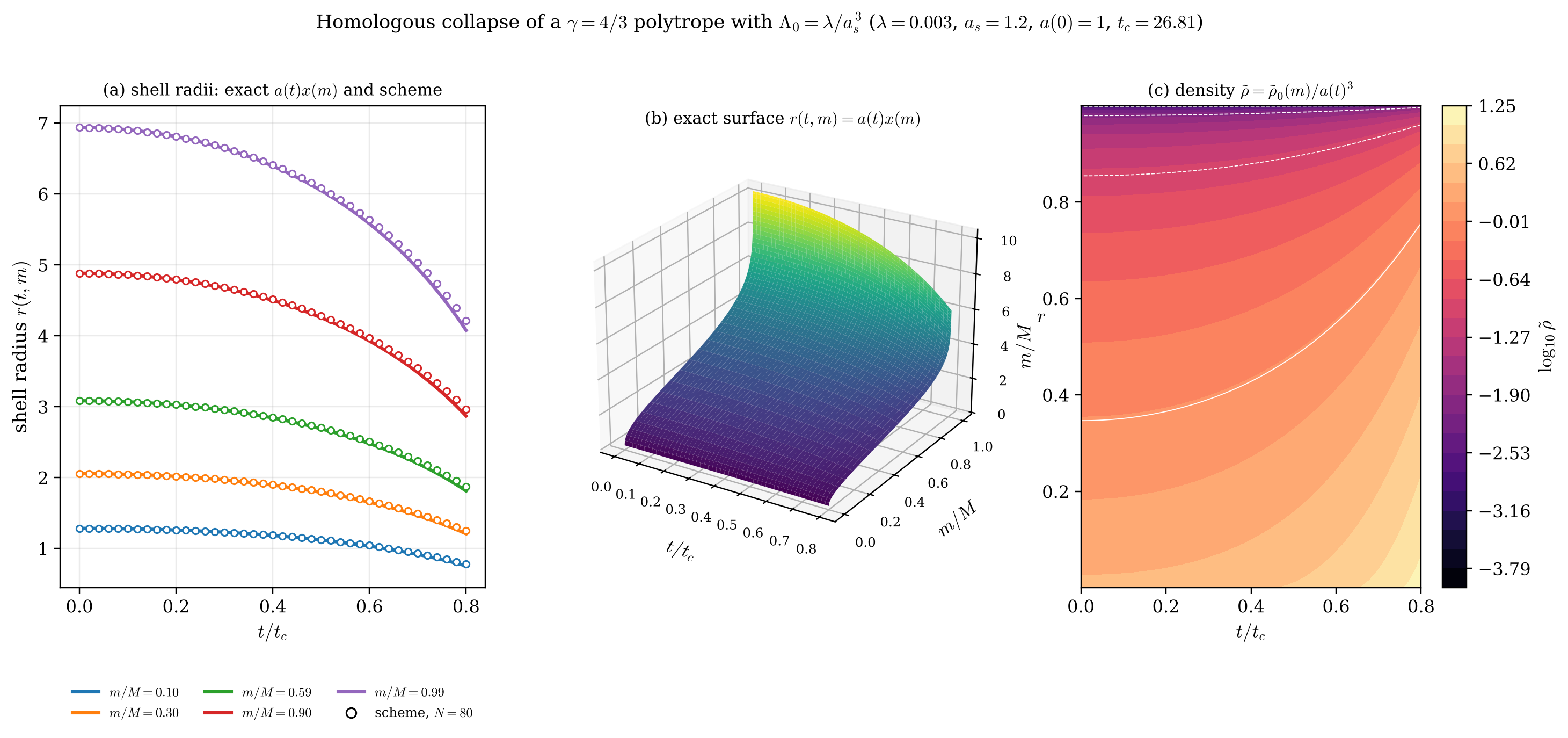}
\caption{Homologous collapse of a $\gamma=4/3$ polytrope with $\Lambda_0=\lambda/a_s^3$ ($\lambda=0.003$, $a_s=1.2$, $a(0)=1$, $t_c=26.81$). (a) Shell radii for $m/M=0.10,\,0.30,\,0.59,\,0.90,\,0.99$: exact $a(t)x(m)$ (lines) and the scheme with $N=80$ (open circles). (b) Exact surface $r(t,m)$. (c) Density $\log_{10}\tilde\rho=\log_{10}(\tilde\rho_0(m)/a(t)^3)$ over $(t/t_c,m/M)$ with the contours $-3,-2,-1,0$ in white.}\label{fig:collapse}
\end{figure}

\begin{figure}[H]\centering
\includegraphics[width=0.8\textwidth]{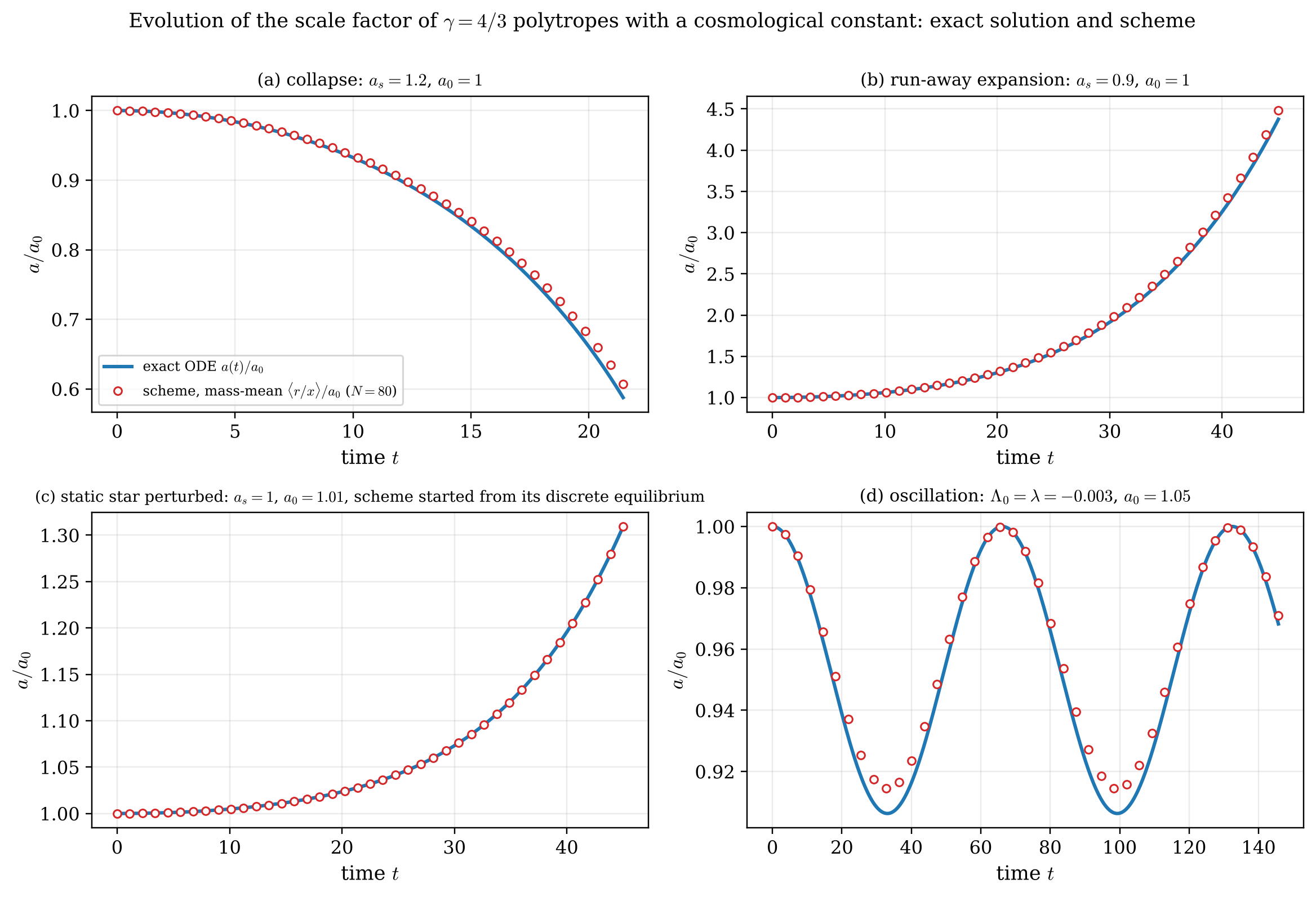}
\caption{Scale factor of homologous polytropes with a cosmological constant: exact solution of \eqref{eq:aeq} (line) and mass mean of the scheme (circles, $N=80$). (a) Collapse, $a_s=1.2$. (b) Runaway expansion, $a_s=0.9$. (c) Static star perturbed to $a_0=1.01$ (unstable), scheme started from its discrete equilibrium. (d) Oscillation of the stable star $\Lambda_0=\lambda=-0.003$, $a_0=1.05$.}\label{fig:regimes}
\end{figure}

\begin{figure}[H]\centering
\includegraphics[width=0.62\textwidth]{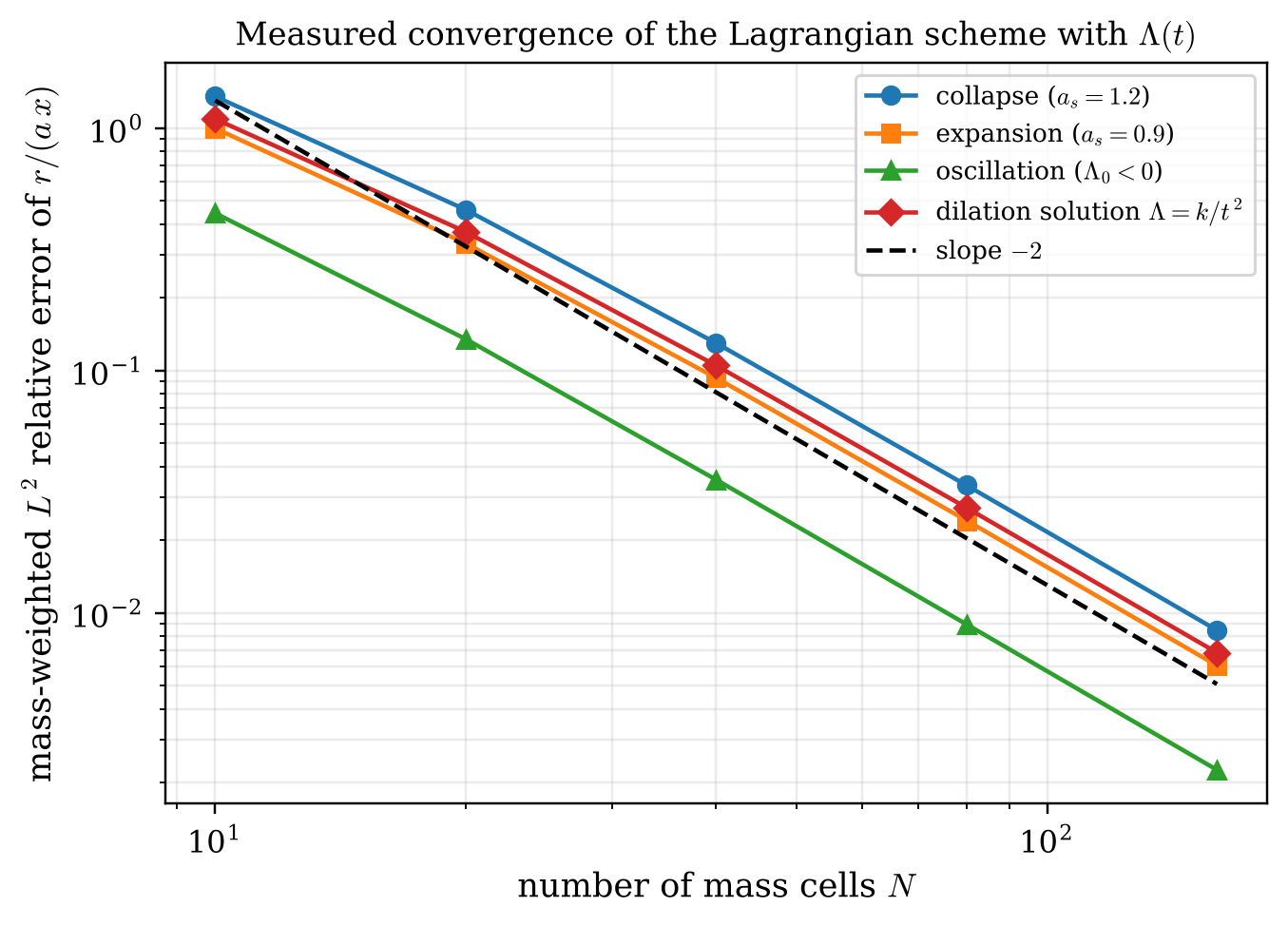}
\caption{Mass-weighted $L^2$ error of $r_i/(a(t)x_i)$ versus the number of cells $N$ for the four regimes of Table \ref{tab:conv}; the dashed line has slope $-2$.}\label{fig:conv}
\end{figure}

We compared the scheme with the exact solutions $r=a(t)x(m)$ in the four regimes of Table \ref{tab:conv}. The mass-weighted $L^2$ error converges with the measured order $1.9$ to $2.0$ at fine resolution (the first doubling is pre-asymptotic, Figure \ref{fig:conv}), the order that Proposition \ref{prop:consist} predicts for a stable consistent scheme. Figures \ref{fig:collapse} and \ref{fig:regimes} compare the shell radii and the scale factors with the exact solutions, and Figure \ref{fig:edrift} shows the energy drift listed in Table \ref{tab:conv}. The maximum-norm error is attained at the outermost nodes, where the density vanishes like $(x_s-x)^3$, and does not converge; the mass-weighted $L^2$ error is the relevant measure for energy-type quantities, as in \cite{Sh26a}.
\begin{table}[H]\centering\small
\caption{Homologous $\gamma=4/3$ polytrope with $\lambda=0.003$, $K=G=1$, free surface: mass-weighted $L^2$ error of $r_i/(a(t)x_i)$ over $0\le t\le t_{\rm end}$, observed order between successive meshes, and drift of the discrete energy $E_d=K_{\rm kin}+W+U-\frac12\Lambda_0\sum_i\mu_ir_i^2$. Cases: collapse ($a_s=1.2$, $a_0=1$, $t_{\rm end}=0.8t_c=21.45$), expansion ($a_s=0.9$, $a_0=1$, $t_{\rm end}=45$), oscillation of the stable star ($\lambda=\Lambda_0=-0.003$, $M=15.8613$, $x_s=9.0717$, $a_0=1.05$, $t_{\rm end}=2.2\times2\pi/\sqrt{3|\Lambda_0|}$) and the dilation solution ($\Lambda=k/t^2$, $k=0.5$, $t\in[10,60]$, no conserved energy).}\label{tab:conv}
\begin{tabular}{@{}rcccccccc@{}}\toprule
$N$ & \multicolumn{2}{c}{collapse} & \multicolumn{2}{c}{expansion} & \multicolumn{2}{c}{oscillation} & \multicolumn{2}{c}{dilation}\\
 & $L^2$ error & order & $L^2$ error & order & $L^2$ error & order & $L^2$ error & order\\\midrule
$10$ & $1.35\times10^{0}$ & - & $9.97\times10^{-1}$ & - & $4.45\times10^{-1}$ & - & $1.09\times10^{0}$ & -\\
$20$ & $4.61\times10^{-1}$ & $1.55$ & $3.34\times10^{-1}$ & $1.58$ & $1.35\times10^{-1}$ & $1.72$ & $3.73\times10^{-1}$ & $1.55$\\
$40$ & $1.30\times10^{-1}$ & $1.83$ & $9.32\times10^{-2}$ & $1.84$ & $3.54\times10^{-2}$ & $1.93$ & $1.05\times10^{-1}$ & $1.83$\\
$80$ & $3.36\times10^{-2}$ & $1.95$ & $2.40\times10^{-2}$ & $1.96$ & $8.96\times10^{-3}$ & $1.98$ & $2.71\times10^{-2}$ & $1.95$\\
$160$ & $8.47\times10^{-3}$ & $1.99$ & $6.05\times10^{-3}$ & $1.99$ & $2.25\times10^{-3}$ & $2.00$ & $6.84\times10^{-3}$ & $1.99$\\
\midrule
\multicolumn{9}{@{}l}{energy drift (collapse), $N\ge20$: $\le4.4\times10^{-14}$}\\
\multicolumn{9}{@{}l}{energy drift (expansion), $N\ge20$: $\le3.6\times10^{-14}$}\\
\multicolumn{9}{@{}l}{energy drift (oscillation), $N\ge20$: $\le2.9\times10^{-14}$}\\
\bottomrule\end{tabular}\end{table}

\subsection{Spectrum of the discrete static star}
\begin{figure}[H]\centering
\includegraphics[width=0.98\textwidth]{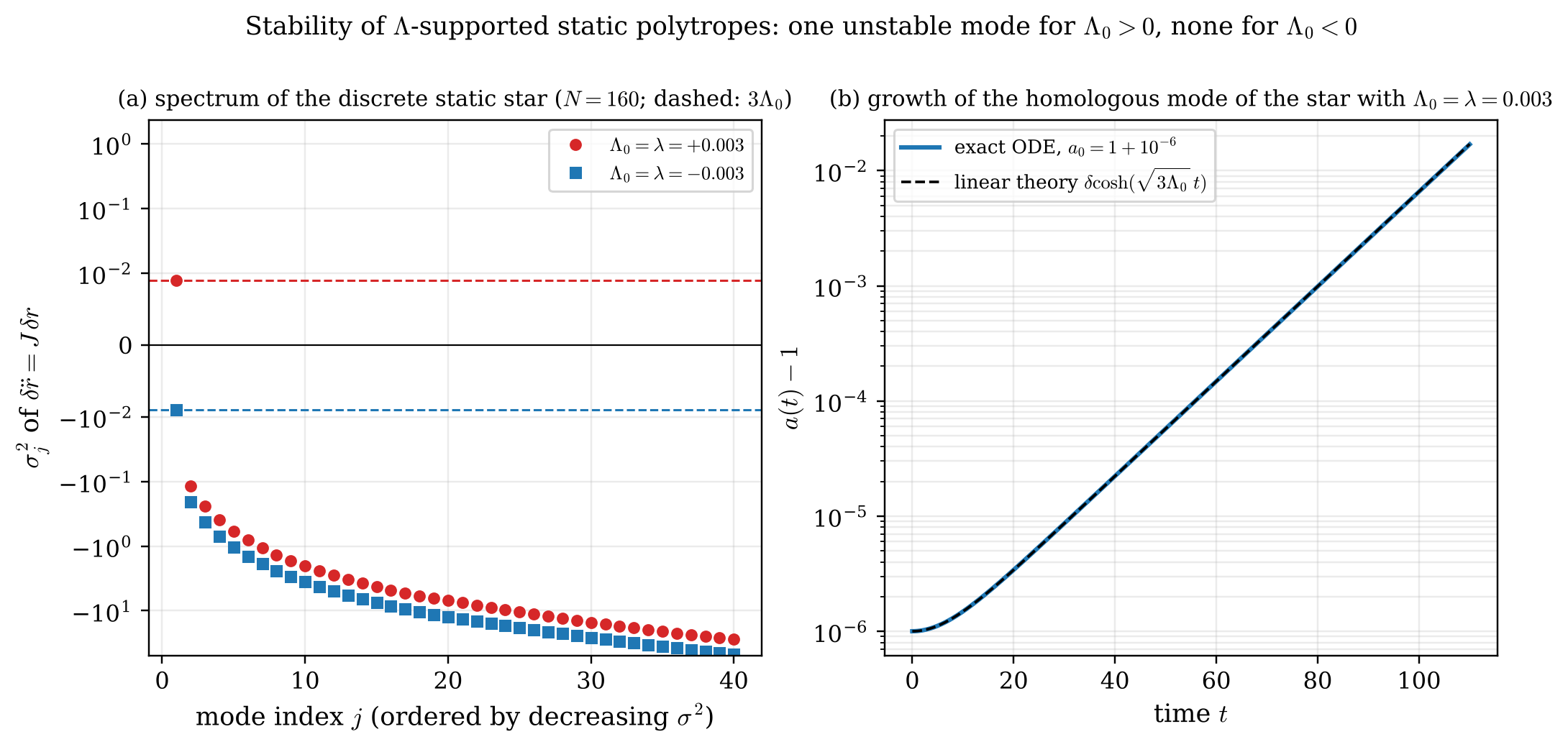}
\caption{Stability of $\Lambda$-supported static polytropes. (a) The $40$ largest eigenvalues $\nu_j$ of $\delta\ddot r=\mathsf J\delta r$ for $\Lambda_0=\lambda=\pm0.003$ ($N=160$; symmetric logarithmic scale; dashed lines: $3\Lambda_0=\pm0.009$). (b) Growth of $a(t)-1$ for the exact homologous mode started at $a_0=1+10^{-6}$ (line) and the linear prediction $\delta\cosh(\sqrt{3\Lambda_0}\,t)$ (dashed).}\label{fig:stab}
\end{figure}

For the static star of Proposition \ref{prop:static} ($a_s=1$, $\Lambda_0=\lambda=\pm0.003$) we computed the discrete equilibrium (Levenberg-Marquardt followed by Newton iterations with a complex-step Jacobian; residual below $1.3\times10^{-12}$ for all $N$; for $\Lambda_0=+0.003$ it differs from the continuum profile by $1.6\times10^{-1}$ at the outermost node for $N=20$ and $8\times10^{-3}$ for $N=160$) and the full spectrum of the Jacobian of \eqref{eq:scheme}. Table \ref{tab:spec} and Figure \ref{fig:stab} show $\nu_1=3\Lambda_0$ to ten digits at every $N$ (Proposition \ref{prop:disc}(c)); the second eigenvalue is $-0.118$ for $\Lambda_0=+0.003$ and $-0.209$ for $\Lambda_0=-0.003$. Theorem \ref{thm:spec} proves the structure behind these numbers, and Theorem \ref{thm:linstab} is its continuum counterpart.
\begin{table}[H]\centering\small
\caption{Spectrum of the linearisation $\delta\ddot r=\mathsf J\,\delta r$ about the discrete static star ($\Lambda_0=\lambda=\pm0.003$): relative deviation $\nu_1/(3\Lambda_0)-1$ of the largest eigenvalue (the homologous mode), second eigenvalue $\nu_2$, and residual $\max_i|\ddot r_i|$ of the equilibrium (complex-step Jacobian, Newton-polished).}\label{tab:spec}
\begin{tabular}{@{}rcccccc@{}}\toprule
 & \multicolumn{3}{c}{$\Lambda_0=\lambda=+0.003$} & \multicolumn{3}{c}{$\Lambda_0=\lambda=-0.003$}\\
$N$ & $\nu_1/(3\Lambda_0)-1$ & $\nu_2$ & residual & $\nu_1/(3\Lambda_0)-1$ & $\nu_2$ & residual\\\midrule
$20$ & $3.0\times10^{-13}$ & $-0.1712$ & $2.9\times10^{-15}$ & $-1.4\times10^{-14}$ & $-0.1757$ & $2.2\times10^{-15}$\\
$40$ & $4.6\times10^{-13}$ & $-0.1291$ & $7.3\times10^{-15}$ & $3.6\times10^{-13}$ & $-0.1992$ & $1.0\times10^{-14}$\\
$80$ & $-2.0\times10^{-12}$ & $-0.1208$ & $3.4\times10^{-14}$ & $3.0\times10^{-13}$ & $-0.2065$ & $5.6\times10^{-14}$\\
$160$ & $9.0\times10^{-12}$ & $-0.1189$ & $2.2\times10^{-13}$ & $-2.2\times10^{-12}$ & $-0.2085$ & $3.5\times10^{-13}$\\
$320$ & $7.8\times10^{-12}$ & $-0.1184$ & $8.8\times10^{-13}$ & $-2.4\times10^{-11}$ & $-0.2090$ & $1.3\times10^{-12}$\\
\bottomrule\end{tabular}\end{table}
The exact ODE with $a_0=1+10^{-6}$ gives the growth exponent $0.09481$ on $45\le t\le110$ against $\sqrt{3\Lambda_0}=0.09487$.

\begin{theorem}[Spectrum of the discrete static star]\label{thm:spec}
Let $\gamma=4/3$, $\Ent\equiv K$, $\Lambda\equiv\Lambda_0\neq0$, and let $0<\bar r_1<\dots<\bar r_N$ be a static state of \eqref{eq:scheme}, so that $\lambda_d=\Lambda_0$ (Proposition \ref{prop:disc}(c)). With the potential $\Phi$ of the proof of Proposition \ref{prop:disc}(a) put $\mathsf H=\operatorname{Hess}\Phi(\bar r)$, $\mathsf M=\operatorname{diag}(\mu_i)$ and $\mathsf J=-\mathsf M^{-1}\mathsf H$, the Jacobian of \eqref{eq:scheme} at $\bar r$.
\begin{enumerate}
\item[$(\mathrm a)$] $\mathsf H$ is tridiagonal with $\mathsf H_{i,i+1}=-\mathcal U_i''(V_i)\bar r_i^2\bar r_{i+1}^2<0$; the eigenvalues $\nu_1>\nu_2>\dots>\nu_N$ of $\mathsf J$ are real and simple.
\item[$(\mathrm b)$] The vector $\bar r$ is the only eigenvector of $\mathsf J$ with all components of one sign; $\nu_1=3\Lambda_0$, and $\nu_j<3\Lambda_0$ for $j\ge2$.
\item[$(\mathrm c)$] If $\Lambda_0<0$, then $\mathsf H\ge3|\Lambda_0|\mathsf M$, hence $\nu_j\le3\Lambda_0<0$ for all $j$: the star is spectrally stable.
\item[$(\mathrm d)$] If $\Lambda_0>0$, the number of positive eigenvalues of $\mathsf J$ equals the number of negative eigenvalues of $\mathsf H$, that is $1+\#\{\Theta\in(0,3\Lambda_0):\ \Theta\ \text{eigenvalue of}\ \mathsf L w=\Theta\mathsf Nw\}$, where $\mathsf L$ is the Laplacian of the path $1,\dots,N$ with edge weights $\varpi_k=|\mathsf H_{k,k+1}|\bar r_k\bar r_{k+1}$ and $\mathsf N=\operatorname{diag}(\mu_k\bar r_k^2)$. In particular, $\mathsf J$ has exactly one positive eigenvalue iff the second eigenvalue of this problem exceeds $3\Lambda_0$, iff exactly one pivot of $\mathsf H=LDL^{\mathsf T}$ is negative (when no pivot vanishes).
\item[$(\mathrm e)$] (Certificates.) $\mathsf H$ has exactly one negative pivot for $\Lambda_0=\lambda=+0.003$ and none for $\Lambda_0=\lambda=-0.003$ on the meshes $N=20,40,80,160,320$ of Section \ref{sec:num}, and the same holds for the repulsive stars $\Lambda_0=\lambda>0$ of Table \ref{tab:fam} ($N=40,80$); the case $\Lambda_0<0$ needs no certificate, by (c). By (d), $\mathsf J$ then has exactly one positive eigenvalue, $\nu_1=3\Lambda_0$, for $\Lambda_0>0$ and none for $\Lambda_0<0$.
\end{enumerate}
\end{theorem}
\begin{proof}
\emph{(a) Structure of $\mathsf H$.} The potential is $\Phi=-G\sum m_i\mu_i/r_i+\sum_jU_j(V_j)-\tfrac12\Lambda_0\sum\mu_ir_i^2$, and $V_j$ depends only on $(r_j,r_{j+1})$. Hence the mixed second derivatives vanish unless $|i-j|\le1$, and $\mathsf H$ is tridiagonal. With
\[
\frac{\partial V_i}{\partial r_i}=-r_i^2,\qquad \frac{\partial V_i}{\partial r_{i+1}}=r_{i+1}^2,\qquad \frac{\partial^2V_i}{\partial r_i\,\partial r_{i+1}}=0,
\]
the off-diagonal entries are
\[
\mathsf H_{i,i+1}=\mathcal U_i''(V_i)\,(-\bar r_i^2)(\bar r_{i+1}^2)=-\gamma K\,\Delta m_i^{\gamma}\,V_i^{-\gamma-1}\bar r_i^2\bar r_{i+1}^2<0 .
\]
A symmetric tridiagonal matrix with non-zero off-diagonal entries has simple eigenvalues, and so does $\mathsf M^{-1/2}HM^{-1/2}$, whose eigenvalues are $-\nu_j$.

\emph{(b) The homologous mode is the top eigenvalue.} Let $A=\mathsf M^{-1/2}HM^{-1/2}$ and $c>\max_iA_{ii}$.
\begin{enumerate}
\item[(1)] $cI-A$ has non-negative entries and is irreducible (its off-diagonal entries $-A_{i,i+1}$ are positive and connect neighbours). By the Perron-Frobenius theorem, its largest eigenvalue is simple with a strictly positive eigenvector, and every other eigenvector is orthogonal to it, and hence has components of both signs.
\item[(2)] The vector $\mathsf M^{1/2}\bar r>0$ satisfies $A\,\mathsf M^{1/2}\bar r=\mathsf M^{-1/2}\mathsf H\bar r=-3\Lambda_0\mathsf M^{1/2}\bar r$, because $\mathsf J\bar r=3\Lambda_0\bar r$ (Proposition \ref{prop:disc}(c)).
\item[(3)] Hence $\mathsf M^{1/2}\bar r$ is the Perron-Frobenius eigenvector: $-3\Lambda_0$ is the smallest eigenvalue of $A$, that is $\nu_1=3\Lambda_0$ is the largest eigenvalue of $\mathsf J$, and all the others are strictly smaller.
\end{enumerate}

\emph{(c), (d) Ground-state transformation.} Write $v_k=\bar r_kw_k$ and $b_k=|\mathsf H_{k,k+1}|$ ($b_0=b_N=0$). The $k$-th row of $\mathsf H\bar r=-3\Lambda_0\mathsf M\bar r$ reads $\mathsf H_{kk}\bar r_k-b_k\bar r_{k+1}-b_{k-1}\bar r_{k-1}=-3\Lambda_0\mu_k\bar r_k$, i.e.
\[
\mathsf H_{kk}=b_k\frac{\bar r_{k+1}}{\bar r_k}+b_{k-1}\frac{\bar r_{k-1}}{\bar r_k}-3\Lambda_0\mu_k .
\]
Inserting this in $v^{\mathsf T}Hv=\sum_kH_{kk}v_k^2-2\sum_kb_kv_kv_{k+1}$ gives
\begin{equation}\label{eq:discgst}
v^{\mathsf T}Hv=\sum_{k=1}^{N-1}\varpi_k\,(w_k-w_{k+1})^2-3\Lambda_0\sum_k\mu_k\bar r_k^2w_k^2,\qquad \varpi_k=b_k\bar r_k\bar r_{k+1}>0 .
\end{equation}
\begin{itemize}
\item[(c)] If $\Lambda_0<0$, the right side of \eqref{eq:discgst} is at least $3|\Lambda_0|\sum\mu_k\bar r_k^2w_k^2=3|\Lambda_0|\,v^{\mathsf T}Mv$. So $\mathsf H\ge3|\Lambda_0|\mathsf M$: every eigenvalue $\theta_j$ of $Hv=\theta Mv$ satisfies $\theta_j\ge3|\Lambda_0|$, and $\nu_j=-\theta_j\le-3|\Lambda_0|=3\Lambda_0$.
\item[(d)] By Sylvester's law of inertia, the number of positive eigenvalues of $\mathsf J$ (negative $\theta_j$) equals the number of negative eigenvalues of the form \eqref{eq:discgst}. In the variable $w$ this form is $w^{\mathsf T}\mathsf Lw-3\Lambda_0\,w^{\mathsf T}\mathsf Nw$, whose negative index is the number of eigenvalues of $\mathsf Lw=\Theta\mathsf Nw$ below $3\Lambda_0$; the eigenvalue $0$ (with $w\equiv1$, i.e.\ $v=\bar r$) is one of them. The last equivalence in (d) is Sylvester's law again, applied to $\mathsf H=LDL^{\mathsf T}$ with $d_1=\mathsf H_{11}$ and $d_k=\mathsf H_{kk}-\mathsf H_{k-1,k}^2/d_{k-1}$.
\end{itemize}

\emph{(e) Certificates.} For each star, the following steps were carried out in exact-input, high-precision arithmetic (script \texttt{certify\_inertia.py}; the family of Table \ref{tab:fam} was treated in the same way with $60$ digits, script \texttt{certify\_family.py}).
\begin{enumerate}
\item[(1)] The double-precision mesh values are read as exact numbers, and the static equations are solved by Newton's method in $80$-digit arithmetic (mpmath), starting from the double-precision equilibrium; the residual is below $10^{-77}$.
\item[(2)] The identity $\mathsf H\bar r=-3\Lambda_0\mathsf M\bar r$ of Proposition \ref{prop:disc}(c) is checked to the same accuracy.
\item[(3)] The pivots $d_k$ of $\mathsf H=LDL^{\mathsf T}$ are computed. Their smallest modulus is $\ge1.6\times10^{-8}$ in all ten cases, many orders of magnitude above the working precision, so the sign pattern is not affected by rounding.
\item[(4)] The number of negative pivots is $1$ for $\Lambda_0=+0.003$ and $0$ for $\Lambda_0=-0.003$ at every $N$. By (d), it equals the number of positive eigenvalues of $\mathsf J$.
\end{enumerate}
\end{proof}
\begin{table}[H]\centering\small
\caption{Certified count of negative pivots of $\mathsf H$ (= positive eigenvalues of the Jacobian) for discrete static stars with $a_s=1$, $\Lambda_0=\lambda>0$ on the meshes of the profiles $x(m;\lambda)$; in brackets a lower bound for $\min_k|d_k|$ (60-digit arithmetic). A dash: the Newton iteration from the double-precision start did not converge, so no certificate was obtained (this affects $\lambda\le3\times10^{-5}$ and $\lambda=10^{-4}$ at $N=40$; for $\lambda>\lambda_c$ no finite-surface profile exists). For $\lambda<0$ the count is $0$ by Theorem \ref{thm:spec}(c), and the same computation gave $0$ for $\lambda=-10^{-4},-10^{-3},-10^{-2},-0.05,-0.2,-0.5,-1$ at $N=40,80$.}\label{tab:fam}
\begin{tabular}{@{}lcc@{}}\toprule
$\lambda$ & $N=40$ & $N=80$\\\midrule
$6\times10^{-3}$ & $1$ ($\ge2.6\times10^{-7}$) & $1$ ($\ge3.1\times10^{-8}$)\\
$5\times10^{-3}$ & $1$ ($\ge1.0\times10^{-6}$) & $1$ ($\ge1.3\times10^{-7}$)\\
$4\times10^{-3}$ & $1$ ($\ge2.1\times10^{-6}$) & $1$ ($\ge2.8\times10^{-7}$)\\
$3\times10^{-3}$ & $1$ ($\ge3.5\times10^{-6}$) & $1$ ($\ge4.6\times10^{-7}$)\\
$2\times10^{-3}$ & $1$ ($\ge5.3\times10^{-6}$) & $1$ ($\ge6.7\times10^{-7}$)\\
$1\times10^{-3}$ & $1$ ($\ge7.9\times10^{-6}$) & $1$ ($\ge9.3\times10^{-7}$)\\
$3\times10^{-4}$ & $1$ ($\ge1.9\times10^{-5}$) & $1$ ($\ge1.2\times10^{-6}$)\\
$1\times10^{-4}$ & - & $1$ ($\ge2.0\times10^{-6}$)\\
\bottomrule\end{tabular}\end{table}
\begin{remark}
Parts (b) and (c) hold for every $N$ and every discrete static star; what is certified for the stars computed, and not proved for all $N$ and all $\lambda$, is the count for $\Lambda_0>0$ in (e). By (d) this count reduces to a Poincar\'e-type bound $\Theta_2(\mathsf L,\mathsf N)>3\Lambda_0$ for a weighted path graph, which holds with a large margin on the meshes computed ($\lambda_2=\theta_2+3\Lambda_0\approx0.127$ for $N=320$ and $\Lambda_0=0.003$, against $3\Lambda_0=0.009$).
\end{remark}

\subsection{Time-dependent \texorpdfstring{$\Lambda$}{Lambda}: dilation solution and energy balance}
\begin{figure}[H]\centering
\includegraphics[width=0.8\textwidth]{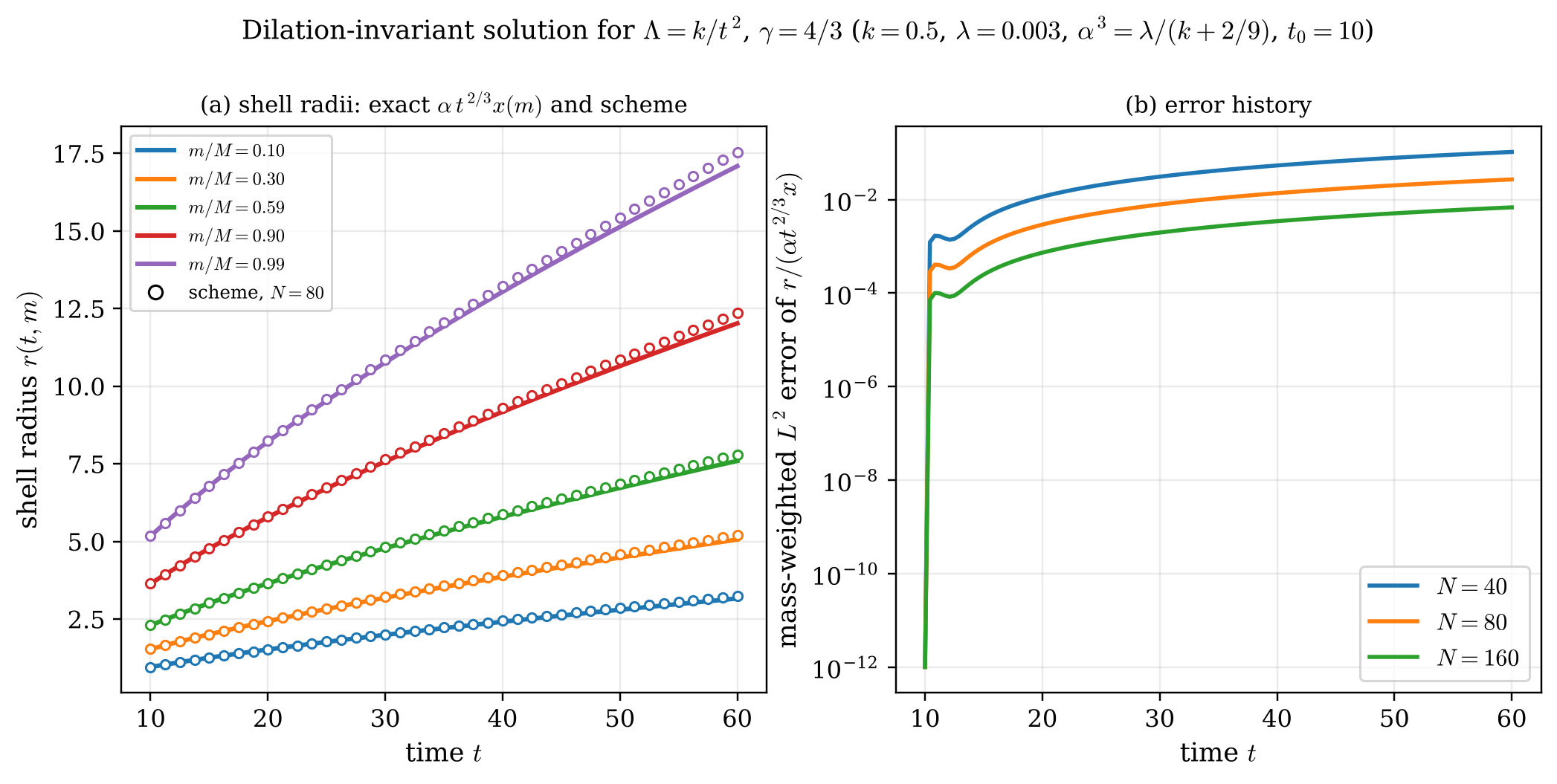}
\caption{Dilation-invariant solution for $\Lambda=k/t^2$, $\gamma=4/3$ ($k=0.5$, $\lambda=0.003$, $t_0=10$, $\bar a^3=\lambda/(k+2/9)$). (a) Shell radii for $m/M=0.10,\,0.30,\,0.59,\,0.90,\,0.99$: exact $\bar a\,t^{2/3}x(m)$ and scheme ($N=80$). (b) Mass-weighted $L^2$ error history for $N=40,\,80,\,160$.}\label{fig:dil}
\end{figure}

\begin{figure}[H]\centering
\includegraphics[width=0.8\textwidth]{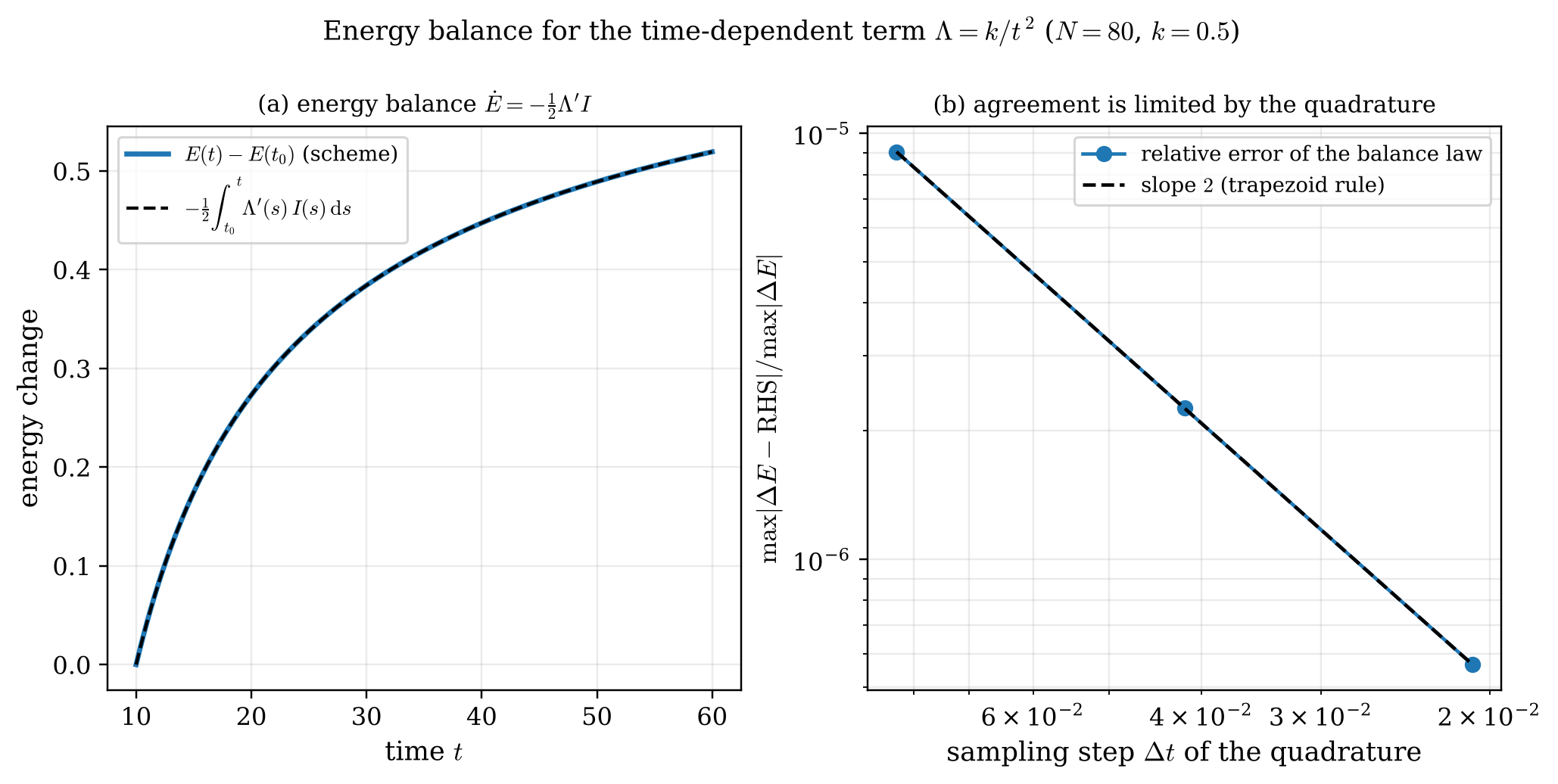}
\caption{Energy balance for $\Lambda=k/t^2$ ($N=80$). (a) $E_d(t)-E_d(t_0)$ from the scheme and $-\frac12\int\Lambda' I\,\mathrm ds$. (b) Relative discrepancy versus the sampling step of the quadrature; the dashed line has slope $2$.}\label{fig:ebal}
\end{figure}

For $\Lambda=k/t^2$ with $k=0.5$ and $\lambda=0.003$ the exact solution of Theorem \ref{thm:hom} with $a=\bar a\,t^{2/3}$ is $r=\bar a\,t^{2/3}x(m)$ with $\bar a^3=\lambda/(k+\tfrac29)$. Started at $t_0=10$ with exact data, the scheme reproduces it with a measured convergence order of two (Table \ref{tab:conv}, last column; Figure \ref{fig:dil}); the exact ODE solution agrees with $\bar a\,t^{2/3}$ to $4\times10^{-14}$. The energy is not conserved, and the balance law of Proposition \ref{prop:disc}(a), $E_d(t)-E_d(t_0)=-\tfrac12\int_{t_0}^t\Lambda'(s)\sum\mu_ir_i^2\,\mathrm ds$, holds to $9.1\times10^{-6}$, $2.3\times10^{-6}$ and $5.7\times10^{-7}$ for $601$, $1201$ and $2401$ output times, which is the second-order convergence of the trapezoid rule used to evaluate the right side (Figure \ref{fig:ebal}).

\section{Discussion and open problems}\label{sec:disc}

\subsection{Physical reading of the instability}
For a cosmological constant $\Lambda_{\rm c}$ one has $\Lambda_0=\Lambda_{\rm c}/3$ (Section \ref{sec:model}), so the growth rate $\kappa=\sqrt{3\Lambda_0}$ of Proposition \ref{prop:static} equals $\sqrt3\,H_\Lambda$, where $H_\Lambda=\sqrt{\Lambda_{\rm c}/3}$ is the Hubble rate of the de Sitter background. Homologous perturbations of a static $n=3$ star therefore grow on the time scale $1/\kappa\approx0.58\,H_\Lambda^{-1}$, whatever the mass and radius of the star. This agrees in sign with the conclusion of \cite{MBT12}, reached there by an energy method, that dark energy lowers the dynamical stability of polytropic configurations.

\subsection{Open problems}
Throughout, the dark-energy term is a prescribed background (the test-cloud approximation of Section \ref{sec:model}), the gas is adiabatic and spherically symmetric, and the exterior of the star is vacuum; the exact reductions also need $\gamma=4/3$ and constant entropy. Open problems \ref{prob:spec} and \ref{prob:conv} mark the two points at which the results stop short of a proof; the others are extensions.

\begin{problem}[Uniform spectral gap for the static $\Lambda$-star]\label{prob:spec}
Prove that $\Gamma_2(\lambda)>3\lambda$ for every $\lambda\in(0,\lambda_c)$, so that the homologous mode is the only unstable direction of every static star with $\Lambda_0>0$; by Theorem \ref{thm:linstab}(c) it suffices to show $B(\lambda)<1/(12\lambda)$. Theorem \ref{thm:linstab} proves this for the stars of Table \ref{tab:cert}; a bound up to the numerically observed threshold $\lambda_c\approx6.57\times10^{-3}$ would need analytic control of the profile near $\lambda_c$. The discrete analogue is $\Theta_2(\mathsf L,\mathsf N)>3\Lambda_0$ for every $N$ (Theorem \ref{thm:spec}(d)).
\end{problem}

\begin{problem}[Convergence of the Lagrangian scheme]\label{prob:conv}
Prove that \eqref{eq:scheme} converges, with order two, on compact subsets of $(0,M)$ and bounded time intervals. Consistency is Proposition \ref{prop:consist}; a stability estimate for the nonlinear scheme is missing, and near the centre and the free surface, where the solution is not smooth in $m$, a weighted error norm would be needed.
\end{problem}

\begin{problem}[Collapse or dispersal for non-homologous data]\label{prob:disp}
For homologous data, the threshold is the static radius, $a_0=a_s$ (Proposition \ref{prop:static}). Is there a sharp threshold for general perturbations of the static star, and how does it relate to the homologous one?
\end{problem}

\begin{problem}[Scale-free collapse in a power-law background]\label{prob:ss}
For $\gamma\neq4/3$ and $\Lambda=k/t^2$, determine for which $(\gamma,k)$ the reduced ODE \eqref{eq:ss} of Proposition \ref{prop:red}(d) has global solutions with a regular centre and a finite surface (analogues of the Goldreich-Weber and Larson-Penston profiles \cite{GW80,GHJ21}), and relate them to Eulerian self-similar solutions with the same background.
\end{problem}

\begin{problem}[Shell crossing for time-dependent $\Lambda$ and general data]\label{prob:cross}
Theorem \ref{thm:crossing} treats data at rest and constant $\Lambda_0$. Extend it to $\Lambda=k/t^2$ and to non-zero initial velocities, and decide whether $t_c'(m)\ge0$ is necessary and sufficient for the absence of shell crossing, as in the Lema\^{\i}tre-Tolman-Bondi case \cite{Hellaby85}.
\end{problem}

\begin{problem}[Beyond point symmetries and the test-cloud limit]\label{prob:beyond}
Classify the contact and non-local symmetries of \eqref{eq:model}, and couple $\Lambda(t)=\ddot a/a$ to the Friedmann equation so that the background responds to the mass of the cloud.
\end{problem}

\section{Conclusions}
For a gas sphere in a time-dependent dark-energy background, the point symmetries of the mass-coordinate equation are determined completely by one compatibility condition on $\Lambda(t)$ (Theorem \ref{thm:class}); the surviving symmetries organise the conservation laws, the exact collapse solutions and their cosmological meaning, and at $\gamma=4/3$ every homologous motion of an $n=3$ polytropic star reduces to a single ordinary differential equation whose static solution is unstable exactly when the dark-energy force is repulsive. The results $(\mathrm R1)$-$(\mathrm R7)$ of Section \ref{sec:intro} are proved in Sections \ref{sec:lie}-\ref{sec:num} and Appendix \ref{app:der}, with two kinds of exceptions that are stated where they occur: the uniformity of the spectral gap of the static star in $\lambda$ (Open problem \ref{prob:spec}) and the convergence, as opposed to the consistency, of the numerical scheme (Open problem \ref{prob:conv}). Further directions are the inclusion of pressure in the shell-crossing criterion, scale-free collapse for $\gamma\neq4/3$ in a power-law background, symmetries beyond point symmetries, and the coupling of the background to the Friedmann equation.

\section*{Declarations}
\noindent{\bf Conflict of interest.} The authors declare no competing interests.\\
\noindent{\bf Funding.} No external funding was received for this work.\\
\noindent{\bf Use of computational and AI tools.} Symbolic computations were done with SymPy $1.14$ \cite{Meurer17} and Maxima $5.46$ \cite{Maxima}, numerical computations with NumPy \cite{Harris20} and SciPy \cite{Virtanen20} (the integrator \texttt{DOP853} is the explicit Runge-Kutta method of order $8$ of \cite{Hairer93}), and all figures with Matplotlib \cite{Hunter07}. A large language model was used to check our own numerical code validations to remove some errors from the numerical code for drafting and editing the text. It was also used to check for grammar mistakes and to paraphrase. All mathematical statements, derivations, numerical results, and references were studied, derived, written, and reviewed by the authors, who take full responsibility for the content.
\\
\noindent{\bf Data availability.} No external datasets were used. The scripts that generate every number, table and figure of this paper (checklist in Appendix \ref{app:ver}, Table \ref{tab:ver}) are in the supplementary folder and are available from the corresponding author.

\appendix
\section{Complete derivations}\label{app:der}
This appendix contains the derivations that are quoted in the main text. Where computer algebra is used, it is used for expansions with \emph{arbitrary} functions $\tau,\xi,\eta,\Lambda,\Ent$ and symbolic $\gamma$, $G$ (not for tests with sample functions); the scripts are listed at the end of Appendix \ref{app:ver}.

\subsection{Prolongation and the determining system}\label{app:det}
Let $X=\tau\partial_t+\xi\partial_m+\eta\partial_r$ with $\tau,\xi,\eta$ functions of $(t,m,r)$. Expanding the recursions of Section \ref{sec:lie} gives
\begin{align}
\eta^t&=\eta_t+(\eta_r-\tau_t)r_t-\xi_tr_m-\tau_rr_t^2-\xi_rr_tr_m,\notag\\
\eta^m&=\eta_m+(\eta_r-\xi_m)r_m-\tau_mr_t-\xi_rr_m^2-\tau_rr_tr_m,\notag\\
\eta^{tt}&=\eta_{tt}+(2\eta_{tr}-\tau_{tt})r_t-\xi_{tt}r_m+(\eta_{rr}-2\tau_{tr})r_t^2-2\xi_{tr}r_tr_m-\tau_{rr}r_t^3-\xi_{rr}r_t^2r_m\notag\\
&\quad+(\eta_r-2\tau_t)r_{tt}-2\xi_tr_{tm}-3\tau_rr_tr_{tt}-\xi_rr_mr_{tt}-2\xi_rr_tr_{tm},\label{eq:etatt}\\
\eta^{mm}&=\eta_{mm}+(2\eta_{mr}-\xi_{mm})r_m-\tau_{mm}r_t+(\eta_{rr}-2\xi_{mr})r_m^2-2\tau_{mr}r_tr_m-\xi_{rr}r_m^3-\tau_{rr}r_tr_m^2\notag\\
&\quad+(\eta_r-2\xi_m)r_{mm}-2\tau_mr_{tm}-3\xi_rr_mr_{mm}-\tau_rr_tr_{mm}-2\tau_rr_mr_{tm}.\notag
\end{align}
(These are the standard expansions; the identity of the right-hand sides with the recursions was verified symbolically for arbitrary $\tau,\xi,\eta$, script \texttt{prolong\_check.py}.) Insert $r_{tt}=F$ from \eqref{eq:F} and use $F_t=\Lambda'r$, $F_m,F_r,F_{r_m},F_{r_{mm}}$ computed from \eqref{eq:F}. The left side of \eqref{eq:inv} becomes a finite sum
\begin{equation}\label{eq:Esum}
\mathsf E=\sum C_{abc\iota}(t,m,r)\,r_t^{a}\,r_{tm}^{b}\,r_{mm}^{c}\,r_m^{\iota},
\end{equation}
where $C_{abc\iota}$ are functions of $(t,m,r)$ (depending linearly on $\tau,\xi,\eta$ and their derivatives, on $\Lambda,\Lambda',\Ent,\Ent',\Ent''$) and $\iota$ runs over the finite set $\{1,0\}\cup\{-\gamma+j:\ j=-2,\dots,2\}$.

\begin{lemma}[Independence of the monomials]\label{lem:indep}
On the manifold $\{r_{tt}=F\}$ the quantities $(t,m,r,r_t,r_m,r_{tm},r_{mm})$ with $r_m>0$ are free coordinates. A sum \eqref{eq:Esum} vanishes at every point of this manifold iff every coefficient $C_{abc\iota}$ vanishes, provided the exponents $\iota$ that occur are pairwise distinct. For $\gamma\neq2$ they are distinct. For $\gamma=2$ the exponents $-\gamma+2$ and $0$ coincide, and the two coefficients may only be considered together; this does not affect Theorem \ref{thm:class}; see Appendix \ref{app:steps}.
\end{lemma}
\begin{proof}
The map from a $2$-jet $(r,r_t,r_m,r_{tt},r_{tm},r_{mm})$ at a point to the coordinates in the statement is onto, since $r_{tt}$ is determined by the equation and all other entries are free. Fix $(t,m,r)$. A polynomial in $(r_t,r_{tm},r_{mm})$ with coefficients depending on $r_m$ vanishes identically iff all coefficients of the monomials vanish. For a fixed monomial, the coefficient is $\sum_\iota C_\iota r_m^{\iota}$, a finite sum of powers of $r_m>0$ with distinct real exponents; it vanishes on $(0,\infty)$ iff all $C_\iota=0$ (compare the behaviour as $r_m\to\infty$ and induct).
\end{proof}

\begin{lemma}[Determining system]\label{lem:det}
For arbitrary $\tau,\xi,\eta$, the expansion \eqref{eq:Esum} has $23$ non-vanishing coefficient functions. Eleven of them are the coefficients listed in \eqref{eq:det1} (they do not involve $\Lambda$). If $\tau=\tau(t)$, $\xi=\xi(m)$ and $\eta=f(t)r+g(t)$, the remaining coefficients reduce to the following five equations, and all others vanish identically:
\begin{align}
&[r_t]:&&2f'-\tau''=0,\label{eq:R1}\\
&[1,\ r_m^{0}]:&&-\frac{2GmB}{r^3}-\frac{G(3mA-2m\tau'-\xi)}{r^2}+r\bigl(f''-2\Lambda \tau'-\tau\Lambda'\bigr)-\Lambda g+g''=0,\label{eq:R2}\\
&[1,\ r_m^{1-\gamma}]:&&2\gamma\,r^{1-2\gamma}\,\widetilde{\mathcal C}+2\gamma(2\gamma-1)\,g\,\Ent\,r^{-2\gamma}=0,\label{eq:R3}\\
&[r_{mm},\ r_m^{-\gamma-1}]:&&\gamma\,r^{2-2\gamma}\,\widetilde{\mathcal C}+2\gamma(\gamma-1)\,g\,\Ent\,r^{1-2\gamma}=0,\label{eq:R4}\\
&[1,\ r_m^{-\gamma}]:&&-r^{2-2\gamma}\,\partial_m\widetilde{\mathcal C}-2(\gamma-1)\,g\,\Ent'\,r^{1-2\gamma}=0,\label{eq:R5}
\end{align}
with $\widetilde{\mathcal C}:=(3\gamma-1)f\,\Ent-(\gamma-1)\xi'\,\Ent-2\tau'\,\Ent-\xi\,\Ent'$.
\end{lemma}
\begin{proof}
Direct expansion of \eqref{eq:inv} with the expansions \eqref{eq:etatt} for arbitrary functions, followed by collection of the coefficients of the monomials of \eqref{eq:Esum}: script \texttt{detsys\_full.py} for the general system and \texttt{detsys\_reduced.py} for the substitution $\tau=\tau(t)$, $\xi=\xi(m)$, $\eta=f(t)r+g(t)$ (printed logs in the supplementary folder). The eleven coefficients of \eqref{eq:det1} are those with the highest total degree in $(r_t,r_{tm},r_{mm})$ or with $r_m^{-\gamma-2}$; each contains one derivative of $\tau,\xi,\eta$ multiplied by a non-zero factor, as printed in \eqref{eq:det1}.
\end{proof}

\subsection{The case \texorpdfstring{$\gamma=2$}{gamma=2}}\label{app:steps}
For $\gamma=2$ the exponents $-\gamma+2$ and $0$ of Lemma \ref{lem:indep} coincide, and only the jet-free coefficient with exponent $2-\gamma$, namely $\gamma r^{1-2\gamma}(-2\gamma\xi_r+r\xi_{rr})\Ent$, merges with the jet-free coefficient with exponent $0$. In Step 1 of Theorem \ref{thm:class} only $\xi_r=0=\xi_{rr}$ from this group is needed, and these follow from the equations $\xi_r=0$ and $\xi_{rr}=0$ of \eqref{eq:det1}, which do not merge. Hence Steps $1-4$ and the converse are unchanged for $\gamma=2$.

\subsection{\texorpdfstring{Derivation of the defect formula \eqref{eq:defect}}{Derivation of the defect formula}}\label{app:defect}
Let $X$ be as in \eqref{eq:X} and put
\[
\beta:=3c_4-2c_1,\qquad \tau=c_0+c_1t,\qquad \zeta:=2\bigl[c_1(\gamma-2)+c_4\bigr],\qquad\text{so that}\quad \mathcal C[\Ent]=\zeta\Ent-\beta m\Ent' .
\]

\paragraph{Step 1: prolongation.} Since $\tau_m=\tau_r=\xi_t=\xi_r=\eta_m=0$ and $\eta_{rr}=0$, \eqref{eq:etatt} gives
\[
\eta^{tt}=(c_4-2c_1)\,r_{tt},\qquad \eta^m=(c_4-\beta)\,r_m,\qquad \eta^{mm}=(c_4-2\beta)\,r_{mm},
\]
and $X^{(2)}=\tau\partial_t+\beta m\partial_m+c_4r\partial_r+\eta^m\partial_{r_m}+\eta^{mm}\partial_{r_{mm}}+\eta^{tt}\partial_{r_{tt}}$.

\paragraph{Step 2: splitting of $\Delta$.} By \eqref{eq:F},
\[
\Delta=r_{tt}+\frac{Gm}{r^2}-\Lambda r+\mathcal P_a+\mathcal P_b+\mathcal P_c,
\]
with
\[
\mathcal P_a=\Ent'r^{2-2\gamma}r_m^{-\gamma},\qquad \mathcal P_b=-2\gamma\Ent\,r^{1-2\gamma}r_m^{1-\gamma},\qquad \mathcal P_c=-\gamma\Ent\,r^{2-2\gamma}r_m^{-\gamma-1}r_{mm}.
\]

\paragraph{Step 3: action of $X^{(2)}$ on each term.} Each term is a monomial in $r$, $r_m$, $r_{mm}$ times $\Ent$ or $\Ent'$ or $\Lambda$, so $X^{(2)}$ multiplies it by a weight and, through $\beta m\partial_m$ and $\tau\partial_t$, differentiates $\Ent$, $\Ent'$ or $\Lambda$:
\begin{align*}
X^{(2)}\frac{Gm}{r^2}&=(\beta-2c_4)\frac{Gm}{r^2}, & X^{(2)}(-\Lambda r)&=-(\tau\Lambda'+c_4\Lambda)\,r,\\
X^{(2)}\mathcal P_a&=\beta m\Ent''r^{2-2\gamma}r_m^{-\gamma}\\
&\quad+\bigl[(2-2\gamma)c_4-2\gamma(c_1-c_4)\bigr]\mathcal P_a,\\
X^{(2)}\mathcal P_b&=-2\gamma\beta m\Ent'r^{1-2\gamma}r_m^{1-\gamma}\\
&\quad+\bigl[(1-2\gamma)c_4+2(1-\gamma)(c_1-c_4)\bigr]\mathcal P_b,\\
X^{(2)}\mathcal P_c&=-\gamma\beta m\Ent'r^{2-2\gamma}r_m^{-\gamma-1}r_{mm}\\
&\quad+\bigl[(2-2\gamma)c_4-2(\gamma+1)(c_1-c_4)+c_4-2\beta\bigr]\mathcal P_c .
\end{align*}

\paragraph{Step 4: elimination of $r_{tt}$.} On $\{\Delta=0\}$ replace $r_{tt}=-Gm/r^2+\Lambda r-\mathcal P_a-\mathcal P_b-\mathcal P_c$ in $\eta^{tt}=(c_4-2c_1)r_{tt}$. Then:
\begin{itemize}
\item the terms in $Gm/r^2$ have coefficient $(\beta-2c_4)-(c_4-2c_1)=0$;
\item the terms in $\Lambda$ give $-r\bigl[\tau\Lambda'+c_4\Lambda-(c_4-2c_1)\Lambda\bigr]=-r\bigl[\tau\Lambda'+2c_1\Lambda\bigr]$;
\item subtracting $c_4-2c_1$ from the three weights of Step 3 gives
\[
\Omega_a=\beta-\zeta,\qquad \Omega_b=\Omega_c=-\zeta .
\]
\end{itemize}

\paragraph{Step 5: the pressure terms.} With these weights, the pressure terms add up to
\begin{align*}
&\bigl[\beta m\Ent''+(\beta-\zeta)\Ent'\bigr]r^{2-2\gamma}r_m^{-\gamma}+2\gamma\,r^{1-2\gamma}r_m^{1-\gamma}\bigl[\zeta\Ent-\beta m\Ent'\bigr]\\
&\qquad+\gamma\,r^{2-2\gamma}r_m^{-\gamma-1}r_{mm}\bigl[\zeta\Ent-\beta m\Ent'\bigr]\\
&=r^{1-2\gamma}r_m^{-\gamma-1}\Bigl[\gamma\,(r\,r_{mm}+2r_m^2)\,\mathcal C[\Ent]-r\,r_m\,\bigl(\mathcal C[\Ent]\bigr)'\Bigr],
\end{align*}
where the first bracket was rewritten using $-\bigl(\mathcal C[\Ent]\bigr)'=-(\zeta-\beta)\Ent'+\beta m\Ent''=\beta m\Ent''+(\beta-\zeta)\Ent'$. Adding the $\Lambda$ term of Step 4 gives \eqref{eq:defect}. The identity was also verified for arbitrary $\Lambda(t)$ and $\Ent(m)$ by computer algebra (check $\mathrm V1$).

\subsection{Noether's identity and the dilation identity}\label{app:noether}
\begin{lemma}[Characteristic form of the Noether identity]\label{lem:noether}
Let $\mathcal L=\mathcal L(t,m,r,r_t,r_m)$, let $X=\tau\partial_t+\xi\partial_m+\eta\partial_r$ with $\tau,\xi,\eta$ functions of $(t,m,r)$, and put $Q=\eta-\tau r_t-\xi r_m$ and $\delta\mathcal L/\delta r=\partial_r\mathcal L-\D_t\partial_{r_t}\mathcal L-\D_m\partial_{r_m}\mathcal L$ (Proposition \ref{prop:var}). Then, for every $r\in C^2$,
\[
X^{(1)}\mathcal L+\mathcal L\,(\D_t\tau+\D_m\xi)=Q\,\frac{\delta\mathcal L}{\delta r}+\D_t\bigl(\tau\mathcal L+Q\,\partial_{r_t}\mathcal L\bigr)+\D_m\bigl(\xi\mathcal L+Q\,\partial_{r_m}\mathcal L\bigr).
\]
\end{lemma}
\begin{proof}
Expanding $Q$ in the prolongation formulas gives
\[
\eta^t=\D_tQ+\tau r_{tt}+\xi r_{tm},\qquad \eta^m=\D_mQ+\tau r_{tm}+\xi r_{mm}.
\]
With $\eta=Q+\tau r_t+\xi r_m$ the first prolongation of $X$ acts on $\mathcal L$ as
\begin{align*}
X^{(1)}\mathcal L&=\tau\mathcal L_t+\xi\mathcal L_m+\eta\mathcal L_r+\eta^t\mathcal L_{r_t}+\eta^m\mathcal L_{r_m}\\
&=Q\mathcal L_r+(\D_tQ)\mathcal L_{r_t}+(\D_mQ)\mathcal L_{r_m}+\tau\D_t\mathcal L+\xi\D_m\mathcal L .
\end{align*}
Adding $\mathcal L(\D_t\tau+\D_m\xi)$ turns $\tau\D_t\mathcal L+\mathcal L\D_t\tau$ into $\D_t(\tau\mathcal L)$ and likewise for $\xi$; finally $(\D_tQ)\mathcal L_{r_t}=\D_t(Q\mathcal L_{r_t})-Q\,\D_t\mathcal L_{r_t}$, and similarly in $m$. Collecting the terms multiplying $Q$ gives $Q\,\delta\mathcal L/\delta r$.
\end{proof}
For our Lagrangian $\delta\mathcal L/\delta r=-\Delta[r]$. If $X^{(1)}\mathcal L+\mathcal L(\D_t\tau+\D_m\xi)=\D_tB^t+\D_mB^m$, the lemma gives $\D_tT^t+\D_mT^m=Q\,\Delta$ with
\[
T^t=\tau\mathcal L+Q\,\partial_{r_t}\mathcal L-B^t,\qquad T^m=\xi\mathcal L+Q\,\partial_{r_m}\mathcal L-B^m,
\]
which is \eqref{eq:Tcur}. For $X_N$ one has $\Omega=0$ and the $\Lambda$-weight vanishes by \eqref{eq:classL} (proof of Theorem \ref{thm:noether}), so $B^t=B^m=0$ and \eqref{eq:Nid} follows.

\paragraph{Dilation identity.} Let $\gamma=4/3$, $t_0=0$ and $X_d=3t\partial_t+2r\partial_r$, that is $c_1=3$, $c_4=2$, $\xi=0$, $Q=2r-3tr_t$.
\begin{enumerate}
\item[$(\mathrm i)$] \emph{Weight of the non-$\Lambda$ parts.} By the weight computation in the proof of Theorem \ref{thm:noether}, the kinetic, gravitational and pressure parts of $\mathcal L$ each have weight $\Omega=5c_4-3c_1=1$. For the pressure part this needs $\mathcal C[\Ent]=0$, and indeed for every $\Ent$
\[
\mathcal C[\Ent]=(2c_1-3c_4)\,m\Ent'+2\bigl[c_1(\gamma-2)+c_4\bigr]\Ent=0\cdot m\Ent'+2\bigl[3\cdot(-\tfrac23)+2\bigr]\Ent=0 .
\]
\item[$(\mathrm{ii})$] \emph{The $\Lambda$ part.} The term $\tfrac12\Lambda r^2$ contributes $\tfrac12r^2\bigl[\tau\Lambda'+(5c_4-c_1)\Lambda\bigr]=\tfrac12r^2(3t\Lambda'+7\Lambda)$, and
\[
\tfrac12r^2(3t\Lambda'+7\Lambda)=\tfrac12\Lambda r^2+\tfrac32\,(t\Lambda'+2\Lambda)\,r^2 .
\]
\item[$(\mathrm{iii})$] \emph{Sum.} Adding (i) and (ii),
\[
X^{(1)}\mathcal L+\mathcal L\,\D_t\tau=\mathcal L+\tfrac32\,(t\Lambda'+2\Lambda)\,r^2 .
\]
\item[$(\mathrm{iv})$] \emph{Currents.} With $\mathcal L_{r_t}=r_t$ and $\mathcal L_{r_m}=r^2P$,
\[
\tau\mathcal L+Q\mathcal L_{r_t}=2rr_t-3t\mathcal E,\qquad \xi\mathcal L+Q\mathcal L_{r_m}=(2r-3tr_t)\,r^2P=2r^3P-3t\,r^2Pr_t .
\]
\end{enumerate}
Lemma \ref{lem:noether} with $\delta\mathcal L/\delta r=-\Delta[r]$ then gives, \emph{for every} $\Lambda(t)$ and every $r\in C^2$,
\begin{equation}\label{eq:dilid}
\D_t\bigl(2rr_t-3t\mathcal E\bigr)+\D_m\bigl(2r^3P-3t\,r^2Pr_t\bigr)-\mathcal L=(2r-3tr_t)\,\Delta[r]+\tfrac32\,(t\Lambda'+2\Lambda)\,r^2 .
\end{equation}
A symbolic expansion of the left side minus $(2r-3tr_t)\Delta$ gives exactly $\tfrac32(t\Lambda'+2\Lambda)r^2$ (check $\mathrm V4$). For $\Lambda=k/t^2$ one has $t\Lambda'+2\Lambda=0$.

\subsection{\texorpdfstring{The reductions of Proposition \ref{prop:red}}{The reductions of the invariant-solution proposition}}\label{app:red}
In each case we insert the invariant ansatz into $\Delta[r]=r_{tt}+Gm/r^2-\Lambda r+r^2\Pi_m$, where $\Pi=\Ent\,r^{-2\gamma}r_m^{-\gamma}$, compute the four terms, factor out the common power of the independent variable, and read off the reduced equation. A prime on a profile function denotes the derivative with respect to its argument.

\paragraph{(a) $X_t$.} For $r=R(m)$ and $\Lambda=\Lambda_0$ one has $r_{tt}=0$, so $\Delta=0$ reads
\[
R^2\Pi_m=\Lambda_0R-\frac{Gm}{R^2}.
\]

\paragraph{(b) $X_m$.} Let $r=m^{1/3}\varphi(t)$ and $\Ent=Km^{2/3}$. Then
\begin{align*}
r_{tt}&=m^{1/3}\varphi'', & \frac{Gm}{r^2}&=Gm^{1/3}\varphi^{-2}, & \Lambda r&=\Lambda m^{1/3}\varphi,\\
r_m&=\tfrac13m^{-2/3}\varphi, & \Pi&=Km^{2/3}\bigl(m^{1/3}\varphi\bigr)^{-2\gamma}\bigl(\tfrac13m^{-2/3}\varphi\bigr)^{-\gamma}=3^{\gamma}Km^{2/3}\varphi^{-3\gamma},
\end{align*}
\[
r^2\Pi_m=m^{2/3}\varphi^2\cdot\tfrac23\,3^{\gamma}Km^{-1/3}\varphi^{-3\gamma}=\tfrac23\,3^{\gamma}K\,m^{1/3}\varphi^{2-3\gamma}.
\]
Every term carries the factor $m^{1/3}$; dividing by it gives
\[
\varphi''=\Lambda\varphi-\frac{G}{\varphi^2}-\tfrac23\,3^{\gamma}K\varphi^{2-3\gamma}.
\]

\paragraph{(c) $X_d$.} Let $r=t^{2/3}R(m)$, $\gamma=4/3$, $\Lambda=k/t^2$. Then
\begin{align*}
r_{tt}&=-\tfrac29\,t^{-4/3}R, & \Lambda r&=k\,t^{-4/3}R, & \frac{Gm}{r^2}&=Gm\,t^{-4/3}R^{-2},
\end{align*}
\begin{align*}
\Pi&=K\bigl(t^{2/3}R\bigr)^{-8/3}\bigl(t^{2/3}R_m\bigr)^{-4/3}=t^{-8/3}\Pi^R,\qquad \Pi^R:=KR^{-8/3}R_m^{-4/3},\\
r^2\Pi_m&=t^{4/3}R^2\,t^{-8/3}\Pi^R_m=t^{-4/3}R^2\Pi^R_m .
\end{align*}
Dividing by $t^{-4/3}$ gives $-\tfrac29R+Gm/R^2-kR+R^2\Pi^R_m=0$, i.e.
\[
R^2\Pi^R_m=\bigl(\tfrac29+k\bigr)R-\frac{Gm}{R^2}.
\]

\paragraph{(d) $X_\sigma$ with $\Ent\equiv K$.} Let $r=t^{\chi_1}R(s)$, $s=mt^{\chi_2}$, with $\chi_1=2-\gamma$ and $\chi_2=3\gamma-4$ (so $\chi_1+\chi_2=2\gamma-2$ and $\chi_2+2\chi_1=\gamma$), and $\Lambda=k/t^2$. Since $s_t=\chi_2s/t$, with $\Xi:=\chi_1R+\chi_2sR_s$,
\begin{align*}
r_t&=t^{\chi_1-1}\Xi, & \Xi_s&=(\chi_1+\chi_2)R_s+\chi_2sR_{ss},\\
r_{tt}&=t^{\chi_1-2}\bigl[(\chi_1-1)\Xi+\chi_2s\Xi_s\bigr]\\
&=t^{\chi_1-2}\bigl[\chi_1(\chi_1-1)R+\chi_2(2\chi_1+\chi_2-1)\,sR_s+\chi_2^2s^2R_{ss}\bigr].
\end{align*}
Here $\chi_1(\chi_1-1)=(\gamma-1)(\gamma-2)$, $\chi_2(2\chi_1+\chi_2-1)=(3\gamma-4)(\gamma-1)$, $\chi_2^2=(3\gamma-4)^2$ and $t^{\chi_1-2}=t^{-\gamma}$. The remaining terms are
\begin{align*}
\frac{Gm}{r^2}&=Gs\,t^{-\chi_2-2\chi_1}R^{-2}=Gs\,t^{-\gamma}R^{-2}, & \Lambda r&=k\,t^{-2}t^{\chi_1}R=k\,t^{-\gamma}R,
\end{align*}
\begin{align*}
r_m&=t^{\chi_1+\chi_2}R_s=t^{2\gamma-2}R_s,\\
\Pi&=K\,t^{-2\gamma\chi_1-\gamma(2\gamma-2)}\bigl(R^2R_s\bigr)^{-\gamma}=t^{-2\gamma}\,\Pi^R(s),\\
r^2\Pi_m&=t^{2\chi_1}R^2\cdot t^{-2\gamma}t^{\chi_2}\,\Pi^R_s=t^{-\gamma}R^2\Pi^R_s
\end{align*}
(the exponent of $t$ in $\Pi$ is $-2\gamma(2-\gamma)-\gamma(2\gamma-2)=-2\gamma$, and $2\chi_1+\chi_2=\gamma$). Dividing the sum by $t^{-\gamma}$ gives \eqref{eq:ss}.

\paragraph{(e) Mixed generators ($\Lambda=0$, $\gamma=4/3$, $\Ent=Km^{2/3}$).}
\emph{First reduction:} $r=e^{\vartheta t}Y(s)$, $s=me^{-3\vartheta t}$. With $\Xi:=\vartheta Y-3\vartheta sY'$,
\begin{align*}
r_t&=e^{\vartheta t}\Xi,\\
r_{tt}&=e^{\vartheta t}\bigl[\vartheta\Xi-3\vartheta s\Xi_s\bigr]=\vartheta^2e^{\vartheta t}\bigl[9s^2Y''+3sY'+Y\bigr],\\
\frac{Gm}{r^2}&=Gs\,e^{\vartheta t}Y^{-2},\qquad r_m=e^{-2\vartheta t}Y',\qquad \Ent=Ks^{2/3}e^{2\vartheta t},\\
\Pi&=e^{2\vartheta t}\,\Pi^Y,\qquad \Pi^Y:=Ks^{2/3}Y^{-8/3}Y'^{-4/3},\\
r^2\Pi_m&=e^{2\vartheta t}Y^2\cdot e^{2\vartheta t}e^{-3\vartheta t}\,\Pi^Y_s=e^{\vartheta t}\,Y^2\Pi^Y_s .
\end{align*}
Dividing by $e^{\vartheta t}$ gives the first reduction of Proposition \ref{prop:red}(e).

\emph{Second reduction:} $r=t^{p}Y(s)$, $p=(2+\vartheta)/3$, $s=mt^{-\vartheta}$. With $\Xi:=pY-\vartheta sY'$ and $\Xi_s=(p-\vartheta)Y'-\vartheta sY''$,
\begin{align*}
r_t&=t^{p-1}\Xi, & r_{tt}&=t^{p-2}\bigl[(p-1)\Xi-\vartheta s\Xi_s\bigr]=t^{p-2}\bigl[p(p-1)Y-\vartheta(2p-1-\vartheta)\,sY'+\vartheta^2s^2Y''\bigr],
\end{align*}
where $p(p-1)=(\vartheta^2+\vartheta-2)/9$ and $2p-1-\vartheta=(1-\vartheta)/3$, so that the coefficient of $sY'$ is $-\vartheta(1-\vartheta)/3=(\vartheta^2-\vartheta)/3$. Further, $Gm/r^2=Gs\,t^{\vartheta-2p}Y^{-2}=Gs\,t^{p-2}Y^{-2}$, and with $\Ent=Ks^{2/3}t^{2\vartheta/3}$, $r_m=t^{p-\vartheta}Y'$ the exponent of $t$ in $\Pi$ is
\[
\tfrac{2\vartheta}{3}-\tfrac{8p}{3}-\tfrac{4(p-\vartheta)}{3}=\tfrac{2(\vartheta-4)}{3},
\]
so that $\Pi=t^{2(\vartheta-4)/3}\Pi^Y$ and $r^2\Pi_m=t^{2p}Y^2\,t^{2(\vartheta-4)/3}\,t^{-\vartheta}\Pi^Y_s=t^{p-2}Y^2\Pi^Y_s$. Dividing by $t^{p-2}$ gives the second reduction. All of these chain-rule computations were also verified symbolically for arbitrary profile functions (script \texttt{reductions.py}).

\section{Verification checklist}\label{app:ver}
\begingroup\small\setlength{\tabcolsep}{4pt}\renewcommand{\arraystretch}{1.12}
\begin{longtable}{@{}>{\raggedright\arraybackslash}p{1.35cm}>{\raggedright\arraybackslash}p{7.1cm}>{\raggedright\arraybackslash}p{6.5cm}@{}}
\caption{Verification checklist. V, S, M: symbolic (SymPy $1.14$; M: Maxima $5.46$); N: numerical.}\label{tab:ver}\\
\toprule
Id & Statement & Result\\\midrule
\endfirsthead
\multicolumn{3}{@{}l}{\small\emph{Table \thetable\ (continued)}}\\
\toprule
Id & Statement & Result\\\midrule
\endhead
\bottomrule
\endfoot
$\mathrm{V}1$ & defect formula \eqref{eq:defect} for arbitrary $\Lambda(t)$, $\Ent(m)$; weights of Appendix \ref{app:defect} & residual $0$\\
$\mathrm{V}2$ & energy identity \eqref{eq:ebal} ($\gamma=7/5$, arbitrary $\Lambda$, $\Ent$); sign check at $\Lambda=0$ & holds with $+r_t\Delta$; the opposite sign fails\\
$\mathrm{V}3$ & Noether identity \eqref{eq:Nid}, $\gamma=7/5,\,6/5,\,3/2$, $\Lambda=k/t^2$ & residual $0$; fails off the line and for $\Lambda=1/t$\\
$\mathrm{V}4$ & dilation identity \eqref{eq:dilid}, $\Lambda=k/t^2$ and arbitrary $\Lambda(t)$ & residual $0$; the extra term for arbitrary $\Lambda$ is exactly $\tfrac32(t\Lambda'+2\Lambda)r^2$\\
$\mathrm{V}5$ & pointwise virial identity & residual $0$\\
$\mathrm{V}6$ & prolongation expansions \eqref{eq:etatt}; determining system for arbitrary $\tau,\xi,\eta$ (Lemma \ref{lem:det}) & identical to the recursions; $23$ coefficients, the eleven of \eqref{eq:det1} agree, and exactly \eqref{eq:R1}-\eqref{eq:R5} remain after Step 1\\
$\mathrm{V}7$ & Theorem \ref{thm:class}: dimension of the polynomial symmetries (degree $\le3$) in all $20$ cells of Figure \ref{fig:class} (nullspace at $170$ random jet points) & all dimensions as predicted\\
$\mathrm{V}8$ & reductions of Proposition \ref{prop:red} (mixed generators; $X_\sigma$ with $\Lambda=k/t^2$) & residual $0$\\
$\mathrm{V}9$ & comoving form (Proposition \ref{prop:comoving}) & agrees to rounding error\\
$\mathrm{V}10$-$\mathrm{V}12$ & $A^3=G/((p-\tfrac13)(p-\tfrac23))$; $k(w)$, $A^3(w)$; $-\tfrac{4\pi G}3(1+3w)\rho=a''/a$ & residual $0$\\
$\mathrm{V}13$ & reduction under $X_m$ (Proposition \ref{prop:red}(b)), $\gamma=7/5$ & residual $0$\\
$\mathrm{V}14$ & brackets and adjoint action of Proposition \ref{prop:opt} & exact\\
$\mathrm{S}1$, $\mathrm{S}2$ & closed forms \eqref{eq:LEdS} ($\Lambda_0>0$, $<0$) & residual $0$ (also $\mathrm{M}1$)\\
$\mathrm{S}3$, $\mathrm{M}2$ & $A^3=9G/(2+9k)$ & residual $0$\\
$\mathrm{S}4$ & Theorem \ref{thm:hom} (arbitrary $x$, $a$, $\Lambda$) & residual at rounding level\\
$\mathrm{S}5$ & profile equation for $X_d$ & residual $0$\\
$\mathrm{M}3$-$\mathrm{M}5$ & factorisation in \eqref{eq:tc}; $V'(a_s)=0$, $-V''(a_s)=3\Lambda_0$; compatibility \eqref{eq:classL} for $k/(t-t_0)^2$ & residual $0$\\
$\mathrm{M}6$ & virial combination \eqref{eq:virial} & residual $0$\\
$\mathrm{N}1$ & convergence orders and energy drift, Table \ref{tab:conv} & as tabulated\\
$\mathrm{N}2$ & spectrum of the discrete static star, Table \ref{tab:spec} (complex-step Jacobian) & as tabulated\\
$\mathrm{N}3$ & discrete covariance, Proposition \ref{prop:disc}(b) & values quoted in Section \ref{sec:num}\\
$\mathrm{N}4$ & energy balance for $\Lambda=k/t^2$ (Figure \ref{fig:ebal}) & values quoted in Section \ref{sec:num}\\
$\mathrm{N}5$ & $t_c$ by quadrature and by ODE ($a_0=0.7a_s$) & agree\\
$\mathrm{N}6$ & remainder of \eqref{eq:tcasym} (mpmath, 40 digits); $c_*$ from its closed form and for other $\Lambda_0$ & converges to $c_*/\kappa$ as stated in Section \ref{sec:exact}\\
$\mathrm{N}7$ & $r_m$ formula \eqref{eq:rmdust} against finite differences (Figure \ref{fig:dustval}) and against direct integration (Table \ref{tab:dust}) & within the stated tolerances\\
$\mathrm{N}8$ & sign map of $\min r_m$ over $(\alpha,\varepsilon)$, $33\times69$ cases (Figure \ref{fig:dust}) & crossing iff $\alpha<1/3$\\
$\mathrm{N}9$ & every number quoted in the text, recomputed from the data and the code & all consistent\\
$\mathrm{N}10$ & all datasets, tables and the $18$ figures regenerated from scratch & identical to the delivered ones\\
$\mathrm{N}11$ & Theorem \ref{thm:crossing}: $z>0$, $\psi>0$, $q=z/\psi$ increasing for $81$ values of $\varepsilon$; $z=-\tau u_\tau+2\varepsilon u_\varepsilon$ & no failure (companion of the analytic proof)\\
$\mathrm{N}12$ & Theorem \ref{thm:spec}(e): $80$-digit equilibrium, $H\rho=-3\Lambda_0M\rho$, pivots of $H$ & as stated in the theorem\\
$\mathrm{N}13$ & Table \ref{tab:fam}: pivot counts for the family of stars, $60$-digit arithmetic & as tabulated\\
$\mathrm{N}14$ & Theorem \ref{thm:linstab}(d): Hardy-Muckenhoupt bound for the profiles of Table \ref{tab:cert} & as tabulated\\
$\mathrm{N}15$ & Proposition \ref{prop:consist}: residual of \eqref{eq:scheme} on the exact static star & order and values as stated after the proposition\\
\end{longtable}
\endgroup
{\sloppy\noindent Scripts (all in the supplementary folder \texttt{code/}): \texttt{verify\_all.py} ($\mathrm{V}1$-$\mathrm{V}5$, $\mathrm{V}8$-$\mathrm{V}14$, $\mathrm{S}1$-$\mathrm{S}5$; its output is \texttt{verification\_log.txt}), \texttt{detsys\_L2.py}, \texttt{detsys\_full.py} and \texttt{detsys\_reduced.py} ($\mathrm{V}6$), \texttt{prolong\_check.py} ($\mathrm{V}6$), \texttt{detsys\_L3.py}, \texttt{polycheck\_L.py} ($\mathrm{V}7$), \texttt{reductions.py}, \texttt{cas\_check\_L.mac} (Maxima, $\mathrm{M}1$-$\mathrm{M}6$), \texttt{hom.py}, \texttt{campaign\_L1.py}, \texttt{campaign\_L3.py}, \texttt{campaign\_L4.py}, \texttt{certify\_inertia.py} ($\mathrm{N}12$), \texttt{cont\_spectrum\_cert.py} ($\mathrm{N}14$), \texttt{consistency\_check.py} ($\mathrm{N}15$), \texttt{certify\_family.py} ($\mathrm{N}13$), \texttt{check\_z\_positive.py} ($\mathrm{N}11$), \texttt{check\_text\_numbers.py} ($\mathrm{N}9$), \texttt{dust\_cross.py}, \texttt{dust\_valid.py}, \texttt{gen\_tables.py} and the figure scripts \texttt{figs\_A.py}, \texttt{figs\_B.py}, \texttt{figs\_C.py}, \texttt{figs\_D.py}.\par}

\bibliographystyle{unsrt}
\bibliography{bibliog}
\end{document}